\documentclass[12pt]{article}
\AddToHook{env/algorithmic/begin}{\raggedright}

\usepackage{algorithm}
\usepackage{algpseudocode}

\usepackage{amsmath}
\usepackage{graphicx}
\usepackage{enumerate}
\usepackage{natbib}
\usepackage{multirow}
\usepackage{longtable}
\usepackage{booktabs}
\usepackage{amssymb}
\usepackage{bm}
\usepackage{mathrsfs}
\usepackage{amsthm}
\usepackage{amsfonts}
\usepackage{subfigure}
\usepackage{epsfig,amssymb,latexsym,verbatim}
\usepackage{epstopdf}
\usepackage{graphics}
\usepackage[english]{babel}
\usepackage[figuresright]{rotating}
\usepackage[dvipsnames]{xcolor}
\usepackage{color}
\usepackage{hyperref}

\allowdisplaybreaks
\newtheorem{theorem}{Theorem}
\newtheorem{lemma}{Lemma}
\newtheorem{remark}{Remark}
\newtheorem{prop}{Proposition}
\newtheorem{definition}{Definition}
\newtheorem{corollary}{Corollary}
\numberwithin{equation}{section}
\numberwithin{lemma}{section}
\numberwithin{theorem}{section}
\numberwithin{prop}{section}
\numberwithin{corollary}{section}

\def\P{\mathbb{P}}

\def\Var{\mbox{Var}}
\def\Cov{\mbox{Cov}}

\def\O{\mathcal{O}}
\newcommand{\Pbb}{\mathbb P}
\newcommand{\Ebb}{\mathbb E}
\newcommand{\Rbb}{\mathbb R}
\newcommand{\one}{\mathbf 1}

\newcommand{\kl}{\operatorname{kl}}
\newcommand{\Unif}{\operatorname{Unif}}
\newcommand{\iid}{\stackrel{\mathrm{i.i.d.}}{\sim}}
\newcommand{\as}{\mathrm{a.s.}}

\newcommand{\ceil}[1]{\left\lceil #1\right\rceil}

\newcommand{\blind}{0}

\begin{document}

\date{}
\if0\blind
{
  \title{\bf Asymptotic anytime-valid simultaneous confidence regions for distribution functions}
  \author{Leheng Cai\footnotemark[1],   \, Qirui Hu\footnotemark[2] \footnotemark[4]  \,  and Aaditya Ramdas\footnotemark[3] \hspace{.2cm}}
  \maketitle
  \renewcommand{\thefootnote}{\fnsymbol{footnote}}

  \footnotetext[1]{Department of Statistics and Data Science, Tsinghua University}

		\footnotetext[2] {School of Statistics and Data Science, Shanghai University of Finance and Economics}
        \footnotetext[3] {Department of Statistics, Stanford University}
        \footnotetext[4] {Corresponding author: huqirui@mail.shufe.edu.cn}
}
\fi

\if1\blind
{
  \bigskip
  \bigskip
  \bigskip
  \begin{center}
    { \bf }
\end{center}
  \medskip
} \fi

\bigskip

\maketitle

	{\emergencystretch=1em
	\textbf{Abstract:}
We develop asymptotic anytime-valid simultaneous confidence
regions (SCRs) for a continuous distribution function  over   an unbounded monitoring horizon.
A sequential Gaussian approximation with epoch-wise error
spending yields an equal-width full-domain SCR with the canonical time-uniform
rate $\O(\sqrt{\log\log n/n})$.   We then construct a variance-adaptive SCR on an
expanding interior probability region by inverting a standardized
empirical process inequality.  We rigorously show that the corresponding standardized construction
cannot be extended to the extreme tails with any deterministic critical value of
order $\O(\sqrt{\log n})$.
To extend variance adaptation to the full domain, we combine
a regularized Gaussian inversion with exact empirical-rank
bounds. The resulting SCR achieves locally adaptive widths,
including the $\O(\log\log n/n)$ scale at zero empirical count,
and sharp Poisson-type and Gaussian-type limits at critical
and moderate ranks. We also establish corresponding minimax lower
bounds for anytime-valid bands with arbitrary centers
and data-dependent widths, and identify the sharp
polynomial-interior constant.
For efficient computation, we exploit a stationary Gaussian
representation with separable covariance in log time and
logit probability. Simulations and an
application to New York flight delays further illustrate the methods.\par}


	\maketitle

\newpage

\section{Introduction}

Distributional monitoring asks a more demanding question than sequential
estimation of a single mean or quantile.  At each observation time, the target
is an entire cumulative distribution function (CDF), and the reported region
 covers that function simultaneously over the domain.  If the data are
also inspected repeatedly, the coverage statement must hold over time as well.
This combination arises naturally when changes in dispersion or tail behavior
matter even if a location summary is stable.  Software-canary experiments are
one example: \citet{netflix2024sequential} describe continuously updated bands
for play-delay quantiles, because a regression in an upper quantile can be
operationally important without producing a comparable change in the mean.
The statistical object required in such applications is therefore indexed in
two directions: by monitoring time and by distributional location.

Let $X_1,X_2,\ldots$ be i.i.d.\ with continuous distribution function $F^\star(\cdot)$.  Write the empirical CDF (ECDF) as:
\[
    F_n(x)=\frac1n\sum_{i=1}^n \one\{X_i\le x\}.
\]
At a predetermined sample size, uniform inference for a CDF is classical.
Kolmogorov--Smirnov bands are distribution free and have constant width.  The
Dvoretzky--Kiefer--Wolfowitz inequality gives a finite-sample version of this
guarantee \citep{dvoretzky1956asymptotic,massart1990tight}.  Its simplicity
comes at the cost of ignoring the local
variance of the  ECDF: if the true CDF is $F^\star$, then
\(
    \operatorname{Var}\{F_n(x)\}
    = {F^\star(x)\{1-F^\star(x)\}}/{n}.
\)
The fluctuation scale is consequently much smaller when $F^\star(x)$ is near
zero or one than when it is near one half.  Likelihood-ratio and multiscale
constructions exploit this heteroscedasticity; notable examples include the
Berk--Jones statistic \citep{berk1979goodness}, the likelihood bands of
\citet{owen1995nonparametric}, and the refined standardized-process bands of
\citet{dumbgen2023new}.  These methods address uniformity in $x$ at a fixed
sample size.  Applying them anew after every observation does not, by itself,
protect coverage against optional continuation.

This distinction is consequential in sequential experiments and operational
monitoring, where the sample size is not fixed in advance and distributional
summaries may be revisited as observations accrue.  Concrete formulations
include time-uniform quantile inference for sequential A/B testing and
quantile best-arm identification \citep{howard2022sequential}, and
importance-weighted bands for complete counterfactual reward distributions
from A/B-test or contextual-bandit data \citep{mineiro2023time}; the
software-canary example above provides an operational counterpart
\citep{netflix2024sequential}.  In these settings, both the reporting time and
the tail probability or quantile of interest may be selected after reviewing
the accumulating data, so repeatedly applying a fixed-sample band does not
provide a single simultaneous coverage event.

\begin{figure}[!t]
    \centering
    \includegraphics[width=0.90\linewidth]{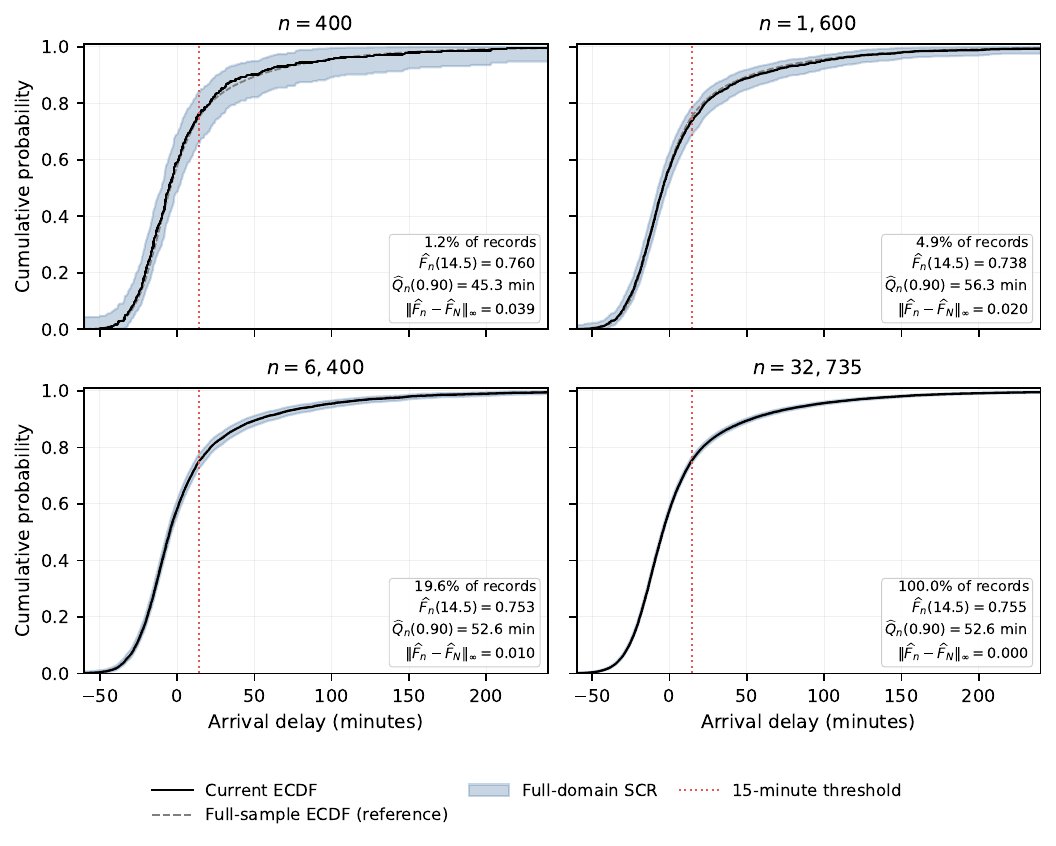}
    \caption{Sequential flight-delay CDF monitoring using the
    proposed full-domain SCR.  The dashed gray ECDF $\widehat F_N(\cdot)$ is a
    full-sample reference, with $N=32,735$.}
    \label{fig:flight-motivation}
\end{figure}

The flight-delay data in Section~\ref{sec:application} make this issue concrete.  At $n=400$, only $1.2\%$ of
the records have been seen; the estimated on-time probability and 90th
percentile are $0.760$ and $45.3$ minutes, compared with $0.755$ and $52.6$
minutes in the full sample.  As these summaries evolve with the monitoring
time (Figure~\ref{fig:flight-motivation}), valid sequential inference must
cover both the monitored sample sizes and the delay thresholds simultaneously.

Confidence sequences make the time index part of the simultaneous guarantee.
Their foundations go back to \citet{darling1967confidence} and
\citet{robbins1970boundary}; modern nonparametric constructions are surveyed
and developed by \citet{howard2021time}.  For CDFs and their inverses,
\citet{howard2022sequential} give time-uniform quantile confidence sequences
and an empirical-process bound attaining the
$\sqrt{\log\log n/n}$  LIL (law of the iterated logarithm) scale.  Other formulations
cover broader data-generating mechanisms.  \citet{mineiro2023time} obtain
time- and value-uniform bounds for averaged conditional CDFs, including an
importance-weighted version, while \citet{clerico2026uniform} combine
coin-betting intervals, a continuous union bound, and monotonicity to construct
anytime-valid bands for CDFs and other monotone mean functions.  These results
provide finite-sample validity and remain the appropriate choice when such a
guarantee is essential.

{\emergencystretch=2em
For a continuous CDF, the empirical process on the probability scale
is distribution-free, yet exact calibration over all thresholds and
monitoring times is difficult. We use a Gaussian approximation to exploit
the dependence across thresholds and times when choosing critical values.
In scalar
problems, strong invariance principles make it possible to replace a partial
sum process by a Gaussian process uniformly over an open-ended horizon.
\citet{waudbysmith2024time} use this idea to define and construct asymptotic
confidence sequences under assumptions close to those used for ordinary
central-limit inference; see also the sharp time-uniform constructions of
\citet{gnettner2025new}.  For a CDF, however, the approximation must be uniform
over a continuum of spatial indices in addition to time.  Fixed-$n$ weak
convergence to a Brownian bridge is not enough for this purpose, and a scalar
confidence-sequence argument cannot simply be applied pointwise without paying
for uncountably many comparisons.\par}

Variance adaptation introduces a further challenge. Although
standardization by the local Bernoulli variance yields narrower
confidence limits near the tails, the resulting Gaussian process
is unbounded near the endpoints.
Therefore, a full-domain SCR   requires balancing the expansion of the
interior region against the Gaussian approximation error, treating
the extreme tails separately, and allocating the error probability
across epochs to ensure time-uniform validity.
Efficient calibration of the associated Gaussian critical values
presents an additional computational challenge.

We address these issues by coupling the sequential empirical process to a
Kiefer process \citep{komlos1975approximation}.  The monitoring horizon is
partitioned into geometrically increasing epochs, and a summable spending
sequence assigns an error probability to each epoch.  Within an epoch, the
critical value is the quantile of a Gaussian supremum over both time and the
relevant probability range.  We define asymptotic anytime validity by uniform
relative approximation of both halfwidths to those of an exact same-center region and prove
asymptotic time-uniform coverage as the burn-in increases.  This
framework connects classical Gaussian empirical-process calibration with the strong, pathwise approximation needed for
continuous monitoring.
Our contributions are summarized as follows.
\begin{enumerate}
 \item We formulate asymptotic anytime-valid simultaneous confidence
regions (SCRs) for function-valued targets and construct an
equal-width SCR for the entire CDF. Calibrated by epoch-wise
suprema of a Kiefer process, the resulting region attains the
time-uniform width $O(\sqrt{\log\log n/n})$.
We also provide a conservative, simulation-free alternative
based on Kolmogorov critical values.

\item We develop a variance-adaptive SCR over an expanding
interior probability region. Besides, we establish sufficient conditions on the
cutoff under which the strong-approximation error is
asymptotically negligible, and further show
that extending the same unregularized standardization to the
full domain with any common deterministic critical value of
order $O(\sqrt{\log n})$ leads to infinitely many coverage failures
almost surely.

    \item We extend variance-adaptive inference to the full domain by
combining a regularized Gaussian approximation with exact empirical-rank
bounds. The resulting SCR is asymptotically anytime-valid and achieves
asymptotic time-uniform coverage as the burn-in increases.
For each fixed burn-in, both halfwidths are uniformly of order at most
$\O(\sqrt{F_n(1-F_n)\log\log n/n}+\log\log n/n)$.
We further characterize their limiting behavior at critical and moderate
empirical ranks.

\item We establish asymptotic minimax lower bounds for exact
anytime-valid confidence bands with arbitrary centers and
data-dependent widths. We also identify the
sharp minimax constant for the normalized half-diameter on
polynomial interiors and establish its attainability through
a separate exact-honest construction.

\end{enumerate}

The rest of the paper is organized as follows. Section~\ref{sec:prelim}
gives some preliminaries and the definitions. Section~\ref{sec:nonadaptive} introduces the non-adaptive construction and its coverage properties.
Section~\ref{sec:adaptive} develops the adaptive interior region, the impossibility result,
the full-domain construction, and minimax results.
Section~\ref{sec:implementation} describes detailed implementation. Section~\ref{sec:simulation} presents the numerical study,
and Section~\ref{sec:application} illustrates the flight-delay application. Technical proofs are
collected in the Supplementary Material.

\section{Preliminaries}\label{sec:prelim}

 Throughout, $\ell(t)=\log\log(e^e t)$ for $t\ge1$. Let $\mathcal X$ be a domain and let $\ell^\infty(\mathcal X)$ be the space of
bounded real-valued functions on $\mathcal X$, equipped with the supremum norm
\(\|f\|_\infty=\sup_{x\in\mathcal X}|f(x)|\).

Definition~\ref{DEF:AsympCS} formalizes the asymptotic anytime-valid SCR   through an asymptotic approximation to an
ideal nonasymptotic anytime-valid SCR.
\begin{definition}[Asymptotic anytime-valid SCR]\label{DEF:AsympCS}
 Let $\mathcal T$ be a totally
ordered infinite set with a minimum element $n_0$.  Let $\theta\in \ell^\infty(\mathcal X)$ be the target function and let
$\widehat\theta_n\in \ell^\infty(\mathcal X)$ be its estimator at time $n$.
 For nonnegative bounded functions $L_n,U_n\in \ell^\infty(\mathcal X)$, $\mathcal X_n\subseteq \mathcal X$, define
\[
\mathcal C_n
=
\left\{
f\in \ell^\infty(\mathcal X):
\widehat\theta_n(x)-L_n(x)
\le f(x)
\le
\widehat\theta_n(x)+U_n(x),
\ \forall x\in\mathcal X_n
\right\}.
\]
We say that $(\mathcal C_n)_{n\in\mathcal T}$ is a $(1-\alpha)$
asymptotic anytime-valid SCR for $\theta$ over $(\mathcal X_n)_{n\in\mathcal T}$, if there exists a
nonasymptotic $(1-\alpha)$  anytime-valid SCR
$(\mathcal C_n^\star)_{n\in\mathcal T}$ with nonnegative halfwidths
$L_n^\star,U_n^\star$, possibly defined on a coupling extension, given by \[
\mathcal C_n^\star
=
\left\{
f\in \ell^\infty(\mathcal X):
\widehat\theta_n(x)-L_n^\star(x)
\le f(x)
\le
\widehat\theta_n(x)+U_n^\star(x),
\ \forall x\in\mathcal X_n
\right\},
\] such that
 \(\mathbb P\left(
 \theta\in\mathcal C_n^\star,\ \forall n\in\mathcal T
 \right)
\ge 1-\alpha,
\)
and there is a nonnegative random sequence $(\epsilon_n)$ such that,
on an event of probability one, $\epsilon_n\to0$ and, for all $n\in\mathcal T$
and $x\in\mathcal X_n$,
\[
(1-\epsilon_n)L_n^\star(x)\le L_n(x)\le(1+\epsilon_n)L_n^\star(x),\qquad
(1-\epsilon_n)U_n^\star(x)\le U_n(x)\le(1+\epsilon_n)U_n^\star(x).
\]
\end{definition}
When every $\mathcal X_n$ consists of the same single point and the halfwidths are strictly
positive, Definition~\ref{DEF:AsympCS} reduces to the usual same-center
relative-halfwidth formulation of an asymptotic confidence sequence
\citep{waudbysmith2024time}.
The following Definition~\ref{DEF:Asympcover} describes coverage as the starting
time $m$ increases.
\begin{definition}[Asymptotic time-uniform coverage]\label{DEF:Asympcover}
Let $\theta\in\ell^\infty(\mathcal X)$ be a target function.  For every
burn-in $m\ge1$ and monitoring time $n\ge m$, let
$\mathcal X_{m,n}\subseteq\mathcal X$ be nonrandom, and let
$\mathcal C_{m,n}$ be a data-dependent subset of
$\ell^\infty(\mathcal X)$. Write $\mathcal C|_D=\{f|_D:f\in\mathcal C\}$
for the restriction of a region to $D\subseteq\mathcal X$. We say that
$\{\mathcal C_{m,n}:n\ge m\}$ has asymptotic
time-uniform $(1-\alpha)$-coverage for
$\theta$ over $\{\mathcal X_{m,n}:n\ge m\}$ if
\[
\liminf_{m\to\infty}
 \mathbb P\left(\forall n\ge m:
 \theta|_{\mathcal X_{m,n}}\in\mathcal C_{m,n}|_{\mathcal X_{m,n}}
\right)
\ge1-\alpha.
\]
\end{definition}

\section{Non-adaptive asymptotic anytime-valid SCR}\label{sec:nonadaptive}

We first consider a non-adaptive SCR whose width is constant over the domain, providing a sequential analogue of the classical
Kolmogorov--Smirnov band.

A Kiefer process is a centered Gaussian process $K(n,u)$ with covariance
\[
    \Cov\{K(n,u),K(n',v)\}=(n\wedge n')\{(u\wedge v)-uv\}.
\]
For fixed $n$, $K(n,\cdot)/\sqrt n$ is a standard Brownian bridge.
 Fix a burn-in $m\ge1$ and an epoch ratio $\eta>1$.  Define $N_{m,k}=\ceil{m\eta^k}$ and $E_{m,k}=\{N_{m,k},N_{m,k}+1,\ldots,N_{m,k+1}-1\}$ for $k=0,1,2,\ldots$.
Fix $s>1$ and define the spending sequence $\pi_k= {(k+1)^{-s}}/{\zeta(s)}$, satisfying  $\sum_{k=0}^\infty \pi_k=1$.
For any $n\ge m$, let
$k(n)=\lfloor\log_\eta(n/m)\rfloor$,
so that $n\in E_{m,k(n)}$.

To control the miscoverage probability uniformly over the entire monitoring
horizon starting from $m$, we control the miscoverage separately on each epoch $E_{m,k}$, $k\geq 0$, and
allocate the overall significance level across epochs according to the
spending weights $\pi_k$. Specifically, epoch $E_{m,k}$ is assigned the level
$\alpha\pi_k$, so that summing the epoch-wise error probabilities over
$k\ge0$ yields a total error budget no larger than $\alpha$.

\begin{theorem}\label{THM:NonAdaptive_exact}
For any $\alpha\in(0,1)$,
\[
    \mathcal C_{m,n}^{\mathrm{NA}}
    =
    \left\{
    f\in\ell^\infty(\mathbb R):
    \|F_n -f\|_\infty
    \le Q_{m,k(n)}(\alpha\pi_{k(n)})/\sqrt{n}
    \right\},
    \quad n\ge m,
\]
is a  $(1-\alpha)$   asymptotic   anytime-valid SCR for
$F^\star(\cdot)$, where
\begin{equation*}
    Q_{m,k}(\delta)
    =\inf\left\{x:\Pbb\left(\sup_{n\in E_{m,k}}\sup_{0\le u\le1}
    \frac{|K(n,u)|}{\sqrt n}>x\right)\le\delta\right\}.
\end{equation*}
Moreover,   the critical value
$Q_{m,k(n)}(\alpha\pi_{k(n)})
=   \O\left(\sqrt{\log\log n}\right)$.
\end{theorem}
Theorem~\ref{THM:NonAdaptive_exact} yields the time-uniform width
$\O\left(\sqrt{\log\log n/n}\right)$.  Relative to the fixed-time $n^{-1/2}$ scale, the additional $\sqrt{\log\log n}$ factor is the price paid for
uniform validity over an unbounded sequence of monitoring times.  %

The following Theorem~\ref{THM:nonadaptive_CR} shows that the proposed asymptotic anytime-valid SCR attains asymptotically time-uniform $(1-\alpha)$ coverage as the burn-in parameter $m$ tends to infinity, to compensate for the Gaussian approximation error. It builds on the sequential Gaussian approximation in \cite{komlos1975approximation} and positive-level regularity of the Kiefer supremum.

\begin{theorem}\label{THM:nonadaptive_CR}
For every continuous distribution function $F^\star$ and any $\alpha\in(0,1)$,
\[
\liminf_{m\to\infty}
\mathbb P\left\{
\forall n\ge m:
\|F_n-F^\star\|_\infty
\le \frac{Q_{m,k(n)}(\alpha\pi_{k(n)})}{\sqrt n}
\right\}
\ge1-\alpha.
\]
\end{theorem}

As the critical value in Theorem~\ref{THM:NonAdaptive_exact}  is defined through the supremum of the
Kiefer process over an epoch, here we provide a more explicit alternative
which depends only on the Kolmogorov distribution with analytic form.  The SCR provided in Theorem \ref{THM:NonAdaptive} below  shares the same order of the width as that in Theorem \ref{THM:NonAdaptive_exact},
avoids simulation of epoch-wise Gaussian suprema, but is generally more
conservative.

\begin{theorem} \label{THM:NonAdaptive}
For any $\alpha\in(0,1)$,
\[
    \mathcal C_{m,n}^{\ast}
    =
    \left\{
    f\in\ell^\infty(\mathbb R):
    \|F_n -f\|_\infty
    \le Q_{\mathrm K}(\alpha\pi_{k(n)}/2) \sqrt{\eta/n}
    \right\},
    \quad n\ge m,
\]
is an $(1-\alpha)$   asymptotic anytime-valid SCR for
$F^\star(\cdot)$, where
\begin{equation*}
    Q_{\mathrm K}(\delta)=\inf\left\{x>0:2\sum_{j=1}^{\infty}(-1)^{j-1}e^{-2j^2x^2}\le\delta\right\}.
\end{equation*}
For continuous $F^\star$, the region also has asymptotic time-uniform
coverage in the sense of Definition~\ref{DEF:Asympcover}.
Moreover, the critical value
$Q_{\mathrm K}(\alpha\pi_{k(n)}/2)
=   \O\left(\sqrt{\log\log n}\right)$.
\end{theorem}

\section{Adaptive asymptotic anytime-valid SCR}\label{sec:adaptive}
\subsection{Interior analysis}\label{sec:adaptive-interior}
The constant width of the proposed non-adaptive anytime-valid SCRs in Section \ref{sec:nonadaptive} does not reflect the heteroscedastic
structure of the empirical distribution function: the variance of $F_n(x)$ is
proportional to $F^\star(x)\{1-F^\star(x)\}$.  %
In this section, we  turn to construct adaptive anytime-valid SCRs, by scaling the
empirical fluctuation at a point $x$ using its natural standard deviation
$[F^\star(x)\{1-F^\star(x)\}]^{1/2}$.  Such a normalization is attractive because
it produces narrower intervals in regions where the distribution function is close
to zero or one.

Nevertheless, on the full interval, the normalization becomes singular near the endpoints. Since $K(n,\cdot)/\sqrt n$ is a standard Brownian bridge,  for any fixed $n$, \begin{align*}
    \sup_{0<u<1}\frac{|K(n,u)|}{\sqrt{nu(1-u)}}=\infty,\quad a.s.
\end{align*}
 This motivated us to consider adaptive SCRs over an interior interval.
Let the cutoffs be deterministic, $0<r_{m,k}\le r_0<1/2$, and let
$r_{m,k}\to0$ as $k\to\infty$ for each fixed $m$.  We use the following cutoff condition: for constants $c_r>0$ and $N_0<\infty$ independent
of $m,k$,
\(
N_{m,k}r_{m,k}\ge c_r\{\log(eN_{m,k})\}^{\gamma}\)
 whenever \(N_{m,k}\ge N_0.\)
Then, the interior interval is given by
\(
    I_{m,k}=[r_{m,k},1-r_{m,k}],
\)
which eventually contains every compact subinterval of
$(0,1)$ for fixed $m$.
For theoretical statements, the corresponding nonrandom domain on the
observation scale is
\(
\mathcal X^\star_{m,k}=\{x\in\mathbb R:F^\star(x)\in I_{m,k}\}.
\)

\begin{theorem} \label{THM:adaptive}
Suppose the lower-cutoff condition holds with $\gamma\ge4$.  For any $\alpha\in(0,1)$,
\begin{equation}\label{eq:adaptive}\begin{split}
     \mathcal C_{m,n} ^{{\mathrm{A}}}
    =
    \left\{
    f\in\ell^\infty(\mathbb R):
    L_{m,n}(x;\alpha\pi_{k(n)})\leq f(x)\leq U_{m,n}(x;\alpha\pi_{k(n)}),
    \ \forall x\in\mathcal X^\star_{m,k(n)}\right\},
    \quad n\ge m,
\end{split}\end{equation}
is an $(1-\alpha)$ asymptotic anytime-valid SCR for
$F^\star$ over $x\in\mathcal X^\star_{m,k(n)}$,
where \begin{align*}
    U_{m,n}(x;\delta), L_{m,n}(x;\delta)       &
=
\frac{
F_n(x)+ {\{Q_{m,k(n)}^{\dagger}(\delta)\}^2}/{(2n)}
}{
1+ {\{Q_{m,k(n)}^{\dagger}(\delta)\}^2}/{n}
}\\&\pm\frac{
Q_{m,k(n)}^{\dagger}(\delta)
\sqrt{
 {F_n(x)\{1-F_n(x)\}}/{n}
+
 {\{Q_{m,k(n)}^{\dagger}(\delta)\}^2}/{(4n^2)}
}}{1+ {\{Q_{m,k(n)}^{\dagger}(\delta)\}^2}/{n}},
\end{align*}
 and
\begin{equation*}
    Q_{m,k}^{\dagger}(\delta)
    =\inf\left\{x:\Pbb\left(\sup_{n\in E_{m,k}}\sup_{r_{m,k}\le u\le1-r_{m,k}}
    \frac{|K(n,u)|}{\sqrt {u(1-u)n}}>x\right)\le\delta\right\}.
\end{equation*}
Moreover,
\[
U_{m,n}(x;\alpha\pi_{k(n)})-L_{m,n}(x;\alpha\pi_{k(n)})
=\O\left\{
\sqrt{\frac{F_n(x)\{1-F_n(x)\}\log\log n}{n}}
+\frac{\log\log n}{n}
\right\}
\]
uniformly in $x$, and hence the global width is
$\O\{\sqrt{\log\log n/n}\}$.
\end{theorem}

The upper and lower bounds in Theorem~\ref{THM:adaptive} are obtained by a direct inversion of the
adaptive empirical process inequality.  For any fixed \(x\) and some $a_n\geq 0$, the standardized bound has the form
\(
    |F_n(x)-F^\star(x)|
    \leq a_n \sqrt{ {F^\star(x)\{1-F^\star(x)\}}/{n}}.
\)
As the variance term involves the unknown \(F^\star(x)\), this inequality cannot be
written simply as a symmetric interval around \(F_n(x)\).  Solving the resulting
quadratic inequality in \(F^\star(x)\) yields the Wilson-type lower and upper bounds stated
in Theorem~\ref{THM:adaptive}.

The following theorem identifies a fundamental limitation of the
variance-standardized construction as in Theorem~\ref{THM:adaptive}:
on the full probability interval $[0,1]$, any common deterministic
critical value of order $\O(\sqrt{\log n})$ leads to
coverage failures infinitely often almost surely.
For the two-sided analogue of \eqref{eq:record-limsup}, see
\citet[Theorem~4.1]{Einmahl1987} with $d=1$, $\nu=1/2$ and
$a_n=1/(n\log n)$ for $n\ge2$.

\begin{theorem} \label{THM:no}
\label{thm:record}
Let $U_i\iid\Unif(0,1)$ and $G_n$ be the ECDF.
Then
\begin{equation}
\label{eq:record-limsup}
    \limsup_{n\to\infty}\sup_{0<u<1}
    \frac{\sqrt n\{G_n(u)-u\}}{\sqrt{u(1-u)\log n}}=\infty
    \qquad \as.
\end{equation}
Consequently, for every deterministic sequence $b_n=O(\sqrt{\log n})$, the full-interval  region
\[
    |F_n(x)-F(x)|\le b_n\sqrt{\frac{F(x)\{1-F(x)\}}{n}},
    \quad x\in\mathbb R,
\]
fails infinitely often almost surely.  %
\end{theorem}

The next theorem gives direct asymptotic anytime-valid coverage under the uniform
lower-cutoff condition with $\gamma>4$.
\begin{theorem}\label{THM:adaptive_CR}
Suppose the uniform lower-cutoff condition holds with $\gamma>4$.
For every continuous distribution function $F^\star$ and every
$\alpha\in(0,1)$,
\[
\liminf_{m\to\infty}
\mathbb P\left\{
\forall n\ge m,\ \forall x\in\mathcal X^\star_{m,k(n)}:
L_{m,n}(x;\alpha\pi_{k(n)})
\le F^\star(x)\le
U_{m,n}(x;\alpha\pi_{k(n)})
\right\}
\ge1-\alpha.
\]
\end{theorem}

\subsection{A full-domain completion}\label{sec:full-domain}

To proceed, we construct a full-domain SCR by combining a regularized Gaussian inversion
with exact empirical-rank bounds. The former extends local variance adaptation
toward the endpoints, while the latter gives sharper limits at small
empirical counts.
We retain the epochs $E_{m,k}$, starting times $N_{m,k}$, and spending weights
$\pi_k$ from Section~\ref{sec:nonadaptive}. For $0<\xi<1$ and $0<r_0<1/4$,
set
\(
  r_{m,k}=\min\{r_0,N_{m,k}^{-\xi}\}.
\)
This choice satisfies the lower-cutoff condition of
Theorem~\ref{THM:adaptive}, and the restriction $r_0<1/4$ keeps the left and
right transition regions disjoint. For
$p\in[0,1]$, we write $p_*=\min(p,1-p)$.

As a baseline, we combine the variance-adaptive Gaussian bound
of Section~\ref{sec:adaptive-interior} on the interior
$I_{m,k}=[r_{m,k},1-r_{m,k}]$ with the unstandardized
Kiefer-process bound of Section~\ref{sec:nonadaptive} on the tails.
We split the epoch-wise error allowance in proportion
to the lengths of these regions:
\(
\delta_{m,k}^{I}=\alpha\pi_k(1-2r_{m,k}),
\,\,
\delta_{m,k}^{T}=2\alpha\pi_k r_{m,k}.
\)
Let $Q_{m,k}^{T}$ denote the upper $\delta_{m,k}^{T}$
quantile of
\[
\sup_{t\in E_{m,k}}
\sup_{\substack{p\in[0,1]\\p_*\le r_{m,k}}}
\frac{|K(t,p)|}{\sqrt{t}}.
\]
Inverting the two Gaussian inequalities on their
respective probability regions yields
\begin{equation}\label{eq:full-anchor}
\begin{split}
A_n\{nF_n(x)\}=\operatorname{hull}\Bigl(
&\bigl\{p\in I_{m,k}:\sqrt n\,|p-F_n(x)|
\le Q_{m,k}^{\dagger}(\delta_{m,k}^{I})
\sqrt{p(1-p)}\bigr\}\\
&\quad\cup
\bigl\{p\in[0,1]:p_*\le r_{m,k},\
\sqrt n\,|p-F_n(x)|
\le Q_{m,k}^{T}\bigr\}\Bigr).
\end{split}
\end{equation}
Here, $\operatorname{hull}(S)=[\inf S,\sup S]$
ensures a connected interval. Although this construction
extends Gaussian inference to the full domain,
the tail allowance $Q_{m,k}^{T}/\sqrt n$ is constant
within each tail and does not adapt to the vanishing
Bernoulli variance near the endpoints.

To extend variance adaptation into the tails while avoiding
singularities at the endpoints, define
\[
a_{m,k}=\min\left\{r_{m,k},
\frac{\ell(N_{m,k})^4}{N_{m,k}}\right\},
\qquad
v_a(p)=\sqrt{\max\{p(1-p),a(1-a)\}}.
\]
The regularized standard deviation agrees with
$\sqrt{p(1-p)}$ for $p_*\ge a$ and is bounded below
by $\sqrt{a(1-a)}$ otherwise.
We emphasize that
the cutoffs $r_{m,k}$ and $a_{m,k}$ serve distinct purposes.
The former determines the interior region where the Gaussian
approximation of Theorem~\ref{THM:adaptive} applies, while
the latter regularizes the standard deviation near the endpoints.
As $a_{m,k}\ll r_{m,k}$, the localized Gaussian approximation
extends variance adaptation beyond the original interior region.

Let $\beta_m=\sum_{k\ge0}\delta_{m,k}^{T}$ and choose
weights $\omega_i\propto\{(i+2)\log^2(i+2)\}^{-1}$,
$i\ge0$, normalized to sum to one. Set
$d_{m,k}=\beta_m\omega_k/8$ and define $q_{m,k}^{B}$
as the larger of the upper $d_{m,k}$ quantiles of
\[
\sup_{\substack{t\in E_{m,k}\\
a_{m,k}\le p_*\le2r_{m,k}}}
\frac{|K(t,p)|}{\sqrt{tp(1-p)}}
\qquad\text{and}\qquad
\sup_{\substack{t\in E_{m,k}\\
p_*\le a_{m,k}}}
\frac{|K(t,p)|}
{\sqrt{t a_{m,k}(1-a_{m,k})}}.
\]
Accounting for both suprema under the two marginal
Kiefer couplings gives a total error allowance of
at most $4\sum_{k\ge0}d_{m,k}=\beta_m/2$.

The bridge and interior calibrations overlap on
$r_{m,k}\le p_*\le2r_{m,k}$, where both use the
standard deviation $\sqrt{p(1-p)}$. We interpolate
their critical values over this region by setting
\[
q_{m,k}(p)=
\begin{cases}
q_{m,k}^{B}, & p_*\le r_{m,k},\\[2pt]
q_{m,k}^{B}
+\dfrac{p_*-r_{m,k}}{r_{m,k}}
\bigl\{Q_{m,k}^{\dagger}(\delta_{m,k}^{I})
-q_{m,k}^{B}\bigr\},
& r_{m,k}<p_*<2r_{m,k},\\[4pt]
Q_{m,k}^{\dagger}(\delta_{m,k}^{I}),
& p_*\ge2r_{m,k}.
\end{cases}
\]
On the overlap, simultaneous validity of the two
Gaussian bounds also ensures validity of their convex
combination. The resulting regularized Gaussian
interval is
\begin{equation}\label{eq:full-bridge}
G_{m,n}\{F_n(x)\}
=\operatorname{hull}\left\{
p\in[0,1]:
\sqrt n\,|p-F_n(x)|
\le q_{m,k}(p)v_{a_{m,k}}(p)
\right\}.
\end{equation}

The variance regularization avoids singularities at the
endpoints, but the bound remains of order
$\ell(n)^{5/2}/n$ for fixed $m$, since
$a_{m,k}\asymp\ell(n)^4/n$ and
$q_{m,k}^{B}\asymp\sqrt{\ell(n)}$.
Sharper limits at small empirical counts can be obtained
from exact binomial tail bounds.
To ensure simultaneous validity over time, partition the
integers from $\tau_0$ onward into finer blocks
$[A,B]=[\tau_i,\tau_{i+1}-1]$, where
\[
\tau_i=
\left\lceil
\exp\left\{\frac{i+16}{\log^2(i+16)}\right\}
\right\rceil,
\qquad i\ge0.
\]
For $n\in[A,B]$, the empirical counts satisfy
\(
AF_A(x)\le nF_n(x)\le BF_B(x).
\)
Consequently, one-sided binomial bounds at times $A$ and
$B$ provide upper and lower limits, respectively, based
only on the current empirical count.

For each nonempty block, let
\(
w_h= 1/\{(h+1)(h+2)\},\,\,
c_{i,h}=\log \{{8}/{(\beta_m\omega_i w_h)}\},
\)
where $\beta_m/2$ is the total error budget for the
rank bounds. Write
\[
\operatorname{kl}(u,p)
=u\log\frac{u}{p}
+(1-u)\log\frac{1-u}{1-p}
\]
for the Bernoulli Kullback--Leibler divergence. Define the upper and
lower roots by
\[
\begin{aligned}
A\operatorname{kl}\left(\frac{h}{A},u_{i,h}\right)
&=c_{i,h},
&&u_{i,h}>\frac{h}{A},\quad 0\le h<A,\\
B\operatorname{kl}\left(\frac{h}{B},l_{i,h}\right)
&=c_{i,h},
&&l_{i,h}<\frac{h}{B},\quad 1\le h\le B,
\end{aligned}
\]
and set $u_{i,h}=1$ for $h\ge A$ and $l_{i,0}=0$.
Since a current count of $h$ also guarantees at least
$h'$ observations at or below the threshold for every
$h'\le h$, we may strengthen the lower limit by setting
\(
\bar l_{i,h}=\max_{0\le h'\le h}l_{i,h'}.
\)
Applying the same bounds to the complementary counts
gives the rank interval
\begin{equation}\label{eq:full-rank}
T_n(h)=
\left[
\max\{\bar l_{i,h},1-u_{i,n-h}\},
\min\{u_{i,h},1-\bar l_{i,n-h}\}
\right],
\qquad A\le n\le B.
\end{equation}
Before $\tau_0$, set $T_n(h)=[0,1]$.
The weights satisfy $\sum_{h\ge0}w_h=1$, and the
allocation across blocks, ranks, and four one-sided
bounds yields
\[
\mathbb P_{F^\star}\left\{
F^\star(x)\in T_n\{nF_n(x)\}
\text{ for all }n\ge m,\ x\in\mathbb R
\right\}
\ge1-\beta_m/2.
\]

At zero empirical count,
\[
u_{i,0}=1-\exp(-c_{i,0}/A)
\sim\frac{\ell(n)}{n},
\]
since $A\sim n$ and $c_{i,0}\sim\ell(n)$ for fixed $m$.
This attains the sharp endpoint scale, improving upon
the order $\ell(n)^{5/2}/n$ of the regularized Gaussian bound.

\medskip
\noindent\textbf{Final confidence sequences.}
We combine the Gaussian and rank bounds while retaining
the baseline interval $A_n$ at central empirical ranks.
Fix $0<\varepsilon<1/2$ and, for each integer
$h=0,\ldots,n$, define
\[
J_n(h)=
\begin{cases}
A_n(h),
& \varepsilon\le h/n\le1-\varepsilon,\\[2pt]
A_n(h)\cap G_{m,n}(h/n)\cap T_n(h),
& \text{otherwise}.
\end{cases}
\]
Although each $J_n(h)$ contains $h/n$, switching between
the central and tail constraints may violate monotonicity
of the interval endpoints across empirical ranks.
We therefore take the smallest enlargement whose
lower and upper endpoints are both nondecreasing in $h$:
\begin{equation}\label{eq:full-monotone}
\begin{aligned}
L^P(h)&=\min_{h\le h'\le n}\inf J_n(h'),\\
U^P(h)&=\max_{0\le h'\le h}\sup J_n(h'),
\qquad h=0,\ldots,n.
\end{aligned}
\end{equation}
 At threshold
$x$, the reported confidence interval is
\(
\left[
L^P\{nF_n(x)\},
U^P\{nF_n(x)\}
\right]
\),
which eventually coincides
with
\(
G_{m,n}\{F_n(x)\}\cap T_n\{nF_n(x)\}
\)
uniformly over all empirical ranks for each fixed $m$.

\begin{theorem}\label{THM:full}
Suppose that the observations are i.i.d.\ with continuous CDF $F^\star$. For every fixed integer $m\ge1$, the region
\[
\begin{split}
 \mathcal C_{m,n}=\bigl\{F\in\ell^\infty(\mathbb R):
 &L^P\{nF_n(x)\}\le F(x)\le U^P\{nF_n(x)\} \text{ for every }x\in\mathbb R\bigr\},\,\, n\ge m.
\end{split}
\]
is a $(1-\alpha)$ asymptotic anytime-valid SCR for $F^\star$.
Moreover,
\[
 \liminf_{m\to\infty}\mathbb P_{F^\star}
 \left\{F^\star\in\mathcal C_{m,n}\ \text{for all }n\ge m\right\}
 \ge1-\alpha.
\]
\end{theorem}

Write $L_{m,n}$ and $U_{m,n}$ for the lower and upper limits in
\eqref{eq:full-monotone} as functions of $x$, and set
$H^{-1}(p)=\inf\{x:H(x)\ge p\}$, with $\inf\varnothing=+\infty$.
Since inversion reverses the order of the bounds, Theorem~\ref{THM:full}
gives simultaneous confidence intervals for all quantiles:
\[
 \liminf_{m\to\infty}\mathbb P_{F^\star}\!\left\{
 U_{m,n}^{-1}(p)\le (F^\star)^{-1}(p)\le L_{m,n}^{-1}(p)
 \ \text{for all } n\ge m,\ p\in(0,1)\right\}\ge1-\alpha.
\]

\begin{theorem} \label{THM:full-widths}
Under the conditions of Theorem~\ref{THM:full}, fix $m$ and let
$h_-(j)=j/n-L^P(j)$ and $h_+(j)=U^P(j)-j/n$.
Uniformly in $x\in\mathbb R$,
\begin{equation}\label{eq:full-rate}
h_\pm\{nF_n(x)\}
=O\left(
\sqrt{\frac{F_n(x)\{1-F_n(x)\}\ell(n)}{n}}
+\frac{\ell(n)}{n}
\right).
\end{equation}
For any rank sequence $j_n/\ell(n)\to c\in[0,\infty)$,
\[
\frac{n}{\ell(n)}
\bigl(L^P(j_n),U^P(j_n)\bigr)
\longrightarrow
\bigl(a_-(c),a_+(c)\bigr),
\]
where $a_-(c)<c<a_+(c)$ solve
$a-c+c\log(c/a)=1$ for $c>0$, with
$a_-(0)=0$ and $a_+(0)=1$.
If $j_n/\ell(n)\to\infty$ and
$j_n=o\{\ell(n)^5\}$, then
\(
h_\pm(j_n)\sim {\sqrt{2j_n\ell(n)}}/{n}.
\)
The corresponding upper-tail statements follow by reflection.
\end{theorem}

Theorem~\ref{THM:full-widths} establishes variance-adaptive
widths over the full domain, including at zero empirical
count. In particular, the upper limit at zero count is asymptotic to
$\ell(n)/n$; the additive term in \eqref{eq:full-rate} is therefore
necessary.  The limiting tail widths exhibit a transition from
Poisson-type behavior at critical ranks to Gaussian-type
behavior at moderate ranks. Their sharpness is examined
in the next subsection.

\subsection{Minimax lower bounds}\label{mm:main}

We next investigate whether the tail widths of the
proposed full-domain SCR in Theorem~\ref{THM:full-widths} can be
improved by allowing more general confidence bands.
Let $\mathcal F_c$ denote the class of continuous CDFs. At each time $n$,
a procedure reports a nonempty closed interval
$[L_n(x),U_n(x)]\subseteq[0,1]$ at every threshold $x$,
based on the first $n$ observations and possibly
auxiliary randomness independent of the data.
Neither the procedure nor the distribution of any auxiliary
randomness depends on the underlying CDF $F$.
Let $\mathcal H_\alpha$ denote the class of procedures satisfying
\[
\inf_{F\in\mathcal F_c}\Pr_F
\left\{
L_n(x)\le F(x)\le U_n(x)
\text{ for all }n\ge1,\ x\in\mathbb R
\right\}
\ge1-\alpha.
\]
We measure the width of the reported interval by
$D_n(x)=U_n(x)-L_n(x)$.
For normalization, define the local empirical fluctuation scale
\(
V_n(x)=
\sqrt{ {F_n(x)\{1-F_n(x)\}\ell(n)}/{n}}.
\)

\begin{theorem}
\label{mm:main-tails}
Fix a procedure in $\mathcal H_\alpha$, $c^\star\ge0$,
$r>1$, and $\epsilon>0$.
Write $\ell=\ell(n)$ and
$S(c^\star)=a_+(c^\star)-a_-(c^\star)$.
For each row below, let $Y_n$ be the supremum of
the normalized width in the second column over
thresholds satisfying the condition in the first column.
\[
\begin{array}{lll}
\toprule
\text{Empirical count} & \text{Normalized width} & b\\
\midrule
nF_n(x)=0
& nD_n(x)/\ell
& 1\\
|nF_n(x)/\ell-c^\star|<\epsilon
& nD_n(x)/\ell
& \displaystyle
  \sup_{\{u\ge0:\,|u-c^\star|<\epsilon\}}S(u)\\
|nF_n(x)/\ell^r-1|<\epsilon
& nD_n(x)/\ell^{(r+1)/2}
& 2\sqrt{2(1+\epsilon)}\\
|nF_n(x)/\ell^r-1|<\epsilon<1
& D_n(x)/(2V_n(x))
& \sqrt{2}\\
\bottomrule
\end{array}
\]
Empty suprema are
defined as zero, and the supremum
is restricted to $V_n(x)>0$ in the last row.  For every $0<c<b$, where $b$
is the corresponding constant in the last column,
\begin{equation}\label{eq:width-risk}
\limsup_{n\to\infty}
\sup_{F\in\mathcal F_c}
\Pr_F\{Y_n>c\}
\ge1-\alpha.
\end{equation}
\end{theorem}

The lower bounds show that, even with an arbitrary center,
the width at zero empirical count cannot improve upon the
$\ell(n)/n$ scale. At critical ranks, the sharp bound is
given by the span of the Poisson roots, recovered as
$\epsilon\downarrow0$. For $1<r<5$ and $0<\epsilon<1$, the
full-domain SCR attains both moderate-rank constants at each fixed $m$:
the largest count in the window determines the absolute width, while
normalization by $2V_n(x)$ gives the same limit throughout the window.

We next turn to the polynomial interior, where both empirical
tail counts grow at least at a polynomial rate.
For fixed $0<\nu<1$, define the maximal normalized
half-diameter
\[
\mathcal R_n^\nu(B)=
\sup_{\{x:\,n^{-\nu}/2\le F_n(x)\le1-n^{-\nu}/2\}}
\frac{D_n(x)}{2V_n(x)}.
\]

\begin{theorem}\label{mm:main-interior}
For each $0<\nu<1$ and every fixed $B\in\mathcal H_\alpha$,
\eqref{eq:width-risk} holds with $Y_n=\mathcal R_n^\nu(B)$ and $b=2$.
There exists a deterministic rank-based band $B_{\alpha,\nu}\in\mathcal H_\alpha$
and deterministic $N<\infty$ and $e_n\to0$ such that
$\mathcal R_n^\nu(B_{\alpha,\nu})\le2+e_n$ on every sample path for $n\ge N$.
\end{theorem}

The preceding theorem establishes the sharp minimax constant
two for the normalized half-diameter over polynomial interiors.
The lower bound reflects the cost of simultaneous inference
over all thresholds, while its attainability is established
through an exact-honest construction based on the weighted
empirical-process law of the iterated logarithm
\citep{Csaki1977}.

For each fixed burn-in, Supplementary  Proposition~\ref{hy:row-transfer}
shows that a finite-prefix modification yields an
exact-honest band with identical intervals at all
sufficiently large times. This allows our asymptotic SCR
to be compared directly with the minimax benchmarks
established for exact-honest bands.
On polynomial interiors, however, the proposed SCR has
limiting normalized half-diameter $\sqrt{2(s+1)}$,
which exceeds the minimax constant two by approximately
$9.5\%$ under the default choice $s=1.4$.

Section~\ref{supp:intersection} in the supplementary materials  also presents an alternative
Gaussian--rank construction with near-harmonic error
spending that attains the sharp polynomial-interior
constant two. Although asymptotically sharper in this
regime, this alternative yields wider intervals than
our proposed full-domain SCR in the finite-sample
settings considered. Therefore, we retain the latter
as our main procedure and present the alternative
as a supplementary construction.

\section{Implementation}\label{sec:implementation}

\subsection{Implementation of \texorpdfstring{\(Q_{m,k}^\dagger\)}{adaptive critical values}}\label{sec:5.1}
Note that direct simulation from the original expression of $Q_{m,k}^\dagger$ is inconvenient for two
reasons. First, the index \(n\) ranges over many discrete monitoring times
within each epoch. Second, near the endpoints \(u=0\) and \(u=1\), the factor
\(\{u(1-u)\}^{-1/2}\) amplifies the local fluctuations, making a uniform grid
in the original \(u\)-scale inefficient and potentially unstable.
To address these issues, we introduce an  Ornstein-Uhlenbeck (OU) sheet representation below, which is particularly useful for numerical implementation.

Observe that the variance-stabilized Kiefer process admits a convenient representation after
a log-time and logit transformation. Specifically, for \(t>0\) and \(u\in(0,1)\), write $\tau=\log t$,  $y=\operatorname{logit}(u)=\log\{u/(1-u)\}$, and
define
\[
    Z^\dagger(\tau,y)
    =
    \frac{K(e^\tau,\operatorname{logit}^{-1}(y))}
    {\sqrt{e^\tau \operatorname{logit}^{-1}(y)\left\{1-\operatorname{logit}^{-1}(y)\right\}} } .
\]
Then, \(Z^\dagger(\tau,y)\) is  a stationary
mean-zero OU sheet, satisfying
\[
    \operatorname{Cov}\{Z^\dagger(\tau,y),Z^\dagger(\tau',y')\}
    =
    \exp\left\{
    -\frac{|\tau-\tau'|+|y-y'|}{2}
    \right\}.
\]

The theoretical quantile uses the actual integer monitoring times.
For each nonempty epoch, $1\le n/N_{m,k}<\eta$.
After translating log time and logit space, its index set is contained in
\[
R_{m,k}^\dagger=[0,\log\eta]\times
\left[0,2\log\frac{1-r_{m,k}}{r_{m,k}}\right].
\]
The continuous-rectangle supremum therefore gives a conservative
enlargement, with exact inclusion of all monitoring points even after
rounding the epoch endpoints.
Numerical certification requires control of the discretization error in both
coordinates and the Monte Carlo error in the estimated quantile.

Moreover, on a tensor-product grid in \((\tau,y)\), the covariance matrix has
the Kronecker product structure.
This makes simulation substantially more efficient than directly simulating
the high-dimensional Kiefer covariance matrix. One may either apply Cholesky
decompositions to the two smaller covariance matrices separately, or exploit
the Markov/AR(1) structure of the OU process along each coordinate.

For each Monte Carlo replication, we simulate the OU sheet on a finite grid in
$R_{m,k}^\dagger$ and take the largest absolute grid value. The empirical
$(1-\delta)$ quantile of these maxima approximates the continuous-rectangle
critical value.

\subsection{Implementation of \texorpdfstring{\(Q_{m,k}\)}{non-adaptive critical values}}

The non-adaptive critical value \(Q_{m,k}(\delta)\) can be simulated in a similar  way. In this case, only the log-time transformation is needed. Define
$ Z(\tau,u)= {K(e^\tau,u)}/{\sqrt{e^\tau}}$.
Then, \(Z(\tau,u)\) is   stationary in the log-time coordinate and has the usual
Brownian-bridge covariance in the \(u\)-coordinate, with covariance
\[
    \operatorname{Cov}\{Z(\tau,u),Z(\tau',u')\}
    =
    \exp\left\{- {|\tau-\tau'|}/{2}\right\}
    \{(u\wedge u')-uu'\}.
\]

The same grid calculation on $[0,\log\eta]\times[0,1]$ gives a numerical
approximation to the continuous-rectangle critical value for the equal-width SCR.

\subsection{Online implementation}
\label{sec:online}

The proposed SCRs in Sections~\ref{sec:nonadaptive}--\ref{sec:adaptive} admit a direct online implementation.  The key observation is that the Gaussian
critical values are independent of the observed data and remain fixed within
each epoch.  Hence, they only need to be calibrated when the monitoring process
enters a new epoch.

For epoch $k$, store $Q_{m,k}(\alpha\pi_k)$ for the equal-width SCR
and $Q^\dagger_{m,k}(\alpha\pi_k)$ for the interior SCR. The full-domain
SCR uses $Q^\dagger_{m,k}(\delta^I_{m,k}),Q^T_{m,k},q^B_{m,k}$ from Section~\ref{sec:full-domain}.
When the process first enters epoch $E_{m,k}$, the lookup table is
extended by one row, and the same critical values are reused for every
$n\in E_{m,k}$.  Since
\(
    k(n)
    =
    \left\lfloor\log_\eta(n/m)\right\rfloor,
\)
the number of critical-value updates required up to time $n$ is only
$\O(\log n)$.

\begin{algorithm}[ht!]
\caption{Online construction of the proposed SCRs}
\label{alg:online-scr}
\begin{algorithmic}[1]
\State Initialize an empty critical-value table $\mathcal Q$
\State Initialize the empirical CDF $F_m$
\For{$n=m,m+1,m+2,\ldots$}
    \If{$n>m$}
    \State Observe $X_n$ and update
    \[
        F_n(x)
        =
        \frac{n-1}{n}F_{n-1}(x)
        +
        \frac{1}{n}\mathbf 1\{X_n\le x\}
    \]
    \EndIf
        \State Set $
            k=k(n)
            =
            \left\lfloor
            \log_\eta(n/m)
            \right\rfloor$
        \If{epoch $k$ is not contained in $\mathcal Q$}
            \State Calibrate
            $Q_{m,k}(\alpha\pi_k)$, $Q^\dagger_{m,k}(\alpha\pi_k)$,
            and the full-domain values $Q^\dagger_{m,k}(\delta^I_{m,k}),Q^T_{m,k},q^B_{m,k}$
            \State Append these critical values to $\mathcal Q$
        \EndIf
        \State Retrieve the critical values associated with epoch $k$
        \State For the equal-width or interior SCR, use
        Theorem~\ref{THM:NonAdaptive_exact} or \ref{THM:adaptive}, respectively
        \State For the full-domain SCR, use \eqref{eq:full-monotone} at rank $h=nF_n(x)$
        \State Output the current SCR
\EndFor
\end{algorithmic}
\end{algorithm}

The calibration can be further simplified for the non-adaptive asymptotic anytime-valid SCR.  After the
log-time transformation, the Gaussian rectangle is
$[0,\log\eta]\times[0,1]$ for every epoch. The distribution of its continuous
supremum is common across $k$, so one may simulate on the same grid
once and subsequently extract the required $(1-\alpha\pi_k)$-quantiles as new
epochs arrive.
 For the adaptive asymptotic anytime-valid SCR, the transformed spatial interval depends
on $r_{m,k}$ and expands with $k$, so its critical values are  updated
epoch by epoch.

In practice, when the critical values are approximated by Monte Carlo
simulation, the Gaussian draws can be cached and enlarged on demand.
As increasingly extreme quantiles are required, additional Gaussian
replications may be appended without discarding the previously generated
draws.  For the $k$th epoch, let $B_k$ denote the number of Monte Carlo
replications used to estimate
$Q_{m,k}(\alpha\pi_k)$,
$Q^\dagger_{m,k}(\alpha\pi_k)$, and
$Q^\dagger_{m,k}(\delta^I_{m,k})$.
A natural requirement for reliably estimating these increasingly extreme
quantiles is
\(
    B_k\pi_k \to \infty.
\)
For the tail critical value
$Q^T_{m,k}$, let $B'_k$ denote the corresponding number of
Monte Carlo replications.  In this case, the analogous requirement becomes
\(
    B'_k r_{m,k}\pi_k \to \infty.
\)
Since
\(
    \pi_k={(k+1)^{-s}}/{\zeta(s)}
\), the first condition is
equivalently
\(
    B_k(\log n)^{-s}\to\infty
\), with $n\in E_{m,k}$.
For the cutoff of Section~\ref{sec:full-domain},
$r_{m,k}\asymp n^{-\xi}$ at fixed $m$ and $\eta$, so the second
condition becomes $B'_k n^{-\xi}(\log n)^{-s}\to\infty$.

\section{Simulation studies}
\label{sec:simulation}

In this section, we investigate the finite-sample performance of the proposed
asymptotic anytime-valid SCRs.

\subsection{Simulation design}\label{sec:simulation-design}
Throughout the simulations, we set
\[
m=100,\quad \eta=2,\quad s=1.4,\quad
\xi=0.51,\quad r_0=0.05,\quad
\varepsilon=0.05,\quad \alpha=0.05.
\]
These settings are also used in the flight-delay analysis.
The maximum sample size is $n_{\max}=100,000$,
and each design uses $B=500$ independent data replications.

{\emergencystretch=1em
For the critical values of the proposed procedures, we approximate the
Gaussian suprema appearing in $Q_{m,k}$, $Q^\dagger_{m,k}$, and
$Q^T_{m,k}$ by Monte Carlo simulation. In the reported simulations, we use
$50,000$ Gaussian Monte Carlo draws. The transformed log-time coordinate is
discretized using $11$ grid points. For $Q^\dagger_{m,k}$ we use $101$
interior logit points, and for $Q^T_{m,k}$ we use $50$ points on each
probability tail.
The calibration of $q^B_{m,k}$ uses $101$ points on each logit bridge
interval, its breakpoints, and $50$ points on each extreme tail.
At bridge level $d_{m,k}$, we use
$B^B_k=\max\{200000,\lceil20/d_{m,k}\rceil\}$ draws and empirical quantile rank
$\lceil(B^B_k+1)(1-d_{m,k})\rceil$.
The results use plug-in finite-grid quantiles, with reported Monte Carlo
uncertainty conditional on these calibrated values. Cumulative
coverage is evaluated at the monitored sample sizes.\par}

For the full-domain procedure the initial split is proportional to the
lengths of the interior and tail regions. Under these settings, the pooled tail budget is
$\beta_{100}\simeq0.00288$. Half of this pooled tail budget goes
to the rank constraints and half to Gaussian bridge calibration.

The following two distributions are considered.

\begin{itemize}
    \item[(i)] A distribution supported on $[0,1]$: following \citet{clerico2026uniform}, we consider the distribution function $F^\star(x)=\sin^6\left({\pi\sqrt{x}}/{2}\right)$ for $0\leq x\leq 1$.
For this design, all numerical evaluations are carried out on $x\in[0,1]$.
\item[(ii)]  A standard normal distribution: to examine the performance for a distribution with unbounded support, we also set $F^\star(x)=\Phi(x)$,
where $\Phi(\cdot)$ denotes the standard normal distribution function. For numerical
integration and graphical presentation, we restrict the $x$-domain to
$[-3,3]$. This interval contains approximately $99.7\%$ of the probability
mass of the standard normal distribution.
\end{itemize}

For both designs, the empirical CDF and the confidence limits used in the
Monte Carlo evaluation are computed on a grid of $201$ equally spaced
$x$-values over the corresponding numerical domain.

\subsection{Compared procedures}

We consider three comparison settings corresponding to the non-adaptive,
adaptive-interior, and full-domain constructions.

\paragraph{Case 1: non-adaptive SCR.}
We compare the equal-width SCR proposed in Section~\ref{sec:nonadaptive},
denoted by \textsc{Ours-NA}, with the confidence sequence of
\citet[Theorem~2]{howard2022sequential}.

\paragraph{Case 2: adaptive SCR.}
We compare the adaptive SCR on the interior region proposed in Section~\ref{sec:adaptive-interior}, denoted by
\textsc{Ours-A}, with the double-stitching band of
\citet[supplement, Theorem~S1]{howard2022sequential}
(HR-Thm5; Theorem~5 in the preprint) and the
confidence band of \citet{clerico2026uniform}. Since our adaptive theory is
established over the interior probability region, all coverage and area
comparisons in this case are restricted to
\[
    \mathcal X^\star_{m,k}
    =\{x:F^\star(x)\in I_{m,k}\}.
\]

\paragraph{Case 3: full-domain completion.}
In Case~3, \textsc{Ours-Full} denotes our full-domain SCR
$[L^P(nF_n(x)),U^P(nF_n(x))]$ in \eqref{eq:full-monotone}, with
$\varepsilon=0.05$. We compare it over the entire numerical domain with
HR-Thm5 and
\citet{clerico2026uniform} (CFR). The full-domain rule was selected in
an exploratory comparison of four tail constructions with prespecified
tuning. The shared-path results below describe the selected rule.

We report two numerical performance measures.
First, at each monitored sample size $n$, we estimate the cumulative
miscoverage probability on the spatial grid for the corresponding case by
\[
    \widehat p(n)
    =
    \frac{1}{B}
    \sum_{b=1}^B
    \mathbf 1
    \left\{
    \text{the band in replication }b\text{ misses }F^\star
    \text{ at a monitored time }t\leq n
    \right\}.
\]
Second, we measure the size of a confidence region by its integrated width.
For a band $[L_n(x),U_n(x)]$ on a domain $\mathcal X$, we define
\[
    \operatorname{IW}_n
    =
    \int_{\mathcal X}
    \{U_n(x)-L_n(x)\}\,dx.
\]
In Cases~1 and~3, we integrate over the entire numerical domain. In
Case~2, we integrate over its intersection with $\mathcal X^\star_{m,k(n)}$.
We report the Monte Carlo average of $\operatorname{IW}_n$ at the selected sample sizes
\[
\{100,200,300,400,600,800,1000,1200,2000,5000,
10000,20000,50000,100000\}.
\]
For our full-domain SCR in Case~3, we also evaluate coverage over every
order-statistic gap on the full monitoring grid
(Supplementary Lemma~\ref{lem:rg-PIT}).

\subsection{Results}
\begin{figure}
\centering
\includegraphics[width=\linewidth]{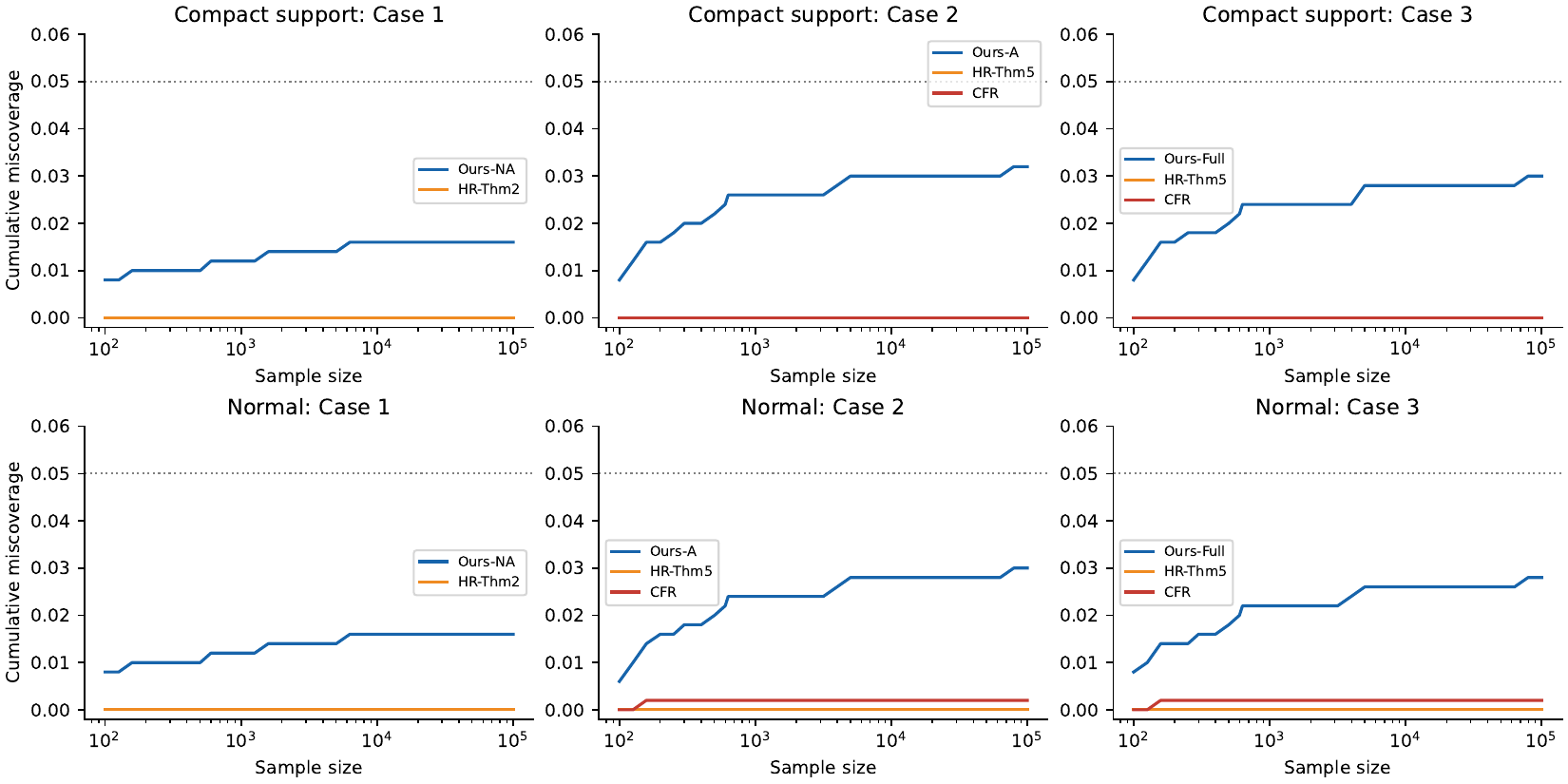}
\caption{Cumulative miscoverage probabilities. The top and bottom rows correspond to
$F^\star(x)=\sin^6\left({\pi\sqrt{x}}/{2}\right)$ and
$F^\star(x)=\Phi(x)$, respectively, and the three columns correspond to
Cases 1--3. The solid blue curves are the proposed procedures
(\textsc{Ours-NA}, \textsc{Ours-A}, and \textsc{Ours-Full} across the
three columns); the solid orange curves are HR-Thm2 in Case~1 and HR-Thm5 in
Cases~2--3; and the solid red curves in Cases~2--3 are CFR.
The horizontal dotted line is the nominal level $\alpha=0.05$.}
\label{fig:mis}
\end{figure}

Figure \ref{fig:mis} reports the cumulative miscoverage probabilities over the monitored sample sizes. For both data-generating distributions and in all three cases, the proposed SCRs remain below the nominal level $\alpha=0.05$ at the monitored times. However, the nonasymptotic benchmark procedures are generally more conservative, with miscoverage probabilities very close to zero in several settings.

\begin{table}[p]
\centering
\caption{Monte Carlo average areas of the confidence regions under
$F^\star(x)=\sin^6(\pi\sqrt{x}/2)$.}
\label{tab:sim-area-sin6}
\scriptsize
\setlength{\tabcolsep}{2.3pt}
\renewcommand{\arraystretch}{0.88}
\begin{tabular}{r cc ccc ccc}
\toprule
& \multicolumn{2}{c}{Case 1: Non-adaptive}
& \multicolumn{3}{c}{Case 2: Adaptive}
& \multicolumn{3}{c}{Case 3: Full-domain}\\
\cmidrule(lr){2-3}\cmidrule(lr){4-6}\cmidrule(lr){7-9}
$n$ & Ours-NA & HR-Thm2 & Ours-A & HR-Thm5 & CFR
& Ours-Full & HR-Thm5 & CFR\\
\midrule
100 & \textbf{0.268} & 0.374 & \textbf{0.194} & 0.386 & 0.240 & \textbf{0.2480} & 0.5203 & 0.2844 \\
200 & \textbf{0.213} & 0.284 & \textbf{0.150} & 0.280 & 0.180 & \textbf{0.1870} & 0.3688 & 0.2093 \\
300 & \textbf{0.177} & 0.240 & \textbf{0.123} & 0.229 & 0.151 & \textbf{0.1514} & 0.2970 & 0.1745 \\
400 & \textbf{0.161} & 0.212 & \textbf{0.112} & 0.200 & 0.135 & \textbf{0.1345} & 0.2538 & 0.1533 \\
600 & \textbf{0.134} & 0.178 & \textbf{0.091} & 0.163 & 0.112 & \textbf{0.1092} & 0.2027 & 0.1274 \\
800 & \textbf{0.120} & 0.157 & \textbf{0.085} & 0.145 & 0.102 & \textbf{0.0965} & 0.1727 & 0.1116 \\
1000 & \textbf{0.108} & 0.142 & \textbf{0.076} & 0.129 & 0.092 & \textbf{0.0862} & 0.1525 & 0.1008 \\
1200 & \textbf{0.099} & 0.131 & \textbf{0.069} & 0.118 & 0.085 & \textbf{0.0786} & 0.1379 & 0.0926 \\
2000 & \textbf{0.080} & 0.104 & \textbf{0.056} & 0.093 & 0.069 & \textbf{0.0614} & 0.1043 & 0.0732 \\
5000 & \textbf{0.053} & 0.068 & \textbf{0.036} & 0.059 & 0.046 & \textbf{0.0388} & 0.0640 & 0.0479 \\
10000 & \textbf{0.038} & 0.049 & \textbf{0.027} & 0.042 & 0.034 & \textbf{0.0282} & 0.0446 & 0.0347 \\
20000 & \textbf{0.027} & 0.035 & \textbf{0.019} & 0.030 & 0.025 & \textbf{0.0197} & 0.0314 & 0.0251 \\
50000 & \textbf{0.018} & 0.023 & \textbf{0.012} & 0.019 & 0.016 & \textbf{0.0126} & 0.0198 & 0.0163 \\
100000 & \textbf{0.013} & 0.016 & \textbf{0.009} & 0.014 & 0.012 & \textbf{0.0090} & 0.0141 & 0.0118 \\
\bottomrule
\end{tabular}

\vspace{0.6em}
\caption{Monte Carlo average areas of the confidence regions under $F^\star(x)=\Phi(x)$.}
\label{tab:sim-area-normal}
\begin{tabular}{r cc ccc ccc}
\toprule
& \multicolumn{2}{c}{Case 1: Non-adaptive}
& \multicolumn{3}{c}{Case 2: Adaptive}
& \multicolumn{3}{c}{Case 3: Full-domain}\\
\cmidrule(lr){2-3}\cmidrule(lr){4-6}\cmidrule(lr){7-9}
$n$ & Ours-NA & HR-Thm2 & Ours-A & HR-Thm5 & CFR
& Ours-Full & HR-Thm5 & CFR\\
\midrule
100 & \textbf{1.502} & 2.092 & \textbf{0.926} & 1.851 & 1.064 & \textbf{1.3636} & 2.9557 & 1.3738 \\
200 & \textbf{1.195} & 1.589 & \textbf{0.716} & 1.343 & 0.800 & 1.0147 & 2.0768 & \textbf{1.0116} \\
300 & \textbf{0.997} & 1.344 & \textbf{0.588} & 1.100 & 0.673 & \textbf{0.8154} & 1.6602 & 0.8449 \\
400 & \textbf{0.910} & 1.191 & \textbf{0.534} & 0.964 & 0.601 & \textbf{0.7212} & 1.4109 & 0.7439 \\
600 & \textbf{0.758} & 1.001 & \textbf{0.437} & 0.782 & 0.503 & \textbf{0.5846} & 1.1180 & 0.6196 \\
800 & \textbf{0.681} & 0.883 & \textbf{0.415} & 0.721 & 0.467 & \textbf{0.5150} & 0.9473 & 0.5438 \\
1000 & \textbf{0.615} & 0.801 & \textbf{0.371} & 0.641 & 0.422 & \textbf{0.4601} & 0.8336 & 0.4914 \\
1200 & \textbf{0.566} & 0.739 & \textbf{0.339} & 0.583 & 0.389 & \textbf{0.4199} & 0.7513 & 0.4523 \\
2000 & \textbf{0.457} & 0.590 & \textbf{0.278} & 0.467 & 0.320 & \textbf{0.3270} & 0.5641 & 0.3586 \\
5000 & \textbf{0.305} & 0.391 & \textbf{0.183} & 0.301 & 0.217 & \textbf{0.2061} & 0.3427 & 0.2358 \\
10000 & \textbf{0.223} & 0.285 & \textbf{0.136} & 0.217 & 0.161 & \textbf{0.1489} & 0.2379 & 0.1713 \\
20000 & \textbf{0.162} & 0.207 & \textbf{0.098} & 0.156 & 0.119 & \textbf{0.1038} & 0.1666 & 0.1243 \\
50000 & \textbf{0.106} & 0.136 & \textbf{0.064} & 0.101 & 0.079 & \textbf{0.0663} & 0.1050 & 0.0811 \\
100000 & \textbf{0.077} & 0.098 & \textbf{0.046} & 0.072 & 0.057 & \textbf{0.0471} & 0.0744 & 0.0586 \\
\bottomrule
\end{tabular}
\end{table}

 Tables \ref{tab:sim-area-sin6}-\ref{tab:sim-area-normal}  compare the Monte Carlo average areas of the confidence regions. In Case~1, the proposed non-adaptive SCR is uniformly narrower than the \citet[Theorem 2]{howard2022sequential}  benchmark for both distributions and at every reported sample size. For example, at $n=100{,}000$, the average area under the compactly supported distribution is $0.013$ for Ours-NA, compared with $0.016$ for HR-Thm2; under the standard normal distribution, the corresponding values are $0.077$ and $0.098$.

The gain is more pronounced for the variance-adaptive construction in Case~2. Over the theoretically admissible interior region, Ours-A has the smallest average area among all three procedures at every reported sample size for both distributions,  illustrating the benefit of scaling the empirical fluctuation by its local  standard deviation.

In Case~3, the full-domain SCR has the smallest mean area at all
14 reported sample sizes for the compact-support distribution and at
13 of the 14 for the normal distribution. At $n=200$, the normal-design
mean areas are $1.0147$ for our SCR and $1.0116$ for CFR. By $n=100000$,
the corresponding values are $0.0471$ and $0.0586$.

\begin{figure}
\centering
\includegraphics[width=\linewidth]{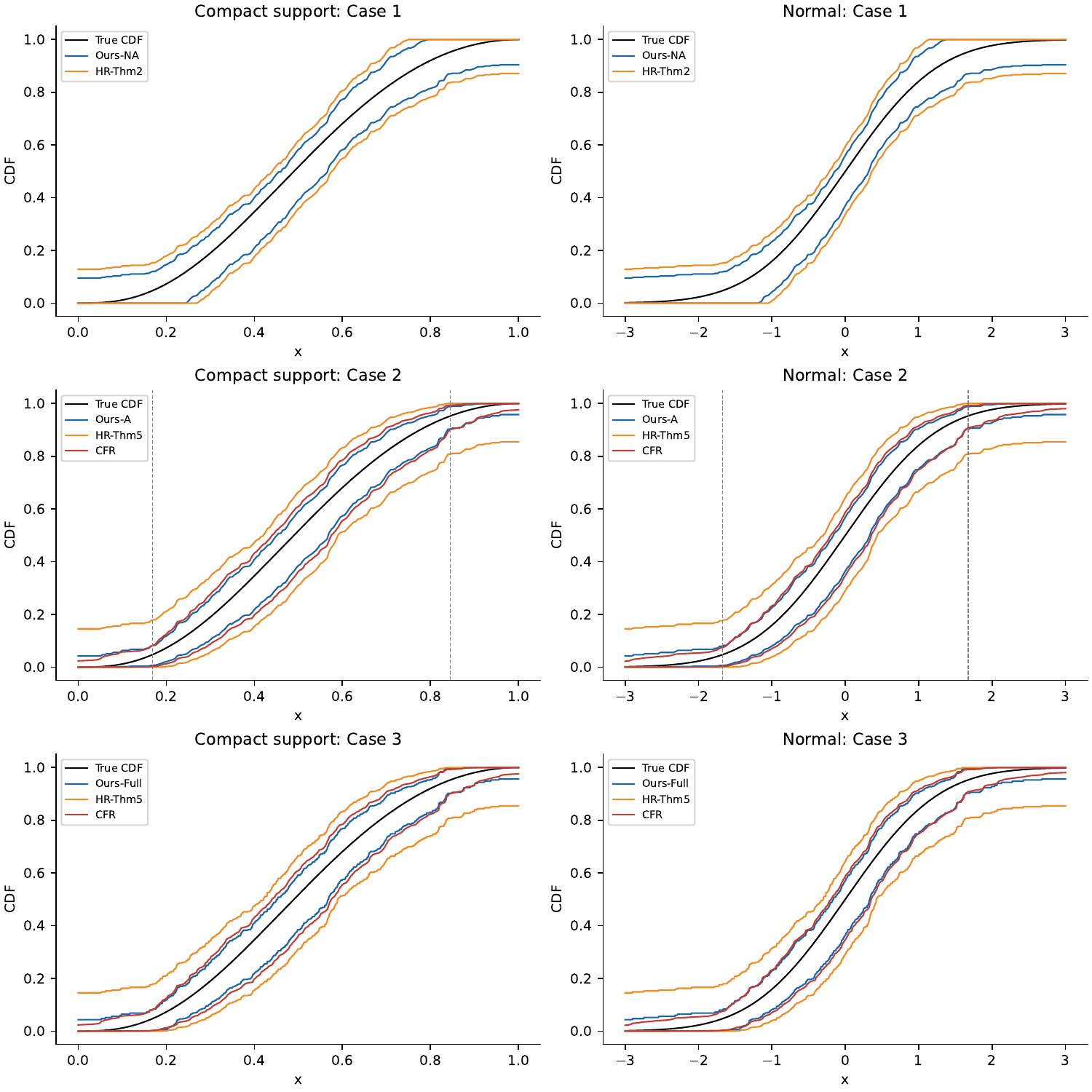}
\caption{Confidence regions at $n=400$ for Cases 1--3 under the two distributions.
Left column: $F^\star(x)=\sin^6\left({\pi\sqrt{x}}/{2}\right)$.
Right column: $F^\star(x)=\Phi(x)$. In Case 2, the region between the two
dashed vertical lines indicates the interior region required by our theory.
Method colors agree with Figure~\ref{fig:mis}.}
\label{fig:n=400}
\end{figure}

Figure~\ref{fig:n=400} shows the intervals on one path at $n=400$.
The equal-width limits in Case~1 have constant separation before clipping.
In Case~2 the Wilson limits narrow as the empirical CDF approaches either
edge of the interior region. Case~3 extends inference to all thresholds,
including those with no observations in one tail.

Checking every order-statistic gap at all 40 monitoring times gives
21 failures in 500 paths for the full-domain SCR. The estimated probability
is $0.042$ (exact $95\%$ binomial interval $[0.0262,0.0635]$). The compact-support
and normal evaluation grids detect 15 and 14 of these paths, respectively.
The gap check covers all thresholds between successive observations and
thus can detect failures away from either spatial grid.

\begin{figure}[!t]
\centering
\includegraphics[width=\linewidth]{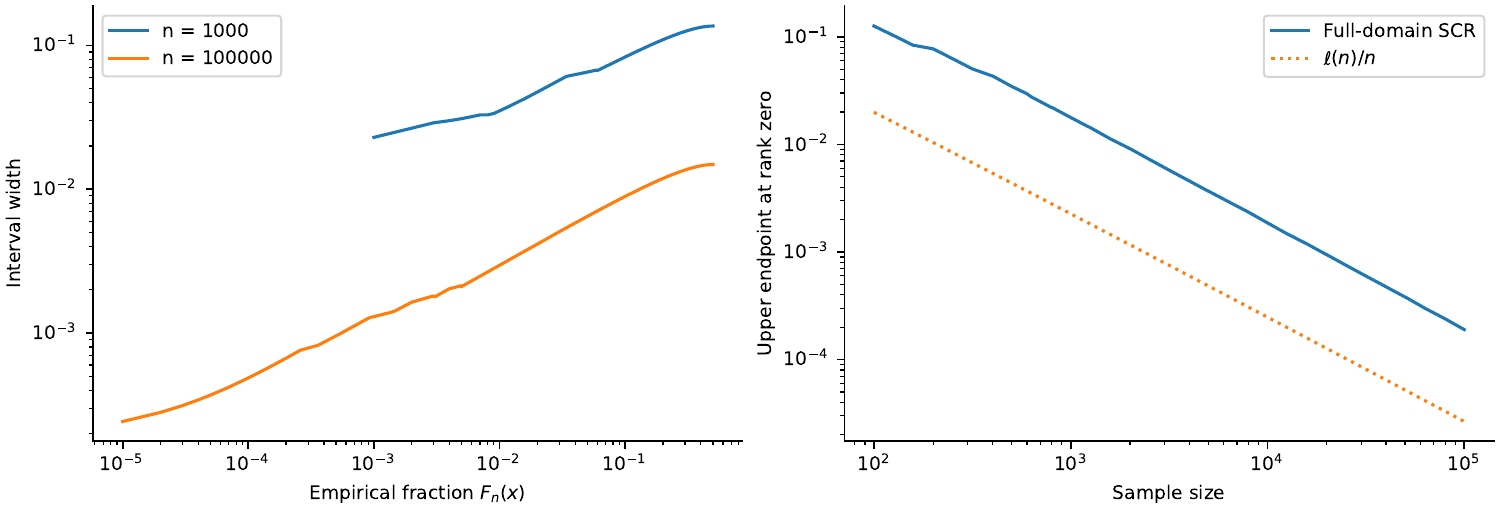}
\caption{Width of the full-domain SCR by empirical fraction at $n=1000$
and $100000$ (left). Reflection gives the widths for $F_n(x)>1/2$.
The upper limit at zero count is plotted against $\ell(n)/n$ at the
40 monitoring times (right).}
\label{fig:rg-shapes}
\end{figure}

Figure~\ref{fig:rg-shapes} shows how interval width varies with rank.
At $n=100000$ the upper limit at zero count is $0.000190$, about
$7.16\,\ell(n)/n$. Theorem~\ref{THM:full-widths} gives a limiting
ratio of one, so the first-order endpoint scale alone substantially
understates the width at this sample size.

\section{Real data analysis}\label{sec:application}

Airline delay monitoring is distributional: an average delay does not reveal
either the fraction of flights meeting an on-time standard or the severity of
the upper tail.  The U.S. Bureau of Transportation Statistics (BTS) considers
a flight delayed when it arrives at least 15 minutes after its scheduled time
\citep{bts2026delay}.  We therefore use the full-domain SCR to ask how the
entire arrival-delay distribution, the on-time probability, and upper delay
quantiles become resolved as flight records enter a sequential audit.

The data are the OpenIntro random sample of 32,735 flights that departed JFK,
LGA, or EWR in 2013 \citep{openintro2026nycflights}.  The underlying variables
come from the BTS on-time performance data distributed through the
\texttt{nycflights13} package \citep{wickham2021nycflights13}.  One flight is
the sampling unit, and we retain the supplied row order solely to define the
order in which records enter the illustrative audit.  All sampled records
contain an arrival delay,
measured in integer minutes; negative values denote early arrival.
We treat flights with recorded delays as independent observations.

To match the continuous-CDF setup, we analyze
$Y_i=D_i+J_i$, where $D_i$ is the reported integer arrival delay and the
$J_i$ are independent $\Unif(-0.5,0.5)$ jitters generated with a fixed seed.
This measurement smoothing changes every reported delay by less than half a
minute.  More importantly, $F_Y(14.5)=\Pbb(D_i<15)$, so it leaves the BTS
on-time event unchanged. We apply \eqref{eq:full-monotone} with
$\alpha=0.05$, $m=100$ and the spending, cutoffs and finite-grid Gaussian
calibration of the simulation study. At each monitoring time we evaluate
the interval at the observed count for each delay threshold and invert
the bounds for the delay quantiles.

\begin{figure}[H]
    \centering
    \includegraphics[width=\linewidth]{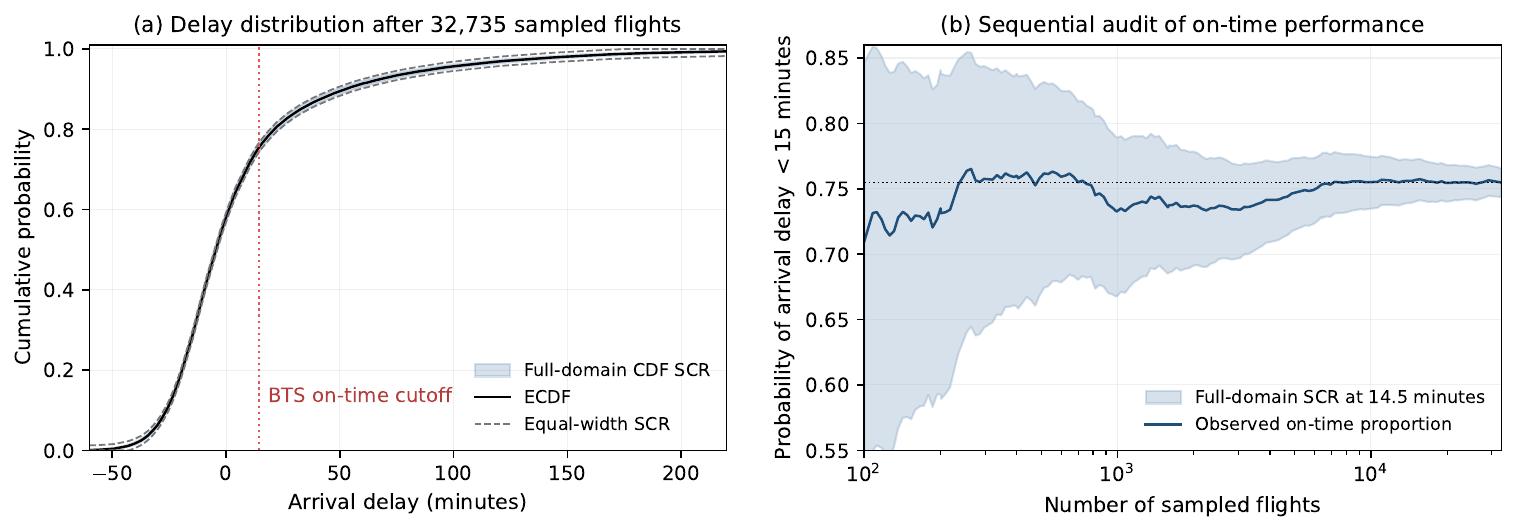}
    \caption{Sequential CDF audit for arrival delays in the OpenIntro random
    sample of 2013 New York flights.  Panel (a) shows the ECDF, the connected
    full-domain SCR, and the proposed equal-width SCR at $n=32{,}735$; the
    vertical line is the BTS 15-minute delay threshold after the half-minute
    continuity correction.  Panel (b) shows the observed on-time proportion
    and its full-domain SCR from the burn-in onward.}
    \label{fig:flight-application}
\end{figure}

Figure~\ref{fig:flight-application}(a) shows the final ECDF and full-domain
region.  The shape makes the operational distinction between typical and tail
performance visible: the estimated median delay is $-4.5$ minutes, whereas the
estimated 90th percentile is $52.6$ minutes.  At the end of the audit, their
inverted SCRs are $[-5.2,-3.9]$ and $[48.6,56.6]$ minutes, respectively.  Thus
a typical sampled flight arrived several minutes early, but roughly one in ten
arrived about 53 minutes late or later.  The dashed equal-width region is shown
for comparison; the full-domain construction follows the changing Bernoulli
scale of the ECDF while retaining limits in both extreme tails.

The red vertical line in Figure~\ref{fig:flight-application}(a) identifies the
BTS cutoff.  The observed on-time proportion is $75.5\%$, and the final
reported asymptotic anytime-valid region at this cutoff is
$[74.4\%,76.6\%]$.  Equivalently, about
one quarter of the sampled flights arrived at least 15 minutes late.
Figure~\ref{fig:flight-application}(b) shows how this conclusion develops from
the burn-in onward.  The region contracts overall as records accumulate,
while its small changes at epoch boundaries reflect the redistribution of the
remaining error budget.  Table~\ref{tab:flight-application} gives selected
monitoring times and also shows that the upper-tail quantile is initially
poorly resolved: at $n=400$ its region is $[25.8,109.0]$ minutes, compared with
$[48.6,56.6]$ minutes at the end of the audit.

For thresholds below the smallest observed delay, the count is zero.
The corresponding upper probability limit is $0.1260$ at $n=100$,
$0.0434$ at $n=400$, and $0.000576$ at $n=32735$. Thus the same SCR
also bounds tail probabilities beyond the observed range.

\begin{table}[H]
    \centering
    \small
    \setlength{\tabcolsep}{4pt}
    \caption{Flight-delay estimates and full-domain SCRs at selected monitoring
    times.  Brackets give the pointwise consequences of the simultaneous CDF
    region; delay estimates and limits are in minutes.}
    \label{tab:flight-application}
    \begin{tabular}{rrrr}
    \toprule
    $n$ & On-time proportion & Median delay & 90th percentile delay \\
    \midrule
    100 & 71.0 [52.0, 84.7]\% & -3.5 [-10.6, 10.7] & 78.7 [28.2, $\infty$] \\
    400 & 76.0 [66.0, 83.8]\% & -5.5 [-9.8, 1.0] & 45.3 [25.8, 109.0] \\
    1,600 & 73.8 [68.6, 78.3]\% & -4.5 [-7.5, -1.5] & 56.3 [40.5, 83.0] \\
    6,400 & 75.3 [72.8, 77.7]\% & -4.9 [-6.4, -3.5] & 52.6 [44.3, 63.9] \\
    25,600 & 75.4 [74.1, 76.7]\% & -4.5 [-5.3, -3.8] & 52.7 [48.4, 57.6] \\
    32,735 & 75.5 [74.4, 76.6]\% & -4.5 [-5.2, -3.9] & 52.6 [48.6, 56.6] \\
    \bottomrule
    \end{tabular}
\end{table}

\section{Concluding remarks}

We developed asymptotic anytime-valid SCRs for continuous
CDFs over an unbounded monitoring horizon. Our full-domain
construction combines regularized Gaussian inversion with
exact empirical-rank bounds, achieving variance-adaptive
widths and sharp limits at critical and moderate ranks.
We also established minimax lower bounds for general
exact-honest bands and identified the optimal
polynomial-interior constant.

Our theory assumes i.i.d.\ observations from a continuous
CDF, and numerical calibration relies on Monte Carlo
approximation of Gaussian critical values.
Future work may extend the framework to dependent data,
which would require
a Gaussian approximation for dependent empirical processes
that is uniform over an unbounded monitoring horizon
and all CDF thresholds.

\clearpage
\appendix
\renewcommand{\Var}{\operatorname{Var}}
\renewcommand{\Cov}{\operatorname{Cov}}
\pdfbookmark[1]{Supplementary Material}{supplement}
\section*{Supplementary Material}
\def\thesection{S.\arabic{section}}
\renewcommand{\thetable}{S.\arabic{table}}
\renewcommand{\thefigure}{S.\arabic{figure}}

\section{Preliminaries}

The notation and constructions are those of the main paper.
We first give simultaneous probability-integral transfer and the Gaussian
tools for the CDF regions. Section~\ref{supp:rank} proves the exact
rank bounds and directional necessity; Section~\ref{supp:intersection}
establishes the reference, asymptotic anytime-valid coverage, and active components.
Section~\ref{supp:original} proves the Gaussian-only results.

\begin{lemma}[Simultaneous probability-integral transfer]
\label{lem:rg-PIT}
Let $X_i$ be iid with a continuous CDF $F^\star$, and put
$U_i=F^\star(X_i)$. Then the $U_i$ are iid uniform on $(0,1)$ and,
on one probability-one event,
\[
{\bf1}_{\{X_i\le x\}}
=
{\bf1}_{\{U_i\le F^\star(x)\}}
\quad\text{for every }i\ge1,\ x\in\mathbb R.
\]
Consequently, with
\[
B_n(p)=\sum_{i=1}^n{\bf1}_{\{U_i\le p\}},\qquad
G_n(p)=B_n(p)/n,\qquad S_n(p)=B_n(p)-np,
\]
we have
\[
F_n(x)=G_n(F^\star(x)),\qquad nF_n(x)=B_n(F^\star(x))
\quad\text{simultaneously for all }n,x.
\]
Every $p\in(0,1)$ is attained by $F^\star$.

For measurable rank endpoints $L_n(j),U_n(j)$, simultaneous coverage
over all $p\in[0,1]$ at a fixed $n$ is a measurable event. The same
holds for the constructed random-reference endpoints.
\end{lemma}

\begin{proof}
For $u\in(0,1)$ define
\[
Q(u)=\inf\{x:F^\star(x)\ge u\}.
\]
Properness and continuity of $F^\star$ imply that $Q(u)$ is finite,
$F^\star(Q(u))=u$, and
\[
Q(u)\le x\quad\Longleftrightarrow\quad u\le F^\star(x).
\]
Thus $Q(U)$ has CDF $F^\star$ for a uniform $U$, and
$F^\star(Q(U))=U$. This proves that $F^\star(X_i)$ is uniform;
independence follows because the transformation is coordinatewise.

For any rational $q$,
\[
\{X_i\le q\}\subseteq\{U_i\le F^\star(q)\},
\]
and both events have probability $F^\star(q)$. Their difference is
therefore null. Remove these null events simultaneously for all
$i$ and rational $q$.

On the remaining event, suppose that $x<X_i$ but
$U_i\le F^\star(x)$. Choose a rational $q$ with $x<q<X_i$.
Then $U_i\le F^\star(q)$ while $X_i>q$, a contradiction.
The reverse implication follows from monotonicity of $F^\star$.
This proves the simultaneous identity for every real $x$.

Continuity, together with the limits zero and one at the two infinities,
shows that $F^\star(\mathbb R)$ contains $(0,1)$. At probabilities zero
and one, the empirical counts are respectively zero and $n$ almost surely.

For measurability, work on the probability-one event of distinct
uniform observations and write
\[
U_{(0):n}=0,\qquad U_{(n+1):n}=1.
\]
A rank interval covers every $p\in[0,1]$ if and only if
\[
L_n(j)\le U_{(j):n},\qquad
U_n(j)\ge U_{(j+1):n},
\qquad 0\le j\le n.
\]
Indeed, rank $j$ occurs on
$[U_{(j):n},U_{(j+1):n})$, with the evident endpoint modifications.
Closedness of the reported interval handles the right endpoint
of each such segment. These are finitely many measurable inequalities.
Taking a countable intersection over monitoring times remains measurable.
The reference endpoints constructed below are also measurable rank
functions, with additional measurable random scalar parameters, so the
same argument applies.

Conversely, a full-real-line reference may be reindexed by $x=Q(p)$
for $p\in(0,1)$. At $p=0,1$, use the reported centered halfwidths
themselves. This transfers a full-domain same-center multiplicative
reference sandwich to the uniform model as well.
\end{proof}

\begin{lemma}[Theorem 4 of \cite{komlos1975approximation}]\label{LEM:KMT2}
There is a single Kiefer process $K$ coupled to the whole uniform sequence
such that, for all $x>0$, $N\ge1$, and some positive absolute constants
$C_1,C_2,\lambda$,
\begin{align}\label{GA:KMT}
\P\left(\max_{1\le n\le N}\sup_{u\in[0,1]}|S_n(u)-K(n,u)|
>\{C_1\log(eN)+x\}\log(eN)\right)\le C_2e^{-\lambda x}.
\end{align}
\end{lemma}
Taking $x=C\log(eN)$ in \eqref{GA:KMT} and applying Borel--Cantelli on dyadic $N$ gives
\begin{equation}\label{eq:KMT-as-envelope}
R_n:=\sup_{u\in[0,1]}|S_n(u)-K(n,u)|
=\O_{a.s.}\{\log^2(en)\}.
\end{equation}

\subsection{Localized coupling and Gaussian calibration}
Write $\ell(t)=\log(e+\log t)$,
$\Psi(t,a)=\{\ell(t)+\log(ea)\}\log(ea)/\sqrt a$ for $a\ge1$, and
$v_r(p)=\sqrt{\max\{p(1-p),r(1-r)\}}$.
On a nonempty epoch $E_{m,k}$, let $0<r\le r_0$ be a deterministic
cutoff. The full-domain construction uses the following Gaussian
bounds at $r=r_{m,k}$ and at $r=a_{m,k}$. Define
\[
Z^I=\sup_{\substack{n\in E_{m,k}\\r\le p\le1-r}}
 \frac{|K(n,p)|}{\sqrt{np(1-p)}},\qquad
Z^T=\sup_{\substack{n\in E_{m,k}\\p\in[0,r]\cup[1-r,1]}}
 \frac{|K(n,p)|}{\sqrt{nr}},
\]
and
\[
Z^0=\sup_{\substack{n\in E_{m,k}\\p\in[0,1]}}
\frac{|K(n,p)|}{\sqrt n}.
\]
At $r=r_{m,k}$, the upper $\delta$ quantiles of $Z^0$ and $Z^I$
are $Q_{m,k}(\delta)$ and $Q^\dagger_{m,k}(\delta)$.
Write $q^T_{m,k}(\delta)$ and $\widehat q^T_{m,k}(\delta)$ for the
corresponding quantiles of $Z^T$ and $\widehat Z^T=Z^T/\sqrt{1-r}$.

\paragraph{External sequential input.}
Theorem 2.2(i), equation (2.3), of \citet{rg-clb1998} supplies one
coupling of the entire uniform sequence with a Kiefer process such that
\begin{equation}
\Pr\left\{
\max_{1\le h\le N}\sup_{0\le p\le a}|S_h(p)-K(h,p)|
>
[x+C\log(eNa)]\log(eNa)
\right\}
\le C_1e^{-c_1x},
\label{eq:rg-CLB-input}
\end{equation}
for $x>0$, integers $N\ge1$ and $0<a\le1$ with $Na\ge1$.
The constants are fixed, and the same coupled path is used for all
these choices.

\begin{lemma}[Two marginal couplings and a local envelope]
\label{lem:rg-coupling}
On one extension there are two processes $K^-,K^+$, each marginally
a Kiefer process, such that, with
\[
\widetilde K(n,p)=
\begin{cases}
K^-(n,p),&p\le1/2,\\
K^+(n,p),&p>1/2,
\end{cases}
\]
and
\[
D_{n,r}=
\sup_{p\in[0,1]}
\frac{|S_n(p)-\widetilde K(n,p)|}{\sqrt n\,v_r(p)},
\]
there is a finite deterministic $C$ for which
\[
\Pr\left\{
D_{n,r}\le C\Psi(n,nr)
\text{ for every }n\ge M,\ r\in[1/n,r_0]
\right\}
\ge1-C(\log M)^{-4}
\]
for all sufficiently large $M$.
The same inequalities hold eventually almost surely.

On the same extension,
\[
R_n:=\sup_p|S_n(p)-K^-(n,p)|
\le C\log^2(en)
\]
for all $n\ge M$ outside an event of probability
$O((\log M)^{-4})$, and eventually almost surely.

Gaussian probability bounds below are applied separately to the
marginal Kiefer processes $K^-$ and $K^+$.
\end{lemma}

\begin{proof}
In the CLB coupling let $\mathsf M(u,\cdot)$ be the conditional law of
the Kiefer path given the uniform sequence $u$. Such a kernel exists
because both path spaces are standard Borel.
Use the probability measure
\[
\mu_U(du)\,\mathsf M(u,dw^-)\,\mathsf M(1-u,dw^V).
\]
Denote the two coordinate paths by $K^-$ and $K^V$ and define
\[
K^+(t,p)=-K^V(t,1-p).
\]
This preserves the required marginal coupling laws for $U$ and for
$V_i=1-U_i$. Reflection preserves the Kiefer covariance.

The exact reflection identity is
\[
S_n(p)=-S_n^V((1-p)-).
\]
Since $K^V$ is continuous in its spatial coordinate, a uniform
left-tail estimate passes exactly to left limits.

The following dyadic layers are a device for proving a bound at every
integer time. The bound then applies on the geometric monitoring epochs
for any fixed $\eta>1$. For a dyadic time layer $2^j\le n<2^{j+1}$, apply
\eqref{eq:rg-CLB-input} with
\[
N=2^{j+1},\qquad a=2^{-i},\quad 0\le i\le j+1,\qquad
x_j=6c_1^{-1}\log(j+2),
\]
for each of the two marginal couplings.
There are $O(j)$ events, and their total failure probability is
$O((j+2)^{-5})$.
Outside these events, rounding any $a\in[1/n,1]$ upward to the nearest
dyadic value, which changes it by at most a factor two, gives
\[
\sup_{p\le a}|S_n(p)-K^-(n,p)|
\le
C\{\ell(n)+\log(ena)\}\log(ena).
\]
The corresponding reflected estimate holds on the right.

For $p\le r$, divide this inequality at $a=r$ by
$\sqrt{nr(1-r)}$. For $r<p\le1/2$, use shells
$2^hr<p\le2^{h+1}r$, truncating the final shell at $1/2$.
The denominator is at least a fixed constant times
$\sqrt{n2^hr}$. Relative to the bound at $r$, the additional factor
is at most
\[
C\,2^{-h/2}(h+2)^2,
\]
whose supremum is finite. Reflection treats $p>1/2$.
This proves the stated $D_{n,r}$ bound simultaneously in $r$.

Taking $a=1$ in the left marginal estimate gives
$R_n\le C\log^2(en)$.
Finally,
\[
\sum_{j=J}^{\infty}O((j+2)^{-5})=O((J+1)^{-4}),
\]
which gives the claimed high-probability envelope after $M$.
The first Borel--Cantelli lemma gives the eventual almost-sure version.
All suprema are measurable by continuity, separability, and the
one-sided limits of the empirical step functions.
\end{proof}

\begin{lemma}[Uniform positive-level Gaussian regularity]
\label{lem:rg-Gaussian-regularity}
Let $\mathcal S$ range over nonempty compact subsets of $[1,\eta]$.
For $0<r\le r_0<1/2$, define
\[
Z^0_{\mathcal S}
=\sup_{t\in\mathcal S,\ p\in[0,1]}
\frac{|K(t,p)|}{\sqrt t},
\]
\[
Z^T_{\mathcal S,r}
=\sup_{\substack{t\in\mathcal S\\p\in[0,r]\cup[1-r,1]}}
\frac{|K(t,p)|}{\sqrt{tr}},
\qquad
\widehat Z^T_{\mathcal S,r}
=\frac{Z^T_{\mathcal S,r}}{\sqrt{1-r}}.
\]
Let $\mathcal Z$ be these three families. Then
\[
\inf_{Z\in\mathcal Z}\Pr(Z\le a)>0
\quad(a>0),\qquad
\sup_{Z\in\mathcal Z}\mathbb EZ<\infty.
\]
Every $F_Z$ is continuous and log-concave on $(0,\infty)$,
$\Pr(Z=0)=0$, and $F_Z(t)<1$ for finite $t$.

For every $q_0>0$, there are uniform finite constants $C_1,C_2$ such that
for $q\ge q_0$ and $0\le e\le q_0/2$,
\begin{align}
\Pr(q-e<Z\le q)&\le C_1e,
\label{eq:rg-positive-additive}\\
\Pr(Z>q-e)&\le
\Pr(Z>q)\exp\{C_2e(q+1)\}.
\label{eq:rg-positive-relative}
\end{align}

The relative-shift conclusion also holds for any family of measurable,
separable, almost surely finite Gaussian seminorms having uniform
positive small-ball probabilities at every positive radius and each
dominating an absolute Gaussian coordinate with standard deviation
at least some fixed $\sigma_0>0$.
\end{lemma}

\begin{proof}
Represent $K(t,p)=W(t,p)-pW(t,1)$ using a Brownian sheet.
Then
\[
Z^0_{\mathcal S}\le
2\|W\|_{\infty,[0,\eta]\times[0,1]}.
\]

For the two tails, take independent Brownian sheets $W^-,W^+$ and
an independent Brownian motion $B^0$, and set
\[
V_r(t)=
\sqrt r\{W^-(t,1)+W^+(t,1)\}
+\sqrt{1-2r}\,B^0(t),
\]
\[
A_r(t,z)=W^-(t,z)-\sqrt r\,zV_r(t),\qquad
C_r(t,z)=\sqrt r\,zV_r(t)-W^+(t,z).
\]
Their same-tail covariances are
\[
(t\wedge s)\{\min(z,z')-rzz'\},
\]
and their cross-tail covariance is
\[
\operatorname{Cov}\{A_r(t,z),C_r(s,z')\}
=(t\wedge s)rzz'.
\]
Thus their joint law is that of
\[
\left(K(t,rz)/\sqrt r,\ K(t,1-rz)/\sqrt r\right).
\]
In particular,
\[
Z^T_{\mathcal S,r}+\widehat Z^T_{\mathcal S,r}
\le
C_{r_0}\bigl(
\|W^-\|_\infty+\|W^+\|_\infty+\|B^0\|_\infty
\bigr)
\]
on fixed compact domains.

A centered Gaussian random element $Y$ in a separable Banach space
has positive probability in every ball about zero.
To see this, cover the space by countably many open balls of radius
$\varepsilon$. One such ball has positive probability.
Independent copies $Y,Y'$ both lie in it with positive probability,
and then $\|Y-Y'\|<2\varepsilon$.
Since $(Y-Y')/\sqrt2$ has the law of $Y$,
$\Pr(\|Y\|<\sqrt2\varepsilon)>0$.
Apply this to the fixed product Gaussian element in the preceding
display. This proves a small-ball lower bound independent of
$\mathcal S$ and $r$.

The compact supremum norms are integrable. For completeness,
on a dyadic grid of mesh $2^{-h}$, a Brownian-sheet increment from
a grid point to its parent has variance at most $C_\eta2^{-h}$.
There are at most $C2^{2h}$ such increments.
For centered Gaussian variables $Y_1,\ldots,Y_M$, the maximum inequality
\[
\mathbb E\max_{a\le M}|Y_a|
\le \sigma\sqrt{2\log(2M)}
\quad\text{when }\operatorname{Var}(Y_a)\le\sigma^2
\]
follows by applying Jensen's inequality to exponential moments.
It bounds the expected maximum absolute parent increment by
$C_\eta\sqrt{h+1}\,2^{-h/2}$.
These bounds are summable. Telescoping on the grids and continuity
prove integrability. Brownian motion is handled in the same way.
This establishes the uniform expectation bound.

For a finite Gaussian maximum $Z_F=\max_a|(AG)_a|$, the function
\[
(g,t)\longmapsto
\phi_{\dim G}(g)\,
{\bf1}_{\{\max_a|(Ag)_a|\le t\}}
\]
is jointly log-concave because its constraint set is convex.
Pr\'ekopa's marginal theorem \citep[Theorem 6]{rg-prekopa1973}
therefore makes $F_{Z_F}$ log-concave.
This representation permits singular covariance matrices.
By separability, increasing finite coordinate sets give maxima
increasing to $Z$ and CDFs decreasing to $F_Z$.
Log-concavity passes to the limit.
The small-ball result makes $\log F_Z(t)$ finite for $t>0$;
a finite concave function is continuous there.
A dominated nondegenerate coordinate gives $\Pr(Z=0)=0$ and
$F_Z(t)<1$.

For the additive bound, let $a=q_0/4$ and
$b=\inf_{Z\in\mathcal Z}F_Z(a)>0$.
Both shift bounds are immediate for $e=0$. For $e>0$, writing $x=q-e\ge2a$, concavity gives
\[
\frac{\log F_Z(q)-\log F_Z(x)}e
\le
\frac{\log F_Z(x)-\log F_Z(a)}{x-a}
\le \frac{4(-\log b)}{q_0}.
\]
Since $F_Z(q)-F_Z(x)\le\log F_Z(q)-\log F_Z(x)$,
\eqref{eq:rg-positive-additive} follows.

For the relative bound, finite-dimensional convex sublevel sets
\[
A_t=\{g:\max_a|(Ag)_a|\le t\}
\]
satisfy
$\lambda A_s+(1-\lambda)A_t\subseteq
A_{\lambda s+(1-\lambda)t}$.
Ehrhard's convex-set inequality
\citep[Theorem 3.2]{rg-ehrhard1983} implies concavity of
\[
g_Z(t)=\Phi^{-1}(F_Z(t)).
\]
This transformed-CDF argument also appears in
\citet[Section~2]{rg-paouris-valettas}.
Finite coordinate sets containing a nondegenerate coordinate,
followed by the preceding separable limit, preserve this concavity.

Each Kiefer statistic here dominates an absolute Gaussian coordinate
with standard deviation at least $\sigma_0=1/2$.
More generally, use the $\sigma_0$ in the statement. Then
\[
F_Z(t)\le\Phi(t/\sigma_0),\qquad
g_Z(t)\le t/\sigma_0,\qquad
g_Z(a)\ge\Phi^{-1}(b).
\]
For $x=q-e\ge2a$,
\[
0\le\frac{g_Z(q)-g_Z(x)}e
\le\frac{g_Z(x)-g_Z(a)}{x-a}
\le
\frac2{\sigma_0}
+\frac{4[-\Phi^{-1}(b)]_+}{q_0}
=:H.
\]
The normal hazard satisfies
$\phi(t)/\overline\Phi(t)\le t_++1$.
Consequently,
\[
\log\frac{\Pr(Z>q-e)}{\Pr(Z>q)}
=
\int_{g_Z(q-e)}^{g_Z(q)}
\frac{\phi(t)}{\overline\Phi(t)}\,dt
\le
He(q/\sigma_0+1).
\]
This proves \eqref{eq:rg-positive-relative}.
The abstract extension uses exactly the same small-ball,
dominated-coordinate, and finite-dimensional approximation argument.
\end{proof}

\begin{lemma}[Gaussian size bounds]
\label{lem:rg-Gaussian-size}
For $Z$ in the three families of
Lemma~\ref{lem:rg-Gaussian-regularity}, let $\sigma_Z$ be its maximum
coordinate standard deviation. These values are respectively
\[
1/2,\qquad \sqrt{1-r},\qquad1,
\]
and are attained. For a uniform finite constant $M_0$,
\[
q_Z(\delta)\le M_0+\sigma_Z\sqrt{2\log(1/\delta)},
\qquad
q_Z(\delta)\ge\sigma_Z\Phi^{-1}(1-\delta/2).
\]
In particular, all quantiles with $0<\delta\le\delta_0<1$
have a common positive lower bound.
\end{lemma}

\begin{proof}
The lower bound follows by retaining an attaining coordinate.
For the upper bound, first use a finite Gaussian representation.
Its seminorm is $\sigma_Z$-Lipschitz in the underlying Euclidean
Gaussian vector. The set $\{Z\le2\sup\mathbb EZ\}$ has Gaussian measure
at least one half by Markov's inequality.
Ehrhard's Gaussian enlargement inequality
\citep[Theorem 2.4]{rg-ehrhard1983} implies
\[
\Pr\{Z>2\sup\mathbb EZ+\sigma_Z t\}
\le\overline\Phi(t)\le e^{-t^2/2},\qquad t\ge0.
\]
Increasing finite coordinate sets give the same inequality for the
separable supremum. The uniform expectation bound supplies $M_0$.
Finally,
$\Pr\{Z>q_Z(\delta)\}\le\delta$ follows from right continuity of its CDF.
\end{proof}
\begin{lemma}[A unit-variance relative shift]
\label{lem:rg-unit-shift}
Let $Z$ be the almost surely finite absolute supremum of a separable
centered Gaussian process whose coordinates all have variance one.
For $q,e\ge0$,
\[
\Pr(Z>q-e)\le\Pr(Z>q)\exp\{e(q+1)\}.
\]
\end{lemma}

\begin{proof}
First let $M=\max_{1\le i\le d}X_i$ for a positive-definite centered
Gaussian vector with unit variances.
Differentiating its joint CDF along the diagonal gives
\[
f_M(t)=\phi(t)A(t),\qquad
A(t)=\sum_{i=1}^{d}
\Pr(X_j\le t,\ j\ne i\mid X_i=t).
\]
Conditional on $X_i=t$, write
$X_j=\rho_{ij}t+R_{ij}$, where the residual vector is independent of $X_i$.
The constraints become
$R_{ij}\le(1-\rho_{ij})t$.
Since $1-\rho_{ij}\ge0$, $A(t)$ is nondecreasing. Hence
\[
\Pr(M>t)=\int_t^\infty\phi(s)A(s)\,ds
\ge A(t)\overline\Phi(t),
\]
so the hazard of $M$ is at most the normal hazard.
Integrating from $q-e$ to $q$ gives
\[
\log\frac{\Pr(M>q-e)}{\Pr(M>q)}
\le
\int_{q-e}^q\frac{\phi(t)}{\overline\Phi(t)}\,dt
\le e(q+1).
\]

Singular covariance matrices are treated by adding independent Gaussian
noise and renormalizing every coordinate to variance one, then letting
the noise vanish. Finite maxima of nondegenerate Gaussian coordinates
have continuous distributions, so the probabilities converge.
Include both signs of every original coordinate to obtain absolute maxima.
Finally, take increasing finite coordinate sets.
Their strict exceedance events increase to the strict exceedance event
of the separable supremum, and the inequality passes to the limit.
\end{proof}

\begin{lemma}[Proportional-tail absorption]
\label{lem:rg-proportional}
Let $\pi_k>0$ sum to one, $0<r_{m,k}\le r_0<1/2$, and
\[
\delta_{m,k}=A\pi_kr_{m,k}\le\delta_0<1
\]
for a fixed $A>0$.
Let $Z_{m,k}$ belong to either normalized Kiefer-tail family.
Suppose $e_{m,k}\ge0$ and
\[
u_m:=
\sup_k e_{m,k}\{1+\sqrt{\log(1/\pi_k)}\}\to0.
\]
Then
\[
\sum_{k=0}^{\infty}
\left[
\Pr\{Z_{m,k}>q_{Z_{m,k}}(\delta_{m,k})-e_{m,k}\}
-\delta_{m,k}
\right]_+\to0.
\]
\end{lemma}

\begin{proof}
The Gaussian size bound gives
\[
q_{Z_{m,k}}(\delta_{m,k})+1
\le C_A\{1+\sqrt{\log(1/\pi_k)}
+\sqrt{\log(1/r_{m,k})}\}.
\]
The quantiles have a common positive lower bound, and
$\sup_k e_{m,k}\to0$, so the positive-level relative-shift lemma applies
for all sufficiently large $m$. It bounds the shifted probability by
\[
A\pi_kr_{m,k}
\exp\{C_Au_m+C_Ae_{m,k}\sqrt{\log(1/r_{m,k})}\}.
\]

For $0\le e\le1$ and $0<r\le r_0$,
\[
r\{\exp(C_Ae\sqrt{\log(1/r)})-1\}\le C'_Ae.
\]
Indeed, with $x=\log(1/r)$ and $e^y-1\le ye^y$, the left side is at most
\[
C_Ae\sqrt{x}\exp(-x+C_A\sqrt{x}),
\]
whose coefficient of $e$ is bounded for $x\ge0$.

Subtract $\delta_{m,k}$ and sum. The result is at most
\[
(e^{C_Au_m}-1)\sum_{k=0}^{\infty}\delta_{m,k}
+
AC'_Ae^{C_Au_m}\sum_{k=0}^{\infty}\pi_ke_{m,k},
\]
which tends to zero because $\sup_k e_{m,k}\le u_m\to0$.
\end{proof}
\begin{lemma}[Integer-epoch calibration]
\label{lem:rg-calibration}
For every nonempty epoch,
\[
1\le n/N_{m,k}<\eta,\qquad n\in E_{m,k}.
\]
Let $Z^0_{m,k}=\sup_{n\in E_{m,k},p\in[0,1]}|K(n,p)|/\sqrt n$,
with quantile $Q_{m,k}$, and define
\[
M(r)=1+\left\lceil2\log\frac{1-r}{r}\right\rceil.
\]
Uniformly over nonempty epochs,
\[
Q^\dagger_{m,k}(\delta)
\le C_\eta+\sqrt{2\log\{M(r_{m,k})/\delta\}},
\]
\[
\widehat q^T_{m,k}(\delta)
\le M_0+\sqrt{2\log(1/\delta)},\qquad
Q_{m,k}(\delta)
\le M_0+\frac12\sqrt{2\log(1/\delta)}.
\]
Also,
\[
Q_{m,k}(\delta)
\asymp_{\eta,\delta_0}1+\sqrt{\log(1/\delta)},
\qquad 0<\delta\le\delta_0<1.
\]

If $r_{m,k}\ge1/N_{m,k}$ and
$\log(1/\pi_k)\le C_\pi\log(k+2)$, then, for any fixed $\alpha_G\in(0,1)$ and $\lambda_k=\alpha_G\pi_k/4$,
\[
Q^\dagger_{m,k}(\lambda_k)+\widehat q^T_{m,k}(\lambda_k)+1
\le C\sqrt{\ell(N_{m,k})}.
\]
\end{lemma}

\begin{proof}
The integer-time assertion follows from
\[
n\le\lceil m\eta^{k+1}\rceil-1
<m\eta^{k+1}\le\eta N_{m,k}.
\]
By Kiefer scaling, the epoch statistics have the laws of statistics
over the actual nonempty finite set
\[
\mathcal S_{m,k}=\{n/N_{m,k}:n\in E_{m,k}\}\subset[1,\eta].
\]

Use log time $\tau=\log t$ and logit space $y=\log\{p/(1-p)\}$.
The covariance of the standardized field is
\[
\exp(-|\tau-\tau'|/2)\exp(-|y-y'|/2).
\]
On any unit logit cell and the fixed log-time interval $[0,\log\eta]$,
its expected absolute supremum is bounded by a constant depending
only on $\eta$. To verify this directly, parent increments on dyadic
grids have variance at most $C_\eta2^{-h}$, there are $O(2^{2h})$
such increments, and the Gaussian maximum bound used in
Lemma~\ref{lem:rg-Gaussian-regularity} gives a summable series
$C_\eta\sqrt{h+1}\,2^{-h/2}$.
The bound is independent of the cell location because the covariance
is translation invariant in logit coordinates.

Partition the logit interval into at most $M(r)$ unit cells.
The Gaussian enlargement argument, with maximum coordinate variance one,
and a union bound give
\[
\Pr(Z^I_{m,k}>u)
\le M(r)\exp\{-(u-C_\eta)_+^2/2\}.
\]
This proves the interior quantile bound.
The two other upper bounds and the normal-coordinate lower bounds
follow from Lemma~\ref{lem:rg-Gaussian-size}.
Mills' inequalities, together with the positive lower bound for
$\delta\le\delta_0<1$, give the stated two-sided order for $Q_{m,k}$.

For the all-epoch bound, $r\ge1/N$ implies
$M(r)\le C\log(eN)$, and $N\ge\eta^k$ implies
$\log(k+2)\le C_\eta+\ell(N)$. Thus both
$\log M(r)$ and $\log(1/\lambda_k)$ are $O(\ell(N))$.
Substitution in the preceding quantile bounds proves the assertion.

\end{proof}
\subsection{Tools for the Gaussian-only regions}

Write $T_{m,k}=[0,r_{m,k}]\cup[1-r_{m,k},1]$ for the two tail regions.
For later use, define the epoch Gaussian suprema
\begin{align*}
Z^0_{m,k}&=\sup_{n\in E_{m,k},u\in[0,1]}\frac{|K(n,u)|}{\sqrt n},\\
Z^I_{m,k}&=\sup_{n\in E_{m,k},u\in I_{m,k}}
\frac{|K(n,u)|}{\sqrt{nu(1-u)}},\\
Z^T_{m,k}&=\sup_{n\in E_{m,k},u\in T_{m,k}}
\frac{|K(n,u)|}{\sqrt{nr_{m,k}}}.
\end{align*}

\begin{lemma}[Gaussian maxima at positive levels]
\label{LEM:GaussianTools}
Uniformly over nonempty epochs,
\begin{align}
\mathbb E Z^0_{m,k}+\mathbb E Z^T_{m,k}
&\le C_\eta,
\label{eq:mean0T}\\
\mathbb E Z^I_{m,k}
&\le C_\eta
\sqrt{\log\{e+\log(1/r_{m,k})\}},
\label{eq:meanI}\\
\sup_{t\in\mathbb R}
\mathbb P(|Z^I_{m,k}-t|\le\epsilon)
&\le4\epsilon(\mathbb E Z^I_{m,k}+1).
\label{eq:antiI}
\end{align}
For every $q_0>0$, uniformly for $q\ge q_0$ and
$0\le e\le q_0/2$,
\begin{equation}
\mathbb P(q-e<Z^a_{m,k}\le q)
\le C_{\eta,r_0,q_0}e,
\qquad a\in\{0,T\}.
\label{eq:anti0T}
\end{equation}
For the same range of $q,e$,
\[
\mathbb P(Z^a_{m,k}>q-e)
\le
\mathbb P(Z^a_{m,k}>q)
\exp\{C_{\eta,r_0,q_0}e(q+1)\},
\qquad a\in\{0,T\}.
\]

Let $z_\delta=\Phi^{-1}(1-\delta/2)$. For each fixed
$\delta_0<1$,
\begin{equation}
Q_{m,k}(\delta)
\asymp_{\eta,\delta_0}
1+\sqrt{\log(1/\delta)},
\qquad 0<\delta\le\delta_0.
\label{eq:q0orders}
\end{equation}
For $0<\delta<1$,
\begin{align}
z_\delta
\le Q^\dagger_{m,k}(\delta)
&\le
C_\eta\sqrt{\log\{e+\log(1/r_{m,k})\}}
+\sqrt{2\log(1/\delta)},
\label{eq:qIorders}\\
\sqrt{r_{m,k}(1-r_{m,k})}\,z_\delta
\le \sqrt{r_{m,k}}\,q^T_{m,k}(\delta)
&\le
\sqrt{r_{m,k}}
\{C_\eta+\sqrt{2\log(1/\delta)}\}.
\label{eq:qTorders}
\end{align}
\end{lemma}

\begin{proof}
The mean bounds \eqref{eq:mean0T}--\eqref{eq:meanI},
positive-level regularity \eqref{eq:anti0T}, and quantile bounds
\eqref{eq:q0orders}--\eqref{eq:qTorders} follow from
Lemmas~\ref{lem:rg-Gaussian-regularity},
\ref{lem:rg-Gaussian-size}, and \ref{lem:rg-calibration}.
For the interior mean bound, integrate the logit-cell tail bound
in the proof of Lemma~\ref{lem:rg-calibration}.

All coordinates of the standardized interior field have variance one.
The field is centered and separable, and its absolute supremum over
each epoch is almost surely finite. Thus
\eqref{eq:antiI} follows from
\citet[Corollary 2.1]{cck2014anticoncentration}.

In Section~\ref{sec:full-domain}, the unstandardized tail critical value
is $Q^T_{m,k}=\sqrt{r_{m,k}}\,q^T_{m,k}(\delta^T_{m,k})$.
Dividing it by $\sqrt{r_{m,k}(1-r_{m,k})}$ gives
$\widehat q^T_{m,k}(\delta^T_{m,k})$.

For a fixed statistic, positive small-ball probabilities imply that
$Q_{m,k}(\delta)\to0$ as $\delta\uparrow1$.
Since $1+\sqrt{\log(1/\delta)}\to1$, a uniform positive lower
comparison constant in \eqref{eq:q0orders} requires the stated
restriction $\delta\le\delta_0<1$.
\end{proof}

\begin{lemma}[Wilson inversion and half-width stability]\label{LEM:Wilson}\label{lem:rg-Wilson-stability}
For $y\in[0,1]$, $q>0$, let
\[
w_\pm(y,q,n)=\frac{y+q^2/(2n)\pm q\sqrt{y(1-y)/n+q^2/(4n^2)}}{1+q^2/n},
\quad h_-=y-w_-,\quad h_+=w_+-y.
\]
Then $|y-p|\le q\sqrt{p(1-p)/n}$ if and only if
$w_-(y,q,n)\le p\le w_+(y,q,n)$.  For $0<q\le q'$ and either sign,
\begin{equation}\label{eq:Wilson-stability}
h_\pm(y,q,n)\le h_\pm(y,q',n)\le(q'/q)^2h_\pm(y,q,n),
\end{equation}
including matched zeros at $y=0,1$.  Also
\begin{equation}\label{eq:Wilson-width}
w_+(y,q,n)-w_-(y,q,n)\le2q\sqrt{y(1-y)/n}+q^2/n.
\end{equation}
\end{lemma}

\begin{proof}
Squaring and collecting terms yields
$(1+q^2/n)p^2-(2y+q^2/n)p+y^2\le0$, whose roots are $w_-$ and $w_+$.
For the upper displacement $h=p-y$ and $a=q/\sqrt n$, implicit
differentiation of $a=h/\sqrt{p(1-p)}$ gives
\[
\frac{d\log h}{d\log a}=\frac{2p(1-p)}{p+y-2py}\in(0,2].
\]
Integration proves \eqref{eq:Wilson-stability} for $h_+$; reflection proves it
for $h_-$, and continuity covers $y=0,1$.  The root difference and
$\sqrt{A+B}\le\sqrt A+\sqrt B$ give \eqref{eq:Wilson-width}.
\end{proof}

\section{Exact rank bounds and directional necessity}\label{supp:rank}
Index fine time blocks by $i$. The rank limits are tabulated for every integer $j=0,\ldots,n$.
The fine blocks are defined in Section~\ref{sec:full-domain} of the
main paper and do not depend on the geometric epoch ratio $\eta$.
For the rank lemmas write $\beta\in(0,1)$ for any fixed total rank
budget and use $\beta$ in place of $b_R$ in that construction.
The full-domain SCR uses $\beta=b_R=\beta_m/2$ at fixed $m$.
Writing $w_h=1/\{(h+1)(h+2)\}$, its binomial threshold in
Section~\ref{sec:full-domain} is $c_{i,h}=\log\{4/(\beta\omega_iw_h)\}$.
When $m$ increases the rank budget changes with it.

\begin{lemma}[Exact rank coverage and deterministic geometry]
\label{lem:rg-rank-exact}
The intervals $T_n(j)$ contain $j/n$ and have rank-nondecreasing
endpoints. In the uniform model,
\[
\Pr\{\forall n\ge1,\ \forall p\in[0,1]:
p\in T_n(B_n(p))\}\ge1-\beta.
\]
Moreover,
\[
\Pr\{\exists N<\infty,\ \forall n\ge N,\ \forall p:
p\in T_n(B_n(p))\}=1.
\]
\end{lemma}

\begin{proof}
For a binomial random variable $Y\sim\operatorname{Bin}(M,p)$,
exponential Markov inequality applied to
$\mathbb E e^{tY}=(1-p+pe^t)^M$, followed by optimization over
$t<0$ or $t>0$, gives
\[
\Pr(Y\le My)\le e^{-M\kl(y,p)}\quad(y<p),
\qquad
\Pr(Y\ge My)\le e^{-M\kl(y,p)}\quad(y>p),
\]
when $My$ is an integer.

Fix a nonempty fine epoch $[A,B]$ and impose the arrays
\[
U_{(h+1):A}\le u_{i,h}\quad(0\le h<A),
\qquad
U_{(h):B}\ge l_{i,h}\quad(1\le h\le B).
\]
Impose the same arrays for $V_a=1-U_a$.
Every individual failure probability is at most
\[
e^{-c_{i,h}}=\beta\omega_iw_h/4.
\]

For $A\le n\le B$, the count at $A$ is at most $B_n(p)$.
When $B_n(p)<A$,
\[
p<U_{(B_n(p)+1):A}\le u_{i,B_n(p)}.
\]
When $B_n(p)\ge A$, the upper bound $u_{i,B_n(p)}=1$ is automatic.
At time $B$, at least $B_n(p)$ observations are at most $p$, and hence
\[
p\ge U_{(h):B}\ge l_{i,h}\qquad(1\le h\le B_n(p)).
\]
Thus $p\ge\bar l_{i,B_n(p)}$.

We also need the strict-count version. If
$h=\#\{a\le n:U_a<x\}$, the same arrays imply
\[
x\le U_{(h+1):A}\le u_{i,h}\quad(h<A),
\]
and
\[
x>U_{(a):B}\ge l_{i,a}\quad(1\le a\le h).
\]
Now
\[
n-B_n(p)=\#\{a\le n:V_a<1-p\}.
\]
Applying the strict-count inequalities to $V$ at $1-p$ gives the
two reflected constraints in \eqref{eq:full-rank}.
This proves coverage simultaneously at every threshold, including
thresholds equal to observations.

A union bound over four arrays, all ranks, and all nonempty epochs gives
\[
\Pr(\text{any failure})\le
4\sum_{i=0}^{\infty}\sum_{h=0}^{\infty}\frac{\beta\omega_iw_h}{4}
=\beta,
\]
because $\sum_{h=0}^{\infty}w_h=1$. Empty epochs contribute nothing, and before
$\tau_0$ every rank interval is $[0,1]$.
The epoch failure probabilities are bounded by $\beta\omega_i$,
a summable sequence. The first Borel--Cantelli lemma therefore gives
eventual simultaneous coverage almost surely.

Finally,
\[
\bar l_{i,j}\le j/B\le j/n\le u_{i,j}.
\]
Reflection supplies the other center inequalities.
For the upper KL root, implicit differentiation shows that the root
increases with both the empirical proportion and the KL threshold.
Since $c_{i,j}$ increases with $j$, $u_{i,j}$ is nondecreasing.
The prefix maximum $\bar l_{i,j}$ is nondecreasing by construction.
The maximum defining the lower endpoint and the minimum defining
the upper endpoint therefore are both nondecreasing in $j$.
\end{proof}

\begin{lemma}[Fine-epoch asymptotics and rank profiles]
\label{lem:rg-rank-profiles}
Write $T_n(j)=[L^T_n(j),U^T_n(j)]$ and let
$t_{-,n}(j)=j/n-L^T_n(j)$,
$t_{+,n}(j)=U^T_n(j)-j/n$.

For every finite $D$,
\[
\sup_{0\le j\le D\ell(n)}
\left[
\left|\frac{nL^T_n(j)}{\ell(n)}
-a_-\!\left(\frac{j}{\ell(n)}\right)\right|
+
\left|\frac{nU^T_n(j)}{\ell(n)}
-a_+\!\left(\frac{j}{\ell(n)}\right)\right|
\right]\to0.
\]
For every deterministic nonempty rank range satisfying
\[
j_{\min,n}/\ell(n)\to\infty,\qquad
j_{\max,n}=o\{\ell(n)^5\},
\]
uniformly over that range,
\[
t_{\pm,n}(j)=\frac{\sqrt{2j\ell(n)}}n\{1+o(1)\}.
\]
Also, for every fixed $C$,
\begin{equation}
t_{\pm,n}(j)\le
\frac{C'}n\{\sqrt{j\ell(n)}+\ell(n)\},
\qquad 0\le j\le C\ell(n)^5,
\label{eq:rg-small-rank-envelope}
\end{equation}
eventually, for a finite constant $C'$.
\end{lemma}

\begin{proof}
Let $f(x)=x/\log^2x$. Since
\[
f'(x)=\frac1{\log^2x}\left(1-\frac2{\log x}\right),
\]
the epoch sequence is nondecreasing and unbounded, and is strictly
increasing eventually. Uniformly for $A=\tau_i\le n\le B=\tau_{i+1}-1$,
\[
\frac nA=1+O(\ell(n)^{-2}),\qquad
\frac Bn=1+O(\ell(n)^{-2}),\qquad
\log(i+2)=\ell(n)+O(\log\ell(n)).
\]
Consequently, uniformly for $0\le j\le C\ell(n)^5$,
\begin{equation}
c_{i,j}=\ell(n)+O(\log\ell(n)).
\label{eq:rg-fine-budget}
\end{equation}

We first show that reflection does not change the endpoints in this
small-rank range. For an upper root, put $y=Au_{i,j}$. The inequalities
\[
A\kl(j/A,y/A)\ge D(j,y),
\qquad
D(j,y):=y-j+j\log(j/y)
\ge\frac{(y-j)^2}{2y}\quad(y\ge j)
\]
give
\[
Au_{i,j}\le j+c_{i,j}+\sqrt{c_{i,j}^2+2j c_{i,j}}
\le j+2c_{i,j}+\sqrt{2j c_{i,j}}
=O(\ell(n)^5).
\]
For $h\ge B/2$, $c_{i,h}\ge\log n$ eventually. Since
$\kl(y,l)\le-\log l$ for $l\le y\le1$,
\[
l_{i,h}\le e^{-c_{i,h}/B}.
\]
For $h<B/2$, $l_{i,h}<1/2$. Hence
\[
1-\bar l_{i,n-j}\ge c_1\frac{\log n}{n},
\]
which is larger than $u_{i,j}=O(\ell(n)^5/n)$.

For the reflected lower constraint, put $h=n-j$.
If $h\ge A$, then $1-u_{i,h}=0$.
Otherwise $t=A-h$ satisfies $1\le t\le j$. Reflection of the KL equation,
and the nonpositivity of its second entropy term, give
\[
1-u_{i,h}
\le \frac tA e^{-c_{i,h}/t}
\le \frac j A e^{-c_{i,h}/j}.
\]
For $j\ge1$, the second entropy term in the equation for $l_{i,j}$
is at least $-j$, so
\[
l_{i,j}\ge
\frac j B\exp\{-(c_{i,j}+j)/j\}.
\]
Here $c_{i,h}\ge\log n$, whereas
$c_{i,j}+j=O(\ell(n)^5)$. The ratio of the preceding upper bound
for $1-u_{i,h}$ to this lower bound for $l_{i,j}$ tends to zero
uniformly. The case $j=0$ is immediate.
Therefore
\begin{equation}
T_n(j)=[\bar l_{i,j},u_{i,j}]
\quad\text{eventually, uniformly for }j\le C\ell(n)^5.
\label{eq:rg-reflection-inactive}
\end{equation}

For $M\in\{A,B\}$, $j,y=O(\ell(n)^5)$, and $y>0$,
expansion of only the second entropy term gives
\begin{equation}
M\kl(j/M,y/M)
=
j\log(j/y)+y-j+O((j+y)^2/M).
\label{eq:rg-Poisson-expansion}
\end{equation}
The remainder is $O(\ell(n)^{10}/n)=o(1)$ uniformly, since the
term $j\log(j/y)$ is kept exact even for arbitrarily small $y$.

Suppose first that $j/\ell(n)\to c^\star\in(0,\infty)$.
The upper root has $Au_{i,j}/\ell(n)$ bounded.
The normalized lower root is bounded away from zero. Along any subsequence
on which it tended to zero, the logarithmic term in
\eqref{eq:rg-Poisson-expansion}, divided by $\ell(n)$, would diverge.
Write $J(c^\star,a)=a-c^\star+c^\star\log(c^\star/a)$ for $a>0$, with $J(0,a)=a$.
Every subsequential limit therefore solves $J(c^\star,a)=1$ on the appropriate
side of $c^\star$. Uniqueness gives
\[
\frac{nu_{i,j}}{\ell(n)}\to a_+(c^\star),\qquad
\frac{nl_{i,j}}{\ell(n)}\to a_-(c^\star).
\]
If $j/\ell(n)\to0$, the lower assertion follows from $0\le Bl_{i,j}\le j$.
For the upper root, $D(j,y)\le y$ when $y\ge j$, so its normalized
limit cannot be zero. Then
$(j/\ell)\log\{(j/\ell)/(y/\ell)\}\to0$, and its limit is one.

The functions $a_\pm$ are continuous for $c^\star>0$ by the implicit
function theorem and have the stated continuous extensions at zero.
Moreover,
\[
a_-'(c^\star)
=
\frac{\log(c^\star/a_-(c^\star))}{c^\star/a_-(c^\star)-1}>0.
\]
For the prefix maximum, choose a maximizing index $h\le j$.
Along any subsequence with $j/\ell\to c^\star$, pass to a further subsequence
with $h/\ell\to e\le c^\star$. Its normalized lower root tends to
$a_-(e)\le a_-(c^\star)$, while the choice $h=j$ gives the opposite bound.
Thus the prefix maximum has the same lower profile.
If compact-uniform convergence failed, a violating sequence of
normalized ranks in $[0,D]$ would have a convergent subsequence,
contradicting these sequential conclusions. Together with \eqref{eq:rg-reflection-inactive}, this proves the first claim.

Now suppose $j/\ell(n)\to\infty$ uniformly over the stated range.
Equation \eqref{eq:rg-Poisson-expansion} and
\eqref{eq:rg-fine-budget} imply, uniformly, that $y/j\to1$ and
\[
j\{y/j-1-\log(y/j)\}=c_{i,j}+o(1).
\]
Taylor expansion at one yields
\[
u_{i,j}
=
\frac{j+\sqrt{2j c_{i,j}}\{1+o(1)\}}A,\qquad
l_{i,j}
=
\frac{j-\sqrt{2j c_{i,j}}\{1+o(1)\}}B.
\]
The change of center caused by the epoch endpoints is negligible:
\[
\frac{j|n/A-1|+j|B/n-1|}{\sqrt{j\ell(n)}}
=
O\left(\frac{\sqrt{j_{\max,n}}}{\ell(n)^{5/2}}\right)=o(1).
\]
Thus the unreflected upper and raw lower halfwidths are both
$\sqrt{2j\ell(n)}/n\{1+o(1)\}$.

It remains to check the lower prefix maximum at this finer scale.
Put $s_j=\sqrt{2j\ell(n)}$. If $h\le j-2s_j$, then
\[
j/n-l_{i,h}\ge(j-h)/n\ge2s_j/n.
\]
For $j-2s_j<h\le j$, we have $h/j\to1$ uniformly, so
$h/\ell(n)\to\infty$ and $h\le j_{\max,n}$. The raw lower-root
expansion thus gives
\[
j/n-l_{i,h}
=
(j-h)/n+\sqrt{2h\ell(n)}/n\{1+o(1)\}
\ge (1-o(1))s_j/n.
\]
The choice $h=j$ supplies the matching upper bound.
This proves the moderate-rank assertion.

Finally, the preceding upper-root inequality gives an upper halfwidth
bounded by
\[
C\{j\ell(n)^{-2}+\sqrt{j\ell(n)}+\ell(n)\}/n.
\]
For the lower root, \eqref{eq:rg-Poisson-expansion} and
\[
D(j,y)\ge (j-y)^2/(2j),\qquad 0<y\le j,
\]
give $j-Bl_{i,j}\le C\sqrt{j\ell(n)}$; the case $j=0$ is immediate.
The prefix maximum and reflected constraints can only decrease
halfwidths. Since $j\le C\ell(n)^5$ makes
$j\ell(n)^{-2}=O(\sqrt{j\ell(n)})$, this proves
\eqref{eq:rg-small-rank-envelope}.
\end{proof}

\paragraph{The lower-bound class.}
A deterministic centered rank rule consists of
\[
0\le L_n(j)\le j/n\le U_n(j)\le1,\qquad 0\le j\le n,
\]
with
\[
h_{-,n}(j)=j/n-L_n(j),\qquad
h_{+,n}(j)=U_n(j)-j/n.
\]
All times below are integers, and all simultaneous events are assumed
measurable.

Criterion \textup{(E)} is
\[
\Pr\left\{
\exists N<\infty,\ \forall n\ge N,\ \forall p\in[0,1]:
p\in[L_n(B_n(p)),U_n(B_n(p))]
\right\}>0.
\]

Criterion \textup{(R)} means that, on an extension, there are nonnegative
reference halfwidths $h^\star_{\pm,n}(p)$ and
$\epsilon_n\ge0$, $\epsilon_n\to0$ almost surely, such that
\[
\Pr\left\{
\forall n\ge n_0,\ \forall p:
G_n(p)-h^\star_{-,n}(p)\le p
\le G_n(p)+h^\star_{+,n}(p)
\right\}>0,
\]
and, almost surely, simultaneously for all $n\ge n_0,p$,
\[
(1-\epsilon_n)h^\star_{\pm,n}(p)
\le h_{\pm,n}(B_n(p))
\le(1+\epsilon_n)h^\star_{\pm,n}(p).
\]
Criterion \textup{(R)} permits references on a coupling extension.
Definition~\ref{DEF:AsympCS}, applied on the full domain at every integer
time with positive nominal coverage, implies \textup{(R)}.

\begin{lemma}[Exact-count recurrence]
\label{lem:rg-recurrence}
Let $h_n$ be preassigned deterministic nonnegative integers and
$\mu_n>0$ be deterministic. Suppose, eventually,
\[
h_n+\mu_n\le C\ell(n)^A
\]
for fixed finite $A,C>0$, and
\[
\frac{D(h_n,\mu_n)}{\ell(n)}
\longrightarrow I\in[0,1),
\qquad
D(j,\mu)=\mu-j+j\log(j/\mu).
\]
Then
\[
B_n(\mu_n/n)=h_n
\quad\text{infinitely often almost surely}.
\]
\end{lemma}

\begin{proof}
Choose $b>1$ with $bI<1$, and set
\[
n_j=\lceil e^{j^b}\rceil,\quad
p_j=\mu_{n_j}/n_j,\quad \tau_j=n_{j-1}/n_j.
\]
Then
\[
\ell(n_j)=b\log j+o(1),\qquad
\tau_j\le e^{-c_bj^{b-1}}
\]
for $j\ge j_0$, taking $j_0$ large enough that the polynomial bound
on $\mu_{n_j}$ holds as well. The probability that any old observation
lies below the new threshold is at most $\tau_j\mu_{n_j}$, and
\[
\sum_{j=j_0}^{\infty}
\Pr\{\exists i\le n_{j-1}:U_i\le p_j\}
\le
C'\sum_{j=j_0}^{\infty}(\log j)^A e^{-c_bj^{b-1}}<\infty.
\]
Thus old observations contribute zero eventually almost surely.

Define the new-block count
\[
Y_j=\sum_{i=n_{j-1}+1}^{n_j}{\bf1}_{\{U_i\le p_j\}},
\qquad
M_j=n_j-n_{j-1},\qquad
\lambda_j=M_jp_j=(1-\tau_j)\mu_{n_j}.
\]
These $Y_j$ are independent because the sample blocks are disjoint and
the thresholds are deterministic.

Expanding the falling factorial and $\log(1-p_j)$, while retaining
$\log p_j$ exactly, gives
\[
\log\Pr(Y_j=h_{n_j})
=
-\lambda_j+h_{n_j}\log\lambda_j-\log(h_{n_j}!)
+
O\left(\frac{h_{n_j}^2}{M_j}+M_jp_j^2+h_{n_j}p_j\right).
\]
The error is $o(1)$ under the polynomial-$\ell$ bound. Also,
\[
D(h_{n_j},\lambda_j)-D(h_{n_j},\mu_{n_j})
=
-\tau_j\mu_{n_j}-h_{n_j}\log(1-\tau_j)
=
O((h_{n_j}+\mu_{n_j})\tau_j)=o(1).
\]
Stirling's formula, with $0!=1$ for $h_{n_j}=0$, therefore yields
\[
\log\Pr(Y_j=h_{n_j})
=
-D(h_{n_j},\mu_{n_j})+O(\log(h_{n_j}+2))+o(1)
=
-I\ell(n_j)+o(\ell(n_j)).
\]
Hence
\[
\Pr(Y_j=h_{n_j})=j^{-bI+o(1)}.
\]
The sum diverges. The second Borel--Cantelli lemma applied to the
independent new-block events gives $Y_j=h_{n_j}$ infinitely often.
At all sufficiently large such times the old count is zero, so
$B_{n_j}(p_j)=h_{n_j}$.
\end{proof}

\begin{theorem}[Directional critical necessity]
\label{thm:rg-critical-necessity}
Suppose a deterministic centered rank rule satisfies \textup{(E)}
or \textup{(R)}. For every deterministic sequence of integer ranks
$0\le h_n\le n$ with $h_n/\ell(n)\to c^\star\in[0,\infty)$,
\[
\limsup_n\frac{nU_n(h_n)}{\ell(n)}\ge a_+(c^\star),\qquad
\liminf_n\frac{nL_n(h_n)}{\ell(n)}\le a_-(c^\star).
\]
Equivalently,
\[
\limsup_n\frac{nh_{+,n}(h_n)}{\ell(n)}
\ge a_+(c^\star)-c^\star,\qquad
\limsup_n\frac{nh_{-,n}(h_n)}{\ell(n)}
\ge c^\star-a_-(c^\star).
\]
A strict persistent violation in either direction causes failures in
that direction infinitely often almost surely.
\end{theorem}

\begin{proof}
Suppose
\[
u:=\limsup_n nU_n(h_n)/\ell(n)<a_+(c^\star).
\]
Center containment gives $u\ge c^\star$. Choose
$\max\{u,c^\star\}<a<a_+(c^\star)$ and put $\mu_n=a\ell(n)$.
Then
\[
D(h_n,\mu_n)/\ell(n)\to J(c^\star,a)<1.
\]
Lemma~\ref{lem:rg-recurrence} gives
$B_n(a\ell(n)/n)=h_n$ infinitely often. At all sufficiently large
such times, the true threshold is above $U_n(h_n)$, contradicting
\textup{(E)}.

Under \textup{(R)}, put $u_n=nU_n(h_n)/\ell(n)$.
At the same recurrent thresholds, the normalized reference upper
endpoint is at most
\[
u_n+\frac{\epsilon_n}{1-\epsilon_n}\{u_n-h_n/\ell(n)\},
\]
once $\epsilon_n<1$. Since $h_n/\ell(n)\to c^\star$, $u_n$ is eventually bounded
strictly below $a$, and $\epsilon_n\to0$, this reference endpoint is
also eventually below $a$. The reference fails infinitely often
almost surely, contradicting its positive simultaneous coverage.

For the lower endpoint, $c^\star=0$ follows from
$0\le nL_n(h_n)/\ell(n)\le h_n/\ell(n)$.
For $c^\star>0$, if
\[
l:=\liminf_n nL_n(h_n)/\ell(n)>a_-(c^\star),
\]
choose $a_-(c^\star)<a<\min\{c^\star,l\}$.
Again $J(c^\star,a)<1$, and recurrence gives lower failures.
Writing $l_n=nL_n(h_n)/\ell(n)$, the normalized reference lower endpoint
under \textup{(R)} is at least
\[
l_n-\frac{\epsilon_n}{1-\epsilon_n}\{h_n/\ell(n)-l_n\}>a
\]
eventually at those recurrent thresholds. This gives the same
contradiction. The halfwidth statements follow by subtracting
$h_n/\ell(n)\to c^\star$.
\end{proof}

\begin{corollary}[Windows and convergent endpoint profiles]
\label{cor:rg-rank-windows}
Let $W_n$ be deterministic nonempty rank sets with
\[
\sup_{j\in W_n}|j/\ell(n)-c^\star|\to0.
\]
A uniform eventual upper-endpoint deficit by a fixed positive amount
below $a_+(j/\ell(n))$ contradicts \textup{(E)} and \textup{(R)}.
For $c^\star>0$, the analogous lower-endpoint excess above
$a_-(j/\ell(n))$ also contradicts them.
In particular, convergent normalized endpoint profiles must satisfy
$u(c^\star)\ge a_+(c^\star)$ and $l(c^\star)\le a_-(c^\star)$.
\end{corollary}

\begin{proof}
Take $h_n=\min W_n$ and apply
Theorem~\ref{thm:rg-critical-necessity}, using continuity of $a_\pm$.
For convergent profiles, limsup and liminf equal the corresponding limits.
\end{proof}

\begin{theorem}[Directional moderate-rank necessity]
\label{thm:rg-moderate-necessity}
Suppose \textup{(E)} or \textup{(R)} holds.
Let $h_n$ be preassigned and deterministic, with
\[
h_n/\ell(n)\to\infty,\qquad h_n\le C\ell(n)^A
\]
eventually for fixed finite $A,C$. Then, separately for each side,
\[
\limsup_n\frac{nh_{\pm,n}(h_n)}{\sqrt{h_n\ell(n)}}\ge\sqrt2.
\]
\end{theorem}

\begin{proof}
If the upper-side limsup is $c_0<\sqrt2$, choose $c_0<c<\sqrt2$ and set
\[
\mu_n=h_n+c\sqrt{h_n\ell(n)},\qquad
x_n=c\sqrt{\ell(n)/h_n}\to0.
\]
Then
\[
D(h_n,\mu_n)
=h_n\{x_n-\log(1+x_n)\}
=\frac{c^2}{2}\ell(n)\{1+o(1)\}.
\]
Recurrence applies. At its recurrent thresholds, the distance from the
empirical center to the true threshold is
$c\sqrt{h_n\ell(n)}/n$, exceeding the reported upper halfwidth.
Under \textup{(R)}, the reference halfwidth is at most
$h_{+,n}(h_n)/(1-\epsilon_n)$ and has normalized limsup at most
$c_0<c$, so it fails too.

For the lower side use
\[
\mu_n=h_n-c\sqrt{h_n\ell(n)}>0
\]
eventually, and
\[
D(h_n,\mu_n)
=h_n\{-x_n-\log(1-x_n)\}
=\frac{c^2}{2}\ell(n)\{1+o(1)\}.
\]
The same argument proves the lower assertion.
The multiplicative comparison of actual same-center halfwidths
preserves the strict constant gap.
\end{proof}

\begin{prop}[Sparse-time obstruction]
\label{prop:rg-sparse}
There is an exact all-time, all-threshold, rank-monotone band with
coverage at least $1-\alpha$ such that, for
\[
 n_j=\left\lceil\exp(\exp(j^2))\right\rceil,\qquad
 h_j=\lfloor c^\star\ell(n_j)\rfloor,\qquad j\ge1,
\]
and every fixed $c^\star\ge0$,
\[
\frac{n_jL_{n_j}(h_j)}{\ell(n_j)}\to c^\star,\qquad
\frac{n_jU_{n_j}(h_j)}{\ell(n_j)}\to c^\star.
\]
\end{prop}

\begin{proof}
Outside the times $n_j$, report $[0,1]$.
At $n_j$, use the four-array construction of
Lemma~\ref{lem:rg-rank-exact} with $A=B=n_j$ and time budget
$\alpha w^{\rm sp}_j$, where $w^{\rm sp}_j=6/(\pi^2j^2)$.
Thus the rank threshold is
\[
c_{j,h}=\log\{4/(\alpha w^{\rm sp}_jw_h)\}.
\]
The same four-array union bound gives exact all-time coverage;
the same deterministic argument gives rank monotonicity.

Now $\ell(n_j)\sim j^2$, $h_j=O(j^2)$, and
$c_{j,h_j}=O(\log j)=o(\ell(n_j))$.
The Poisson expansion shows that the two raw roots, multiplied by
$n_j/\ell(n_j)$, converge to $c^\star$: for $c^\star>0$, their limiting equation
is $J(c^\star,a)=0$, whose only solution is $a=c^\star$.
For $c^\star=0$, $h_j=0$ and the upper root is
$1-e^{-c_{j,0}/n_j}$, whose normalized limit is zero.
The final lower endpoint lies between the raw lower root and $h_j/n_j$;
the final upper endpoint lies between $h_j/n_j$ and the raw upper root.
These sandwiches prove the claims.
\end{proof}
\section{Proofs for the full-domain SCR}\label{supp:intersection}
We prove Theorems~\ref{THM:full} and~\ref{THM:full-widths} in the
uniform model. Lemma~\ref{lem:rg-PIT} transfers coverage simultaneously
to all real thresholds under any continuous sampling CDF. Fix the tuning
parameters of Section~\ref{sec:full-domain} and use the ideal
integer-time quantiles on each nonempty $E_{m,k}$. In the proofs of these
two theorems we suppress the argument of $Q^\dagger_{m,k}$ when it is
evaluated at $\delta^I_{m,k}$. At rank $j$ the corresponding Wilson interval
is $W_n$, and $A_n$ is given by \eqref{eq:full-anchor}. Let
$\mathcal K_n^{\rm cen}$ be the integer ranks with
$\varepsilon\le j/n\le1-\varepsilon$. Write
\[
 g_{m,n}(p)=q_{m,k}(p)v_{a_{m,k}}(p)/\sqrt n,\qquad
 C_{m,n}(j)=G_{m,n}(j/n)\cap T_n(j).
\]
Here $v_a$ is the regularized standard deviation defined in
Section~\ref{sec:full-domain}, and $T_n^b$ denotes the rank interval
\eqref{eq:full-rank} with total budget $b$.

For fixed $\eta>1$, Lemma~\ref{lem:rg-calibration} gives
$N_{m,k}\le n<\eta N_{m,k}$ on a nonempty epoch. At fixed $m$,
$\log N_{m,k}=k\log\eta+O_m(1)$ and
$\ell(n)=\log k+O_{m,\eta}(1)$ as $k\to\infty$, uniformly within an
epoch. Rounding can leave finitely many early epochs empty. Their
nominal weights enter the budget sums, and they contribute no failure
events. All epochs are nonempty once $m(\eta-1)\ge1$.

The interior and tail allocations satisfy
$\sum_{k=0}^{\infty}\delta^I_{m,k}=\alpha-\beta_m$ for every $m$. As $m\to\infty$
the cap is inactive, and $N_{m,k}/(m\eta^k)=1+O(m^{-1})$ uniformly in
$k$. Consequently
\[
 \beta_m=2\alpha\sum_{k=0}^{\infty}\pi_k r_{m,k}
 =2\alpha m^{-\xi}
   \left(\sum_{k=0}^{\infty}\pi_k\eta^{-\xi k}\right)\{1+O(m^{-1})\}
 \asymp m^{-\xi}.
\]
With $b_G=b_R=\beta_m/2$ and $d_{m,k}=b_G\omega_k/4$, the interior,
bridge and rank events have total nominal budget
$\sum_{k=0}^{\infty}\delta^I_{m,k}+4\sum_{k=0}^{\infty} d_{m,k}+b_R=\alpha$.
Since $N_{m,k}r_{m,k}$ grows polynomially,
$N_{m,k}a_{m,k}=\ell(N_{m,k})^4$ for all sufficiently large $N_{m,k}$.
Thus $na_{m,k}\asymp_\eta\ell(n)^4$. The local coupling lemma applies
eventually at fixed $m$, and from the first epoch as $m\to\infty$.
Write $t^b_{\pm,n}$ for the actual side widths of $T_n^b$,
$A_i=\tau_i$, $B_i=\tau_{i+1}-1$, and $g_n=g_{m,n}$.
For the quantile proof below,
\[
Z_{m,k}(D)=\sup_{\substack{n\in E_{m,k}\\p\in D}}
 \frac{|K(n,p)|}{\sqrt{np(1-p)}},\qquad
\widehat Z^T_{m,k}(a)=\sup_{\substack{n\in E_{m,k}\\p\in[0,a]\cup[1-a,1]}}
 \frac{|K(n,p)|}{\sqrt{na(1-a)}}.
\]
We write $q(Z;\delta)$ for the upper $\delta$ quantile.

\begin{lemma}[Uniform stability when the rank budget is reduced]\label{lem:rank-stable}
Fix $0<b'\le b<1$, let $C=\log(b/b')$, and put
$c_i^{\min}=\log(8/(b\omega_i))$. At any time in fine epoch $i$, separately
for both actual side widths,
\begin{equation}
 t^b_{\pm,n}(j)\le t^{b'}_{\pm,n}(j)
 \le \left(1+\frac C{c_i^{\min}}\right)t^b_{\pm,n}(j)
 \quad(0\le j\le n).
\label{eq:pb-9}
\end{equation}
Matched zero widths are included. In particular the equivalence is uniform
in all ranks as $n\to\infty$.
\end{lemma}
\begin{proof}
For fixed $y$, the function $h\mapsto\kl(y,y\pm h)$ is convex,
nonnegative, increasing on its side, and zero at $h=0$. Hence increasing
its right-hand side from $c$ to $c+C$ increases the inverse displacement
by a factor between one and $(c+C)/c$; truncation at the boundary preserves
this statement. The actual upper displacement from $j/n$ is a nonnegative
epoch offset $j/A_i-j/n$ plus this root displacement. For a lower root with
index $h\le j$, it is $j/n-h/B_i$ plus the lower root displacement.
Both offsets are nonnegative. The lower prefix maximum corresponds to a
minimum of these displacements. The reflected terms have exactly the same
form with $j$ replaced by $n-j$. Constants, sums with nonnegative offsets,
and minima preserve a common multiplicative bound. Every threshold
$c_{i,h}$ is at least $c_i^{\min}$, proving \eqref{eq:pb-9}.
\end{proof}

\begin{lemma}[Central rank widths]\label{lem:pb-central}
For each $\varepsilon\in(0,1/2)$ and each fixed upper bound $b_0<1$, there
is $c_\varepsilon>0$ such that for all sufficiently large $n$, all
$0<b\le b_0$, and all $j/n\in[\varepsilon,1-\varepsilon]$,
\begin{equation}
t^b_{\pm,n}(j)\ge c_\varepsilon\sqrt{\log n/n}.
\label{eq:pb-14}
\end{equation}
For fixed $b$, both rank side widths also tend to zero uniformly on this
central interval.
\end{lemma}
\begin{proof}
Consider an upper root. If its epoch offset is at least a small constant
times $\sqrt{\log n/n}$, the assertion follows. Otherwise its binomial
center stays in a fixed compact subset of $(0,1)$, its rank is of order
$n$, and $c_{i,j}\ge c\log n$. On that compact subset,
$\kl(y,y+h)\le C h^2$ for small $h$, so the root displacement is at least
$c'\sqrt{\log n/n}$. A root that is not small gives a stronger bound.
For a lower prefix root with index $h\le j$, either the offset
$j/n-h/B_i$ gives the bound, or $h/B_i$ is in the same compact subset,
$h\asymp n$, and the identical KL argument applies. Minima and reflection
preserve the bound. Increasing the band by decreasing $b$ cannot hurt it.
For fixed $b$, the upper KL inversion bound and the fine-epoch estimates of Lemma~\ref{lem:rg-rank-profiles} bound all relevant
central side widths by $C\ell(n)^{-2}+C\sqrt{\log n/n}$, which tends to zero.
\end{proof}

\begin{lemma}[Interior and bridge quantiles]\label{lem:q}
For fixed $m$, uniformly over $n\in E_{m,k}$ as $k\to\infty$,
\begin{equation}
\frac{Q^\dagger_{m,k}}{\sqrt{\ell(n)}}\longrightarrow C_s:=\sqrt{2(s+1)},\qquad
 \frac{Q^T_{m,k}}{\sqrt{2\xi r_{m,k}\log N_{m,k}}}\longrightarrow1.
\label{eq:pb-19}
\end{equation}
Multiplying either error level by a fixed $\theta\in(0,1]$
changes either quantile by a relative $o(1)$.
Let $D_{m,k}=\{p:a_{m,k}\le p_*\le2r_{m,k}\}$ and fix $b_G>0$.
With $d_{m,k}=b_G\omega_k/4$, define, whenever $d_{m,k}<1$,
\begin{equation}
 q^B_{m,k}=\max\{q(Z_{m,k}(D_{m,k});d_{m,k}),q(\widehat Z^T_{m,k}(a_{m,k});d_{m,k})\}.
\label{eq:pb-20}
\end{equation}
Then $q^B_{m,k}/\sqrt{\ell(n)}\to2$. A fixed multiplicative reduction of
$d_{m,k}$ again changes $q^B_{m,k}$ by relative $o(1)$.
For $b_G\asymp\beta_m$, uniformly in $k$ for all sufficiently large $m$,
\begin{equation}
Q^\dagger_{m,k}\le C\sqrt{\ell(N_{m,k})},\qquad
 q^B_{m,k}\le C\{\sqrt{\ell(N_{m,k})}+\sqrt{\log m}\}.
\label{eq:pb-21}
\end{equation}
\end{lemma}
\begin{proof}
With log time and logit probability, the standardized Kiefer process is a
stationary Gaussian field with covariance
$\exp(-|t-u|/2)\exp(-|x-y|/2)$. By Lemma~\ref{lem:rg-calibration} the log-time range lies in
$[0,\log\eta]$ after translation, so the expected absolute supremum
on a unit logit cell is bounded by a constant depending only on $\eta$. Gaussian concentration
and a union bound over $M$ such cells give
$q(\delta)\le C+\sqrt{2\log(M/\delta)}$.
On $[r_{m,k},1-r_{m,k}]$ the logit length is $2\xi\log N_{m,k}+O(1)$, so
$M\asymp\log N_{m,k}\asymp k$ at fixed $m$. Also
$\log(1/\delta^I_{m,k})=s\log k+O(1)$, proving the upper constant in \eqref{eq:pb-19}.
For a matching lower bound, retain time $N_{m,k}$ and logit points separated
by $4\log k$. There are $P_k\asymp k/\log k$ such points, each with
variance one and pairwise correlations at most $k^{-2}$.
Fix $0<\rho<\min(s,1)$. At $u^2=2(s+1-\rho)\log k$, a Gaussian coordinate has upper-tail
probability $k^{-(s+1-\rho)+o(1)}$. The two-coordinate tail is
$(1+o(1))$ times the product, uniformly: integrate the bivariate density,
whose relative exponent is $O(k^{-2}(x^2+y^2))$, on a bounded multiple of
$u$ and bound the remaining tail by a larger exponential threshold.
The first two terms of Bonferroni therefore give exceedance probability
$k^{-s+\rho+o(1)}$, larger than $\delta^I_{m,k}$. Let $\rho\downarrow0$.

For the raw tail, the normalized supremum has bounded mean and maximal
coordinate variance one after division by $\sqrt{r_{m,k}(1-r_{m,k})}$.
Retaining $p=r_{m,k},n=N_{m,k}$ gives a standard absolute normal lower bound;
concentration gives an upper bound equal to a constant plus
$\sqrt{2\log(1/\delta^T_{m,k})}$.
Since $\log(1/\delta^T_{m,k})\sim\xi\log N_{m,k}$ and $r_{m,k}\to0$, the second
limit in \eqref{eq:pb-19} follows.
For \eqref{eq:pb-20}, the logit length of $[a_{m,k},2r_{m,k}]$ is
$(1-\xi)\log N_{m,k}+O(\log\ell(N_{m,k}))$. It is therefore again of order
$k$, while $\log(1/d_{m,k})=\log k+O(\log\log k)$ at fixed $m$.
The preceding cell and separated-point argument gives constant two for
its standardized part. The normalized-tail part has constant at most
$\sqrt2$, so taking their maximum preserves two. Fixed factors in error
levels only add constants to their logarithms. Finally, the cell counts
are $O(\log N_{m,k})$, $\log(k+2)\le C+\ell(N_{m,k})$, and
$\log(1/\beta_m)=\xi\log m+O(1)$; these observations prove \eqref{eq:pb-21}.
\end{proof}

\begin{lemma}[Connected inversion and relative side-width stability]\label{lem:geom}
For any continuous positive $g$ on $[0,1]$, the hull of
$\{p:|p-y|\le g(p)\}$ contains $y$ and has nondecreasing endpoints in
$y$. If $g$ is symmetric about $1/2$, the interval is reflection symmetric.
If $\operatorname{Lip}(g)=\rho<1$, the acceptance set itself is an interval
and its actual side widths satisfy
\begin{equation}
\min\{b_\pm(y),g(y)/(1+\rho)\}\le h_\pm(y)
 \le\min\{b_\pm(y),g(y)/(1-\rho)\},\quad
 b_-(y)=y,\ b_+(y)=1-y.
\label{eq:pb-28}
\end{equation}
If $g\le g^*\le(1+\epsilon)g$ and $(1+\epsilon)\rho<1$, then
\begin{equation}
h_\pm\le h_\pm^*\le
 \frac{(1+\epsilon)(1-\rho)}{1-(1+\epsilon)\rho}\,h_\pm.
\label{eq:pb-29}
\end{equation}
This includes clipped and zero side widths. For $g_n$ in \eqref{eq:full-bridge},
\begin{equation}
\operatorname{Lip}(g_n)\le
 \frac{\max(Q^\dagger_{m,k},q^B_{m,k})}{2\sqrt{na_{m,k}(1-a_{m,k})}}+
 \frac{\sqrt2|Q^\dagger_{m,k}-q^B_{m,k}|}{\sqrt{nr_{m,k}}}\longrightarrow0
\label{eq:pb-30}
\end{equation}
for fixed $m$.
\end{lemma}
\begin{proof}
The feasible set is compact and contains $y$. If $y_1<y_2$ and a feasible
$p$ for $y_2$ were smaller than the lower endpoint at $y_1$, then
$p<y_1<y_2$ and moving the center toward $p$ would retain feasibility,
a contradiction. The upper endpoint is treated in reverse. Symmetry is
immediate. For $\rho<1$, the functions $p-g(p)$ and $p+g(p)$ are strictly
increasing, so their sublevel and superlevel conditions intersect in an
interval. At an unclipped endpoint its displacement $h$ solves
$h=g(y\pm h)$. Comparing this with $g(y)$ proves \eqref{eq:pb-28}; if the boundary
is reached, truncate the bounds as displayed.
For \eqref{eq:pb-29}, if the original side is already clipped then both sides are
identically the boundary distance. Otherwise $h=g(y\pm h)$ and the new
endpoint satisfies
$h^*\le(1+\epsilon)\{h+\rho(h^*-h)\}$, since nesting gives $h^*\ge h$.
Rearranging gives \eqref{eq:pb-29}. At a zero boundary distance both sides are zero.
Finally $v_a$ has Lipschitz constant at most $1/(2\sqrt{a(1-a)})$.
The critical value $q_{m,k}(p)$ varies only on $r_{m,k}<p_*<2r_{m,k}$.
There $v_{a_{m,k}}\le\sqrt{2r_{m,k}}$ and the absolute slope of $q_{m,k}$ is
$|Q^\dagger_{m,k}-q^B_{m,k}|/r_{m,k}$. This proves \eqref{eq:pb-30}. Since
$na_{m,k}\asymp\ell(n)^4$, $nr_{m,k}$ grows polynomially, and both quantiles
are $O(\sqrt{\ell(n)})$ at fixed $m$, its right side tends to zero.
\end{proof}

\begin{lemma}[Bridge coverage with the pooled error budget]\label{thm:bridge}
The intervals $C_{m,n}(j)=G_{m,n}(j/n)\cap T_n(j)$ are nonempty,
connected, rank-monotone, reflection symmetric, and have a fixed-$m$
reference at level $1-\alpha$ with the
pooled error budget above. They also have direct asymptotic anytime-valid coverage at least $1-\alpha$
for the family $\beta_m$ in the pooled-budget identity above.
The burn-in argument treats this changing budget uniformly.
\end{lemma}
\begin{proof}
Geometry follows from Lemmas~\ref{lem:rg-rank-exact} and \ref{lem:geom}.
For the reference use the interior event for the single marginal
$K^-$ at level $\delta^I_{m,k}$. For each of $K^-,K^+$ retain two
bridge events, respectively on $D_{m,k}$ and on the normalized tails at
$a_{m,k}$, each at error level $d_{m,k}$. The maximum in \eqref{eq:pb-20} covers both
statistics, so their union-bound cost is $4d_{m,k}$ under the two marginal
Kiefer laws. Intersecting with the exact rank event of cost $b_R$ gives
the pooled error budget $\alpha$.

At time $n$, inflate the interior coefficient by
$e^I_n=R_n/\sqrt{nr_{m,k}(1-r_{m,k})}$ and the bridge coefficient by
$e^B_n=D_{n,a_{m,k}}$. Denote the resulting score function by $g_n^*$.
If $p_*\le r_{m,k}$, the appropriate marginal bridge event and Lemma~\ref{lem:rg-coupling} imply
$|G_n(p)-p|\le(q^B_{m,k}+e^B_n)v_{a_{m,k}}(p)/\sqrt n$.
If $p_*\ge2r_{m,k}$, the interior event gives the corresponding bound
with $Q^\dagger_{m,k}+e^I_n$. In the overlap $r_{m,k}\le p_*\le2r_{m,k}$,
both empirical bounds hold with the scale $v_{a_{m,k}}(p)=\sqrt{p(1-p)}$.
Give the interior coefficient weight $(p_*-r_{m,k})/r_{m,k}$ and the
bridge coefficient the complementary weight. Their convex combination
still bounds the fluctuation and gives precisely $g_n^*(p)$ after scaling.
Thus the inflated hull, intersected with the unchanged exact rank band,
is an exact reference on the stated Gaussian and rank event.
For fixed $m$, Lemma~\ref{lem:rg-coupling}, \eqref{eq:pb-19}, and \eqref{eq:pb-20} give
$g_n\le g_n^*\le(1+\epsilon_n)g_n$ with $\epsilon_n\to0$ a.s., uniformly in $p$.
Equation \eqref{eq:pb-29} and taking minima with the unchanged rank widths establish
the sidewise comparison in Definition~\ref{DEF:AsympCS} for all sufficiently
large $n$. At earlier times the reported interval is contained in the
inflated interval, so comparison error one suffices. If $na_{m,k}<1$,
take $[0,1]$ as the reference.

For direct coverage, let $m\to\infty$. Uniformly for $n\ge m$,
$a_{m,k}=\ell(N_{m,k})^4/N_{m,k}$ once $m$ is large, and outside the exceptional
coupling event in Lemma~\ref{lem:rg-coupling} the score errors satisfy
\begin{equation}
e^I_{m,k}\le C N_{m,k}^{-(1-\xi)/2}\log^2N_{m,k},\qquad
 e^B_{m,k}\le C\frac{\log\ell(N_{m,k})}{\ell(N_{m,k})}.
\label{eq:pb-31}
\end{equation}
The shifted interior probabilities sum, by Lemma~\ref{lem:rg-unit-shift}, to at most
$(\alpha-\beta_m)(1+o(1))$ because
$\sup_k e^I_{m,k}(Q^\dagger_{m,k}+1)\to0$.
For the bridge, Lemma~\ref{lem:rg-unit-shift} and \eqref{eq:rg-positive-relative} bound the total shifted failure probability by
\[
b_G\exp\{C\sup_k e^B_{m,k}(q^B_{m,k}+1)\}.
\]
By \eqref{eq:pb-21} and \eqref{eq:pb-31}, the exponent is
$o(1)+O(\sqrt{\log m}\,\log\ell(m)/\ell(m))=o(\log m)$.
Since $b_G\asymp m^{-\xi}$, this expression tends to zero.
The exact rank failure probability is at most $b_R\to0$, and the
coupling exceptional probability tends to zero. The same deterministic
true-$p$ overlap argument therefore proves the direct burn-in assertion.
\end{proof}

\begin{lemma}[Branches and monotonicity of the restricted hull]
\label{hy:branches}
Fix $n\ge1$, $q,b>0$, $0<r<1/2$, and $y\in[0,1]$. Let
\[
 w_\pm(y)=\frac{y+q^2/(2n)\ \pm\
 q\sqrt{y(1-y)/n+q^2/(4n^2)}}{1+q^2/n},
 \qquad s_r=q\sqrt{r(1-r)/n}.
\]
Define $W(y)=[w_-(y),w_+(y)]$, $V(y)=[y-b,y+b]$, and
\[
 H(y)=(W(y)\cap[r,1-r])
       \cup(V(y)\cap([0,r]\cup[1-r,1])).
\]
Its three possible components are
\[
 H_L=[(y-b)\vee0,(y+b)\wedge r],\quad
 H_I=[w_-\vee r,w_+\wedge(1-r)],\quad
 H_R=[(y-b)\vee(1-r),(y+b)\wedge1].
\]
They are present precisely on, respectively,
\[
 \mathcal V_L=\{y\le r+b\},\quad
 \mathcal V_I=\{r-s_r\le y\le1-r+s_r\},\quad
 \mathcal V_R=\{y\ge1-r-b\}.
\]
Empty components are discarded. With $\mathsf H=\operatorname{hull}(H)=[L_H,U_H]$, the exact
endpoint formulas, including equality at the switches, are
\[
 L_H(y)=\begin{cases}
 (y-b)\vee0,&\mathcal V_L,\\
 w_-(y)\vee r,&\mathcal V_L^c\cap\mathcal V_I,\\
 (y-b)\vee(1-r),&\mathcal V_L^c\cap\mathcal V_I^c,
 \end{cases}
\]
\[
 U_H(y)=\begin{cases}
 (y+b)\wedge1,&\mathcal V_R,\\
 w_+(y)\wedge(1-r),&\mathcal V_R^c\cap\mathcal V_I,\\
 (y+b)\wedge r,&\mathcal V_R^c\cap\mathcal V_I^c.
 \end{cases}
\]
The last branches are necessarily valid. The raw union is compact and
contains $y$. Both hull endpoints are nondecreasing Borel functions of
$y$, and $L_H(y)=1-U_H(1-y)$. With $q=Q^\dagger_{m,k}$, $b=Q^T_{m,k}/\sqrt n$
and $r=r_{m,k}$, this gives $\mathsf H(j/n)=A_n(j)$ in \eqref{eq:full-anchor}.
\end{lemma}

\begin{proof}
Wilson inversion is exactly $|p-y|\le q\sqrt{p(1-p)/n}$.
If $y<r$, the Wilson interval intersects $[r,1-r]$ exactly when it
contains $r$, namely $y\ge r-s_r$. If $y>1-r$, the reflected condition
is $y\le1-r+s_r$. If $y\in[r,1-r]$, it already contains $y$.
This proves the middle validity condition. Direct intersection proves
the other two conditions and all three component formulas.
The left component, when present, precedes every other component;
the right component, when present, follows every other component.
The priority formulas follow. The appropriate component always contains
$y$, so at least one is present. Closed bounded components give compactness.

For monotonicity, let $y_1<y_2$ and let $p$ be feasible at $y_1$.
If $p>y_2$, moving the center from $y_1$ to $y_2$ decreases $|p-y|$,
while the probability region to which $p$ belongs is unchanged. Hence
$p$ remains feasible at $y_2$. If $p\le y_2$, it is already no larger
than the upper hull endpoint at $y_2$, which contains $y_2$.
Taking the largest feasible $p$ proves $U_H(y_1)\le U_H(y_2)$.
For the lower endpoint, apply the same argument to a feasible $p$ at
$y_2$: if $p<y_1$ it remains feasible at $y_1$, and otherwise it is
no smaller than $L_H(y_1)\le y_1$. Thus $L_H(y_1)\le L_H(y_2)$.
Monotone functions are Borel. Reflection exchanges the left and right
components and the two Wilson roots, giving the stated identity.
\end{proof}

\begin{lemma}[Rank monotonicity and eventual equality with the intersection]
\label{lem:rank-geometry}
Use the rank interval and index set $\mathcal K_n^{\rm cen}$.
For any positive Gaussian critical values, the reported interval $[L^P(j),U^P(j)]$ contains $j/n$.
Its endpoints are nondecreasing and reflection symmetric.
It is contained in $A_n(j)$ from \eqref{eq:full-anchor},
with equality on $\mathcal K_n^{\rm cen}$.

Under the ideal calibrated specialization, for every fixed $m$
there is a deterministic $N_H(m)\ge m$ such that
\[
 [L^P(j),U^P(j)]=C_{m,n}(j),
 \qquad n\ge N_H(m),\quad 0\le j\le n.
\]
\end{lemma}

\begin{proof}
The bridge score is positive, continuous, symmetric and independent
of its empirical center.
The moving-center argument of Lemma~\ref{hy:branches} makes its
accepted hull centered, rank-monotone and reflection symmetric,
even when the acceptance set is disconnected.
The prescribed rank construction has the same properties.
Their intersection $C=G\cap T$ therefore has these properties.

Lemma~\ref{hy:branches} gives the same monotonicity and symmetry for $A$.
At every rank $A\cap C\subseteq J_n\subseteq A$. In
\eqref{eq:full-monotone}, taking the suffix minimum of the lower
endpoints and the prefix maximum of the upper endpoints gives
nondecreasing arrays. Any rank-monotone band containing $J_n$ must
have lower endpoints no larger than these suffix minima and upper
endpoints no smaller than these prefix maxima. Thus the reported interval is the smallest
such enlargement. It lies inside $A_n(j)$ and satisfies
\begin{equation}
 [L^P(j),U^P(j)]\supseteq A_n(j)\cap C_{m,n}(j).
 \label{eq:interval-containment}
\end{equation}
On $\mathcal K_n^{\rm cen}$ the enlargement equals $A_n$ because $J_n=A_n$ there. Each interval contains the empirical
fraction, and reflection interchanges the two endpoint operations. If
$C=A$ on $\mathcal K_n^{\rm cen}$, then $J_n=A\cap C$ at every rank. Its endpoints are
already nondecreasing, so the enlargement equals $A\cap C$.

Fix $m$. The quantile asymptotics of Lemma~\ref{lem:q} give
\[
 \frac{Q^\dagger_{m,k}}{\sqrt{\ell(n)}}\to\sqrt{2(s+1)}>2,\qquad
 \frac{q^B_{m,k}}{\sqrt{\ell(n)}}\to2,\qquad
 Q^T_{m,k}\sim\sqrt{2\xi r_{m,k}\log N_{m,k}},
\]
uniformly within each epoch.
Consequently, eventually,
\[
 q^B_{m,k}\le Q^\dagger_{m,k},\qquad
 q^B_{m,k}\sqrt{r_{m,k}(1-r_{m,k})}\le Q^T_{m,k}.
\]

For any candidate probability $p\in[r_{m,k},1-r_{m,k}]$,
the regularizer is inactive because $a_{m,k}\le r_{m,k}$, and
\[
 g_{m,n}(p)\le Q^\dagger_{m,k}\sqrt{p(1-p)/n}.
\]
For any candidate tail probability, $q_{m,k}(p)=q^B_{m,k}$ and
\[
 g_{m,n}(p)\le
 q^B_{m,k}\sqrt{r_{m,k}(1-r_{m,k})/n}\le Q^T_{m,k}/\sqrt n.
\]
Thus every point of the bridge acceptance set belongs
to the appropriate component of the raw restricted union.
Taking hulls only after this inclusion gives
\begin{equation}
 G_{m,n}(y)\subseteq\mathsf H(y)
 \label{hy:G-subset-H}
\end{equation}
for every center $y$, eventually in the fixed row.

Uniformly for $j/n\in[\varepsilon,1-\varepsilon]$, the Wilson roots eventually
lie in $[2r_{m,k},1-2r_{m,k}]$, while both tail components are absent
because $Q^T_{m,k}/\sqrt n\to0$.
Hence $A=W$ on $\mathcal K_n^{\rm cen}$.
Every bridge-accepted point satisfies
\[
 |p-j/n|\le\frac{\max(Q^\dagger_{m,k},q^B_{m,k})}{2\sqrt n}=o(1).
\]
Such points therefore also lie in $[2r_{m,k},1-2r_{m,k}]$, where the
bridge inequality is exactly the Wilson inequality.
Conversely, every Wilson point there is bridge-accepted.
Thus $G=W$ on $\mathcal K_n^{\rm cen}$ eventually.

By \eqref{eq:pb-14}, both rank halfwidths are at least
$c\sqrt{\log n/n}$ on $\mathcal K_n^{\rm cen}$, whereas the Wilson sides are
$O(\sqrt{\ell(n)/n})$.
Therefore $T$ contains $W$ on $\mathcal K_n^{\rm cen}$ eventually, and $C=A=W$ there.
The monotonicity argument now gives $[L^P(j),U^P(j)]=A_n(j)\cap C_{m,n}(j)$
at every rank. By \eqref{hy:G-subset-H}, this intersection equals $C_{m,n}(j)$.
Every ingredient is deterministic at fixed $m$, yielding $N_H(m)$.
\end{proof}

\begin{proof}[Proof of Theorem~\ref{THM:full}]
The geometry follows from Lemma~\ref{lem:rank-geometry}.
Lemma~\ref{thm:bridge} supplies a fixed-row exact reference $C^\star$
for $C=G\cap T$ with uniformly multiplicatively equivalent actual sides.
Its error budget is
\[
 \sum_{k=0}^{\infty}\delta^I_{m,k}+4\sum_{k=0}^{\infty} d_{m,k}+b_R
 =(\alpha-\beta_m)+\beta_m/2+\beta_m/2=\alpha.
\]
By Lemma~\ref{lem:rank-geometry}, the reported interval equals $C_{m,n}(j)$ at every rank once $n\ge N_H(m)$.
Use $[0,1]$ as the reference before $N_H(m)$ and $C^\star$ thereafter.
The initial segment has comparison error one, while the later
actual-side comparison is exactly that of Lemma~\ref{thm:bridge},
including clipped and zero sides. This proves
Definition~\ref{DEF:AsympCS}.

For direct burn-in, \eqref{eq:interval-containment} gives containment
of $A_n(j)\cap C_{m,n}(j)$ at every rank and time.
Outside a coupling exception of probability $o(1)$, deterministic
epoch envelopes can be chosen as
\[
 e_{m,k}^I=C N_{m,k}^{-(1-\xi)/2}\log^2N_{m,k},\qquad
 e_{m,k}^B=C\frac{\log\ell(N_{m,k})}{\ell(N_{m,k})}.
\]
The residual for the tail component of $A_n$, normalized by $\sqrt{nr_{m,k}}$, obeys
the first envelope as well.
In each epoch one interior event for $K^-$ on $I_{m,k}$ at level
$\delta^I_{m,k}$ controls both $A_n$ and $G_{m,n}$. Counting it once
gives total shifted failure probability at most
$(\alpha-\beta_m)(1+o(1))$ for the interior.

The changing-budget quantile bound is
\[
 q^B_{m,k}+1\le C\{\sqrt{\ell(N_{m,k})}+\sqrt{\log m}\}.
\]
Put $L_m=\ell(m)$ and
$\Xi_m=\sup_k e_{m,k}^B(q^B_{m,k}+1)$.
For all sufficiently large $m$, monotonicity of
$\log t/\sqrt t$ and $\log t/t$ on the relevant range gives
\[
 \Xi_m\le C\left\{
 \frac{\log L_m}{\sqrt{L_m}}
 +\frac{\sqrt{\log m}\log L_m}{L_m}\right\}
 =o(\log m).
\]
The four shifted bridge-event sums are therefore at most
\[
 \frac{\beta_m}{2}\exp(C\Xi_m)
 =m^{-\xi+o(1)}=o(1),
\]
using $\beta_m\asymp m^{-\xi}$.
The rank failure probability is at most $b_R=\beta_m/2=o(1)$.

For the tail component of $A_n$,
\[
 Q^T_{m,k}/\sqrt{r_{m,k}}=O(\sqrt{\log N_{m,k}})
\]
uniformly for large $m$.
Its product with the normalized residual envelope tends uniformly
to zero, since
$N^{-(1-\xi)/2}\log^{5/2}N\to0$.
Lemma~\ref{lem:rg-Gaussian-regularity} applied to the normalized
tail statistic therefore bounds the additional raw-tail failures by
$(1+o(1))\sum_{k=0}^{\infty}\delta^T_{m,k}=\beta_m(1+o(1))$.
Including the coupling exception, the total bound is
\[
 (\alpha-\beta_m)(1+o(1))
 +\frac{\beta_m}{2}e^{C\Xi_m}
 +\frac{\beta_m}{2}
 +\beta_m(1+o(1))+o(1)
 =\alpha+o(1).
\]
On the complementary event the true probability lies in the appropriate
component of \eqref{eq:full-anchor} and in $C$, hence in the reported interval.
Lemma~\ref{lem:rg-PIT} transfers the statement to every continuous
CDF, with identical row probabilities.
This proves direct asymptotic anytime-valid coverage.
\end{proof}

\begin{proof}[Proof of Theorem~\ref{THM:full-widths}]
By Lemma~\ref{lem:rank-geometry}, all sufficiently late arrays equal
$C=G\cap T$. At each integer rank $j$, use the halfwidths $h_\pm(j)$
in Theorem~\ref{THM:full-widths}.
For $j\le D\ell(n)$, the uniform small-rank
profiles place the whole interval $T_n(j)$ within $O(\ell(n)/n)$ of
$j/n$. On the other hand,
\[
 \inf_p g_{m,n}(p)\ge
 \min(Q^\dagger_{m,k},q^B_{m,k})\sqrt{a_{m,k}(1-a_{m,k})/n}
 \asymp\ell(n)^{5/2}/n.
\]
Thus the whole rank interval is bridge-accepted eventually, uniformly
on these ranks. This proves equality with $T$, and its established
profiles give the first assertions, including the zero inner side.

For the moderate range, the rank lemma gives both endpoint distances
uniformly as
\[
 (\sqrt2+o(1))\sqrt{j\ell(n)}/n.
\]
Every point of $T_n(j)$ is $(1+o(1))j/n$ uniformly, since
$j_{\min}/\ell(n)\to\infty$.
Also $j/n=o(r_{m,k})$ uniformly, since $j_{\max,n}=o\{\ell(n)^5\}$
and $nr_{m,k}$ grows polynomially. The bridge coefficient throughout these intervals is
$q^B_{m,k}$, and its variance regularizer can only increase the allowance.
Therefore throughout $T_n(j)$ the bridge allowance is at least
\[
 (2-o(1))\sqrt{j\ell(n)}/n.
\]
The strict gap $2>\sqrt2$ proves that the whole rank interval is
accepted. Lemma~\ref{lem:rg-rank-profiles} then gives the moderate-rank limits.
Reflection gives the right-tail assertions.

For the global bound, use the rank envelope and reflection when
$\min(j,n-j)\le\ell(n)^4$.
Otherwise $na_{m,k}\le(n/N_{m,k})\ell(N_{m,k})^4
\le\eta\ell(n)^4$ and
$(j/n)(1-j/n)\ge\min(j,n-j)/(2n)$, whence
$v_{a_{m,k}}(j/n)\le C\sqrt{(j/n)(1-j/n)}$.
For a positive score $g$ with Lipschitz constant $\rho<1$,
Lemma~\ref{lem:geom} gives, at every center $y\in[0,1]$,
\[
 h^G_\pm(y)\le\min\{b_\pm(y),g(y)/(1-\rho)\},\quad
 b_-(y)=y,\quad b_+(y)=1-y.
\]
At $y=j/n$, the bound $\rho_n\to0$ and the fixed-row quantile estimates
give the claimed global envelope for $G$, and intersecting with $T$
can only reduce either side.

\end{proof}

\begin{prop}[Continuous-CDF compatibility under ideal calibration]
\label{hy:CDF}
For any fixed $m\ge1$, at all sufficiently large $n$ the ideal
full-domain intervals contain the half-grid intervals
\[
 \left[\frac{(j-1/2)_+}{n},\
       \min\left\{1,\frac{j+1/2}{n}\right\}\right],
 \qquad 0\le j\le n.
\]
This inclusion holds at every $n\ge m$ if
\[
 q_*^2(1-r_{m,0})\,m a_{m,0}\ge\tfrac14,\qquad
 q_*=\Phi^{-1}\!\left(1-\tfrac12\max\{\alpha/\zeta(s),\alpha/8\}\right).
\]
In particular, the defaults of Section~\ref{sec:simulation-design} satisfy
this condition for every $0<\alpha<1$. At each time for which the
inclusion holds, the reported rectangle contains a continuous CDF on
every sample with distinct observations.
\end{prop}

\begin{proof}
The Gaussian statistics defining $Q^\dagger_{m,k}$, $q^B_{m,k}$ and
$Q^T_{m,k}/\sqrt{r_{m,k}(1-r_{m,k})}$ each dominate the absolute value of a
standard normal coordinate. Since $\delta^I_{m,k},\delta^T_{m,k}\le
\alpha/\zeta(s)$ and $d_{m,k}\le\alpha/8$, all three quantiles are at least
$q_*>0$. For $n\in E_{m,k}$ the Wilson allowance on the interior, the
constant allowance on the tails and the regularized allowance everywhere
are therefore at least $q_*\sqrt{a_{m,k}(1-a_{m,k})/n}$ on their respective
domains. Now $N_{m,k} a_{m,k}=\min\{N_{m,k} r_{m,k},\ell(N_{m,k})^4\}$ is nondecreasing
and tends to infinity, and $1-a_{m,k}\ge1-r_{m,0}$. Consequently the
allowances are at least $1/(2n)$ eventually for every fixed $m$, and
at every $n\ge m$ under the displayed condition. Both $A_n(j)$ and
$G_{m,n}(j/n)$ then contain the stated half-grid interval.
At the numerical defaults $m a_{m,0}=5$, $r_{m,0}=0.05$ and
$\zeta(1.4)\ge\int_1^\infty x^{-1.4}\,dx=2.5$, so $q_*>1/2$.
The condition holds from $n=m=100$.

Before $\tau_0$, $T=[0,1]$. For later times we verify its half-grid inclusion directly.
For integers $M\ge1$ and $0\le h<M$,
\[
 M\operatorname{kl}\left(\frac hM,\frac{h+1/2}{M}\right)\le\log2.
\]
Indeed, the first entropy term is nonpositive; writing $v=M-h\ge1$,
the other term is $v\log\{v/(v-1/2)\}\le\log2$.
The latter function decreases on $[1,\infty)$.
Reflection proves the corresponding lower-half-grid inequality.
The fine-epoch thresholds satisfy
\[
 c_{i,h}=\log\{4/(b_R\omega_iw_h)\}>\log8>\log2.
\]
Hence their raw roots obey
\[
 u_{i,h}\ge(h+1/2)/A\quad(h<A),\qquad
 l_{i,h}\le(h-1/2)/B\quad(1\le h\le B),
\]
with $u_{i,h}=1$ for $h\ge A$ and $l_{i,0}=0$.
For $A\le n\le B$, these inequalities imply
$u_{i,j}\ge(j+1/2)/n$ when $j<n$ and
$\bar l_{i,j}\le(j-1/2)/n$ when $j\ge1$.
The prefix maximum preserves the last inequality because
$(h-1/2)/B\le(j-1/2)/n$ for $1\le h\le j$.
The reflected bounds prove the same inequalities for the other two
endpoints entering $T$. At ranks zero and $n$, its inner sides are zero.
Thus $T$ contains the asserted half-grid interval.
By \eqref{eq:interval-containment}, so does $[L^P(j),U^P(j)]$.

For distinct order statistics $X_{(1)}<\cdots<X_{(n)}$, put
$t_i=(i-1/2)/n$. Join $(X_{(i)},t_i)$ linearly between successive
observations; on the left use $t_1\exp(x-X_{(1)})$, and on the right
use $1-(1-t_n)\exp\{-(x-X_{(n)})\}$.
This is a continuous nondecreasing function with limits zero and one.
On every rank-$j$ gap it lies in the stated half-grid interval, and the
same is true at each observation by the endpoint values. It is therefore
a continuous CDF inside the displayed rectangle. Distinctness holds
simultaneously for every finite prefix almost surely under continuous
sampling.
\end{proof}

\begin{lemma}[Worst-rank directional necessity]
\label{lem:rg-worst-necessity}
For a deterministic centered rank rule satisfying \textup{(E)}
or \textup{(R)}, and every fixed $\nu\in(0,1)$, put
$\mathcal K_n^\nu=\{j:j/n\in[n^{-\nu}/2,1-n^{-\nu}/2]\}$. Then
\[
\limsup_n\max_{j\in\mathcal K_n^\nu}
\frac{h_{\pm,n}(j)}
{\sqrt{(j/n)(1-j/n)\ell(n)/n}}\ge2
\]
separately for the two sides.
\end{lemma}

\begin{proof}
Use the following classical input from
\citet[Theorem 3.1 and the one-sided statement on p.~158]{Csaki1977}.
For $b_n=n^{-\nu}$, separately for each sign,
\[
\limsup_n
\sqrt{\frac n{\ell(n)}}\,
\sup_{p\in[b_n,1-b_n]}
\frac{\pm(G_n(p)-p)}{\sqrt{p(1-p)}}=2
\quad\text{almost surely}.
\]
The hypotheses hold because
$nb_n/\ell(n)\to\infty$ and
$\log\log(1/b_n)/\ell(n)\to1$.
Open and closed spatial intervals yield the same supremum limit:
one-sided limits approximate any endpoint value,
and the normalized empirical jumps are bounded by
\[
\{nb_n(1-b_n)\ell(n)\}^{-1/2}\longrightarrow0.
\]

The two-sided upper LIL bound implies
\[
\sup_{p\in[b_n,1-b_n]}
\left|\frac{G_n(p)}p-1\right|
+
\sup_{p\in[b_n,1-b_n]}
\left|\frac{1-G_n(p)}{1-p}-1\right|
=
O\left(\sqrt{\frac{\ell(n)}{nb_n}}\right)\to0
\]
almost surely.
Thus the observed ranks $B_n(p)$ lie in $\mathcal K_n^\nu$ eventually,
uniformly in this true-probability domain, and
\[
\frac{G_n(p)(1-G_n(p))}{p(1-p)}\to1
\]
uniformly there.

If the displayed worst-rank limsup for the upper halfwidth were below
two, choose a constant strictly between it and two.
The one-sided LIL for $p-G_n(p)$ would then produce upper failures
infinitely often almost surely.
The LIL for $G_n(p)-p$ treats the lower halfwidth.
Under \textup{(R)}, dividing the reported halfwidth bound by
$1-\epsilon_n$ preserves the strict constant gap.
The reference would also fail infinitely often almost surely.
Both possibilities contradict the assumed positive coverage.
\end{proof}

\paragraph{Attainability of the worst-rank constant two.}
For comparison, fix $m$ and positive budgets $b_G,b_R$ with
$b_G+b_R\le\alpha$. Keep the exact rank band $T^{b_R}$ and the harmonic
schedule $\omega_k$ and use one Gaussian score throughout the domain. Specifically, write
$\bar a_{m,k}=\min\{0.05,\ell(N_{m,k})^4/N_{m,k}\}$ and set
\[
\bar q_{m,k}=\max\left\{
q(Z_{m,k}([\bar a_{m,k},1-\bar a_{m,k}]);b_G\omega_k/4),
q(\widehat Z^T_{m,k}(\bar a_{m,k});b_G\omega_k/4)\right\},
\]
\[
\bar C_{m,n}(j)=T^{b_R}_n(j)\cap
\operatorname{hull}\{p\in[0,1]:|p-j/n|\le
\bar q_{m,k}v_{\bar a_{m,k}}(p)/\sqrt n\}.
\]
This alternative uses a single Gaussian calibration throughout the domain.
For each fixed $m$, its actual side widths $\bar h_{\pm,m,n}$ satisfy
\[
\limsup_n\max_{j\in\mathcal K_n^\nu}
\frac{\bar h_{\pm,m,n}(j)}
{\sqrt{(j/n)(1-j/n)\ell(n)/n}}=2,
\qquad 0<\nu<1,
\]
separately for the two sides, and it has a same-center reference at
level $1-b_G-b_R$.

To verify the reference, retain the two Gaussian events for each of
$K^-$ and $K^+$ at error $b_G\omega_k/4$ and intersect with the exact
rank event. Their total error is at most $b_G+b_R$. Inflate $\bar q_{m,k}$
at time $n$ by $D_{n,\bar a_{m,k}}$ from Lemma~\ref{lem:rg-coupling}.
The resulting Gaussian interval covers the true probability on these
events. Since $n\bar a_{m,k}\asymp\ell(n)^4$, the relative inflation tends
to zero almost surely. The score has Lipschitz constant
$O(\ell(n)^{-3/2})$; hence \eqref{eq:pb-29} and intersection with the
unchanged rank band give uniform sidewise equivalence, including zero
sides. Finitely many early times may use the reference $[0,1]$.

The cell argument in Lemma~\ref{lem:q}, now on
$[\bar a_{m,k},1-\bar a_{m,k}]$, gives $\bar q_{m,k}/\sqrt{\ell(n)}\to2$:
the number of spatial cells is of order $k$, and
$\log(1/\omega_k)=\log k+O(\log\log k)$. The normalized-tail quantile
has upper constant $\sqrt2$ and does not change this limit. On
$\mathcal K_n^\nu$, $\bar a_{m,k}=o((j/n)(1-j/n))$ uniformly, so
\eqref{eq:pb-28} gives the upper constant two for both actual side widths.
The reference just proved satisfies criterion \textup{(R)}; thus
Lemma~\ref{lem:rg-worst-necessity} supplies the matching limsup lower
bound.

The same-center references are constructed on a coupling extension
for each sampling distribution.
The Gaussian relative-shift inequalities are used at $q\ge q_0>0$ and
$0\le e\le q_0/2$ for the normalized tails; the standardized version uses
$q,e\ge0$. The stated growth and coupling bounds ensure these ranges
eventually, uniformly in the burn-in argument.
The critical and moderate directional necessity statements follow from
Theorems~\ref{thm:rg-critical-necessity} and~\ref{thm:rg-moderate-necessity}.

\subsection{Exact coverage and eventual coverage}

\begin{prop}[Exact coverage need not improve to one]
\label{prop:rg-exact-not-eventual}
An exact all-time confidence sequence at level $1-\alpha'$
need not have probability of coverage at all times after $m$
converging to one as $m\to\infty$.
\end{prop}

\begin{proof}
In the uniform model, with filtration
$\mathcal F_n=\sigma(U_1,\ldots,U_n)$, let
$A=\{U_1\le\alpha'\}$, where $0<\alpha'<1$.
For every $n\ge1$ and $p\in[0,1]$, report $[0,1]$ on $A^c$
and the singleton $\{G_n(p)\}$ on $A$.
The rule is adapted and measurable, and every interval contains
its empirical center.

Choose the fixed irrational threshold $p_0=1/\sqrt2$.
For every finite $n$, $G_n(p_0)$ is of the form $k/n$, hence rational,
and cannot equal $p_0$.
On $A$, the reported interval therefore fails at $p_0$ at every finite
time. On $A^c$, it covers every threshold at every time.
Consequently, for every integer $m\ge1$,
\[
\Pr\{\forall n\ge m,\ \forall p:
p\text{ belongs to the reported interval at }(n,p)\}
=1-\alpha'.
\]
The all-time coverage probability is also exactly $1-\alpha'$.
\end{proof}

\section{Proofs for the Gaussian-only regions}\label{supp:original}

For simplicity, we write $k(n)=k$ in the following theoretical derivation.

\subsection{Proof of Theorem \ref{THM:NonAdaptive_exact}}

Note that
    \[
\begin{aligned}
&\mathbb P\left(
\exists n\ge m:
\left\|K(n,\cdot)/n\right\|_\infty
\ge Q_{m,k}(\alpha\pi_{k}) /\sqrt n
\right)                                                    \\
&\le
\sum_{k=0}^{\infty}
\mathbb P\left(
\exists n\in [m\eta^k,m\eta^{k+1}):
\left\|K(n,\cdot)/n\right\|_\infty
\ge  Q_{m,k}(\alpha\pi_{k})/ \sqrt n
\right)                           \\
&=
\sum_{k=0}^{\infty}
\mathbb P\left(
\exists n\in [m\eta^k,m\eta^{k+1}):
\left\|K(n,\cdot)/\sqrt n\right\|_\infty
\ge  Q_{m,k}(\alpha\pi_{k})
\right)                             \\
&\le
\sum_{k=0}^{\infty}
\alpha\pi_k
=\alpha.
\end{aligned}
\]
Define
\[
    \mathcal C_{m,n}^\star
    =
    \left\{
    F\in \ell^\infty(\mathbb R):
    \|F_n-F\|_\infty
    \le
    b_{m,n}^\star
    \right\},
    \qquad n\ge m,
\]
where
\[
    b_{m,n}^\star
    =
    Q_{m,k}(\alpha\pi_{k})/\sqrt{n}
    +
  {R_n}/{n},\quad R_n =  \sup_{u\in[0,1]} \left|  S_n(u)  - K(n,u) \right|.
\]
On the event
\[
    \left\{
    \left\|K(n,\cdot)/n\right\|_\infty
    \le Q_{m,k}(\alpha\pi_{k})/\sqrt{n} ,
    \ \forall n\ge m
    \right\},
\]
we have, for every $n\ge m$,
\[
\begin{aligned}
    \|F_n-F^\star\|_\infty
    &\le
    \left\|
    \frac{K(n,F^\star(\cdot))}{n}
    \right\|_\infty
    +
    \left\|
    F_n(\cdot)-F^\star(\cdot)-\frac{K(n,F^\star(\cdot))}{n}
    \right\|_\infty                                      \\
    &\le
   Q_{m,k}(\alpha\pi_{k})/\sqrt{n}
    +
    {R_n}/{n}
    =
    b_{m,n}^\star.
\end{aligned}
\]
Hence,
\[
    \mathbb P\left(
    F^\star\in\mathcal C_{m,n}^\star,\ \forall n\ge m
    \right)
    \ge
    1-\alpha.
\]
 Since
$R_n=\O_{\mathrm{a.s.}}\{\log^2(en)\}$
and
$ {
    Q_{m,k}\left(\alpha\pi_{k}\right)
    }/{\sqrt n}
    \gtrsim n^{-1/2}$,
we obtain
\[
    \frac{b_{m,n}^\star}{{
    Q_{m,k}\left(\alpha\pi_{k}\right)
    }/{\sqrt n}}-1
    =
    \frac{R_n/n}{{
    Q_{m,k}\left(\alpha\pi_{k}\right)
    }/{\sqrt n}}
    =
    \O_{\mathrm{a.s.}}\left(\frac{\log^2(en)}{\sqrt n}\right)
    =
    o_{\mathrm{a.s.}}(1),
\]
which completes the proof of the first assertion.

As for the order of width,
let
\[
    Z_{m,k}
    =
    \sup_{n\in E_{m,k}}\sup_{0\le u\le1}
    \frac{|K(n,u)|}{\sqrt n},
\]
By the self-similarity of the
Kiefer process in its time argument, the continuous-time version satisfies
\[
    \left\{
    \frac{K(m\eta^k t,u)}{\sqrt{m\eta^k}}:
    t\in[1,\eta],\ u\in[0,1]
    \right\}
    \stackrel{d}{=}
    \left\{
    K(t,u):
    t\in[1,\eta],\ u\in[0,1]
    \right\}.
\]
Hence the distribution of
\[
    \sup_{m\eta^k\le t<m\eta^{k+1}}\sup_{0\le u\le1}
    \frac{|K(t,u)|}{\sqrt t}
\]
does not depend on $m$ or $k$. Since the discrete supremum over
$n\in E_{m,k}$ is bounded by the corresponding continuous-time supremum, it
suffices to consider
\[
    Z_\eta
    =
    \sup_{1\le t\le\eta}\sup_{0\le u\le1}
    \frac{|K(t,u)|}{\sqrt t}.
\]
The process
$ {K(t,u)}/{\sqrt t}$,
  $(t,u)\in[1,\eta]\times[0,1]$,
is a centered Gaussian process with
$$\sup_{1\le t\le\eta,\,0\le u\le1}
    \mathrm{Var}\{{K(t,u)}/{\sqrt t}\}
    =
    \sup_{0\le u\le1}u(1-u)
    \le
    \frac14.$$
Since the Kiefer process admits continuous sample paths on compact sets,
$Z_\eta<\infty$ almost surely. Besides, by Dudley's entropy integral,
$\mathbb E Z_\eta <\infty$.
Using the Borell-TIS inequality, we show that for every $r>0$,
\[
    \mathbb P\left(
    Z_\eta-\mathbb E Z_\eta>r
    \right)
    \le
    \exp\left(
    -2{r^2}
    \right).
\]
Consequently,
\[
Q_{m,k}(\delta)\le \mathbb E Z_\eta+
\frac12\sqrt{2\log(1/\delta)}.
\]
For any fixed $\delta_0<1$ this is
$O_{\eta,\delta_0}(\sqrt{\log(1/\delta)})$ uniformly for
$0<\delta\le\delta_0$ and all nonempty epochs.
Now take $\delta=\alpha\pi_k$ and $\pi_k\asymp (k+1)^{-s}$. It then yields
\[
    Q_{m,k}(\alpha\pi_k)
    =
    O\left(\sqrt{\log\log n}\right),
\]
which completes the proof.

\subsection{Proof of Theorem~\ref{THM:nonadaptive_CR}}

\begin{proof}[Proof of Theorem~\ref{THM:nonadaptive_CR}]
Use the global path $K^-$ in Lemma~\ref{lem:rg-coupling}, and write
\[
R_n=\sup_{p\in[0,1]}|S_n(p)-K^-(n,p)|.
\]
There is an event $\mathcal A_m$ with
$\mathbb P(\mathcal A_m^c)=o(1)$ on which
$R_n\le C\log^2(en)$ for every $n\ge m$.
For $n\in E_{m,k}$, the normalized residual is therefore at most
\[
e^0_{m,k}
=
C_\eta\frac{\log^2(eN_{m,k})}{\sqrt{N_{m,k}}}.
\]
Moreover,
\[
\sum_{k=0}^{\infty}e^0_{m,k}
=
O\!\left(\frac{\log^2(em)}{\sqrt m}\right)=o(1).
\]

The normal-coordinate bound gives a common positive lower bound for
$Q_{m,k}(\alpha\pi_k)$ on nonempty epochs, since $\alpha\pi_k\le\alpha<1$.
For $m$ sufficiently large all epochs are nonempty, and the positive-level additive
inequality in Lemma~\ref{LEM:GaussianTools} consequently gives
\[
\begin{split}
&\mathbb P\left\{
\exists n\ge m:
\sup_p|S_n(p)|/\sqrt n>Q_{m,k(n)}(\alpha\pi_{k(n)})
\right\}\\
&\quad\le
\mathbb P(\mathcal A_m^c)
+\sum_{k=0}^{\infty}
\mathbb P\{Z^0_{m,k}>Q_{m,k}(\alpha\pi_k)-e^0_{m,k}\}\\
&\quad\le o(1)+\sum_{k=0}^{\infty}\alpha\pi_k+C\sum_{k=0}^{\infty}e^0_{m,k}
\le\alpha+o(1).
\end{split}
\]
Lemma~\ref{lem:rg-PIT} transfers this simultaneous statement to
all real thresholds for the continuous CDF.
\end{proof}

\subsection{Proof of Theorem \ref{THM:NonAdaptive}}

For a standard Brownian bridge $B(\cdot)$,
\begin{equation*}
    \Pbb\left(\sup_{0\le u\le1}|B(u)|>x\right)=2\sum_{j=1}^{\infty}(-1)^{j-1}e^{-2j^2x^2},\qquad x>0.
\end{equation*}
The fixed-time Kolmogorov critical value is
\begin{equation*}
    Q_{\mathrm K}(\delta)=\inf\left\{x:\Pbb\left(\sup_{0\le u\le1}|B(u)|>x\right)\le\delta\right\}.
\end{equation*}
For a nonempty epoch $E_{m,k}$, let $b=\max E_{m,k}$ and
$q=Q_{\mathrm K}(\delta/2)$, where $0<\delta<1$.
Since $b<\eta n$ for $n\in E_{m,k}$, L\'evy's inequality for the
independent symmetric increments of $K$ in $C[0,1]$ gives
\[
\begin{aligned}
 \Pbb\left\{\max_{n\in E_{m,k}}
 \frac{\|K(n,\cdot)\|_\infty}{\sqrt n}>\sqrt\eta\,q\right\}
 &\le \Pbb\left\{\max_{1\le n\le b}\|K(n,\cdot)\|_\infty>\sqrt b\,q\right\}\\
 &\le 2\Pbb\{\|B\|_\infty>q\}\le\delta.
\end{aligned}
\]
Thus $Q_{m,k}(\delta)\le\sqrt\eta\,Q_{\mathrm K}(\delta/2)$.
Taking $\delta=\alpha\pi_k$ gives
$\mathcal C_{m,n}^{\mathrm{NA}}\subseteq\mathcal C_{m,n}^{\ast}$
for every $n\ge m$, so Theorem~\ref{THM:nonadaptive_CR} gives
asymptotic time-uniform coverage.

As in the proof of Theorem~\ref{THM:NonAdaptive_exact}, adding $R_n/n$
to the half-width gives a reference region with simultaneous coverage
at least $1-\alpha$. Since $Q_{\mathrm K}(\alpha\pi_{k(n)}/2)\ge
Q_{\mathrm K}(\alpha/2)>0$,
\[
\frac{R_n/n}{Q_{\mathrm K}(\alpha\pi_{k(n)}/2)\sqrt{\eta/n}}
=O_{a.s.}\{\log^2(en)/\sqrt n\}=o_{a.s.}(1),
\]
as required by Definition~\ref{DEF:AsympCS}.

By the Kolmogorov tail formula,
\[
    \mathbb P\left(\sup_{0\le u\le1}|B(u)|>x\right)
    =
    2e^{-2x^2}\{1+o(1)\},
    \qquad x\to\infty.
\]
Hence
\[
    Q_{\mathrm K}(\delta)
    =
    \sqrt{\frac12\log\frac{2}{\delta}}\{1+o(1)\}
    =
    \O\left(\sqrt{\log(1/\delta)}\right),
    \quad \delta\downarrow0.
\]
Take $\delta=\alpha\pi_k/2$ and $\pi_k\asymp(k+1)^{-s}$ to complete the proof.

\subsection{Proof of Theorem \ref{THM:adaptive}}

\begin{proof}
Let
\[
\mathcal G_m^I=\bigcap_{k:E_{m,k}\ne\varnothing}\{Z^I_{m,k}\le Q^\dagger_{m,k}(\alpha\pi_k)\}.
\]
By the definition of the quantiles, their continuity from
Lemma~\ref{LEM:GaussianTools}, and $\sum_{k=0}^{\infty}\pi_k=1$,
$\Pbb(\mathcal G_m^I)\ge1-\alpha$.  For $n\in E_{m,k}$ define the oracle
critical value
\[
q^*_{m,n}=Q^\dagger_{m,k}(\alpha\pi_k)+
\frac{R_n}{\sqrt{nr_{m,k}(1-r_{m,k})}}.
\]
On $\mathcal G_m^I$, for every $x\in\mathcal X^\star_{m,k}$ and
$p=F^\star(x)\in I_{m,k}$,
\[
|F_n(x)-p|\le Q^\dagger_{m,k}(\alpha\pi_k)\sqrt{p(1-p)/n}+R_n/n
\le q^*_{m,n}\sqrt{p(1-p)/n}.
\]
Lemma~\ref{LEM:Wilson} shows that the Wilson intervals obtained with
$q^*_{m,n}$ form a nonasymptotic oracle-reference SCR on the stated moving
domain.

It remains to compare the two actual half-widths.  By
\eqref{eq:KMT-as-envelope}, the lower-cutoff condition, and $1-r_{m,k}\ge1/2$,
\[
\frac{q^*_{m,n}}{Q^\dagger_{m,k}(\alpha\pi_k)}-1
=O_{a.s.}\left\{
\frac{\log^{2-\gamma/2}(en)}{Q^\dagger_{m,k}(\alpha\pi_k)}
\right\}=o_{a.s.}(1).
\]
For $\gamma>4$ this is immediate.  At $\gamma=4$, the normal-coordinate
lower bound $Q^\dagger_{m,k}(\alpha\pi_k)\ge z_{\alpha\pi_k}\to\infty$ as $k\to\infty$ proves the
last equality.  Applying \eqref{eq:Wilson-stability} to the lower and upper
half-widths gives a multiplicative sandwich, uniform in $x$, between one and
$(q^*_{m,n}/Q^\dagger_{m,k}(\alpha\pi_k))^2$.  This is exactly Definition~\ref{DEF:AsympCS},
including matched zero half-widths.

Finally, \eqref{eq:qIorders}, $\pi_k\asymp(k+1)^{-s}$, and
$N_{m,k}\asymp m\eta^k$ imply
$Q^\dagger_{m,k}(\alpha\pi_k)=O(\sqrt{\log\log n})$ for fixed $m$.  Substitution in
\eqref{eq:Wilson-width} gives
\[
U_{m,n}(x)-L_{m,n}(x)=O\left\{
\sqrt{\frac{F_n(x)\{1-F_n(x)\}\log\log n}{n}}
+\frac{\log\log n}{n}\right\}
\]
uniformly in $x$, and hence the asserted global-width order.
\end{proof}

  \subsection{Proof of Theorem \ref{THM:adaptive_CR}}

\begin{proof}[Proof of Theorem~\ref{THM:adaptive_CR}]
Use the global coupling and events $\mathcal A_m$ from the proof of
Theorem~\ref{THM:nonadaptive_CR}. On $\mathcal A_m$, the standardized residual in
epoch $k$ is at most
\[
e_{m,k}
=
C_\eta\{\log(eN_{m,k})\}^{2-\gamma/2},
\]
because $N_{m,k}r_{m,k}\ge
c_r\{\log(eN_{m,k})\}^{\gamma}$ and
$1-r_{m,k}\ge1-r_0$.

Lemma~\ref{lem:rg-calibration} gives
$Q^\dagger_{m,k}(\alpha\pi_k)+1\le C\sqrt{\ell(N_{m,k})}$.
Since $\gamma>4$,
\[
\sup_k e_{m,k}(Q^\dagger_{m,k}(\alpha\pi_k)+1)
\le
C\sup_{N\ge m}
\{\log(eN)\}^{2-\gamma/2}\sqrt{\ell(N)}
\longrightarrow0.
\]
The coordinates of the standardized interior Gaussian field have
variance one. Lemma~\ref{lem:rg-unit-shift} therefore yields,
uniformly over nonempty epochs,
\[
\mathbb P\{Z^I_{m,k}>Q^\dagger_{m,k}(\alpha\pi_k)-e_{m,k}\}
\le
\alpha\pi_k\exp\{e_{m,k}(Q^\dagger_{m,k}(\alpha\pi_k)+1)\}
=
\alpha\pi_k\{1+o(1)\}.
\]
A union bound, together with
$\mathbb P(\mathcal A_m^c)=o(1)$, bounds the total score-failure
probability by $\alpha+o(1)$.
On the complementary event, Wilson inversion accepts every true
$p\in[r_{m,k},1-r_{m,k}]$ at every time in epoch $k$.
The simultaneous probability-integral transfer completes the proof.
\end{proof}

\subsection{Proof of Theorem \ref{THM:no}}

\begin{proof}
For all sufficiently large $n$, put $a_n=1/(n\log n\log\log n)$.
The events $\{U_n\le a_n\}$ are independent and $\sum_n a_n=\infty$,
so they occur infinitely often almost surely by the Borel--Cantelli lemma.
On each such event $G_n(a_n)\ge1/n$, whence
\[
 \frac{\sqrt n\{G_n(a_n)-a_n\}}{\sqrt{a_n(1-a_n)\log n}}
 \ge \frac{1-na_n}{\sqrt{na_n(1-a_n)\log n}}
 \sim\sqrt{\log\log n}.
\]
This proves \eqref{eq:record-limsup}. For continuous $F^\star$, choose
$x_n$ with $F^\star(x_n)=a_n$. By Lemma~\ref{lem:rg-PIT},
$F_n(x_n)=G_n(a_n)$ almost surely for all such $n$, giving the asserted
coverage failures.
\end{proof}

\subsection{A finite-prefix reference for an eventually valid row}

\begin{lemma}[Exactification of a distribution-free eventually valid row]
\label{hy:exactify}
Fix an integer $m$. For every $n\ge m$, let
\[
 A_{m,n}(y)=[l_{m,n}(y),u_{m,n}(y)],\qquad y\in[0,1],
\]
where the endpoints are common deterministic Borel maps satisfying
\[
 0\le l_{m,n}(y)\le y\le u_{m,n}(y)\le1.
\]
For one infinite iid uniform sequence with empirical CDF $G_n$,
assume
\[
 \Pr_{\rm Unif}\left\{\exists N<\infty:
 p\in A_{m,n}(G_n(p))
 \text{ for every }n\ge N,\ p\in[0,1]\right\}=1.
\]
For every $0<\delta<1$, there is a deterministic constant
$M=M(m,\delta)\ge m$, common to all continuous sampling CDFs, such that
\[
 A^\star_{m,n}(y)=
 \begin{cases}
 [0,1],&m\le n<M,\\
 A_{m,n}(y),&n\ge M,
 \end{cases}
\]
defines an observable exact $(1-\delta)$ all-time, all-space band.
It is a same-center reference with actual-side comparison errors
$\epsilon_n=1$ for $n<M$ and $\epsilon_n=0$ for $n\ge M$.
The cutoff $M$ is nonexplicit.
\end{lemma}

\begin{proof}
On the probability-one event of distinct uniform observations, set
$U_{(0):n}=0$ and $U_{(n+1):n}=1$.
Coverage at a fixed time $n$ is equivalent to the finite collection
\[
 l_{m,n}(j/n)\le U_{(j):n},\qquad
 u_{m,n}(j/n)\ge U_{(j+1):n},
 \qquad 0\le j\le n.
\]
Indeed, the empirical rank is $j$ on the gap between these consecutive
order statistics. Closedness of the interval handles the limiting
right endpoint of that gap. Thus fixed-time all-space coverage,
and every countable-time intersection or union of such events,
is measurable.

Let $E_M$ be the event that coverage fails at some time $n\ge M$.
Then $E_M$ decreases with $M$, and the eventual-validity assumption gives
\[
 \Pr_{\rm Unif}\left(\bigcap_{M\ge m}E_M\right)=0.
\]
Continuity of probability from above implies
$\Pr_{\rm Unif}(E_M)\to0$.
Choose the least integer $M\ge m$ satisfying
$\Pr_{\rm Unif}(E_M)\le\delta$.
This deterministic constant is selected from the uniform path law.
The proposed reference covers at every time with probability at least
$1-\delta$ in the uniform experiment.

For a continuous CDF $F$, put
\[
 Q_F(u)=\inf\{x:F(x)\ge u\},\qquad 0<u<1,
\]
and construct $X_i=Q_F(U_i)$.
The set defining $Q_F(u)$ is nonempty, closed and bounded below.
Monotonicity therefore gives
\[
 Q_F(u)\le x\quad\Longleftrightarrow\quad u\le F(x),
\]
simultaneously for every $u\in(0,1)$ and $x\in\mathbb R$.
Consequently
\[
 F_n(x)=G_n(F(x))
\]
simultaneously for every $n,x$.
Every continuous CDF attains every value in $(0,1)$, including CDFs
with flat portions. At probabilities zero and one, coverage follows
from the corresponding empirical centers and center containment.
Thus the all-time, all-space coverage probability is the same
uniform-experiment probability for every continuous $F$.
At time $n$, the reference uses only $F_n(x)$ and fixed constants.

Before $M$, its two actual sides at $x$ are $F_n(x)$ and $1-F_n(x)$, while the
reported sides lie between zero and these boundary distances.
Hence the multiplicative sandwich in
Definition~\ref{DEF:AsympCS} holds with $\epsilon_n=1$.
After $M$, both sides agree exactly, so $\epsilon_n=0$ works.
The argument includes matched zero sides.
\end{proof}

\section{Minimax widths of honest CDF bands}
\label{mm:supp}

\subsection{Common experiment, losses, and conventions}
Throughout, $0<\alpha<1$. Let $\mathcal F_c$ be the class of all
continuous CDFs on $\Rbb$, including CDFs with flat portions.
Under $\Pbb_{F^\star}$ the observations are iid with CDF
$F^\star\in\mathcal F_c$. The seed $\mathsf R$ has the same law
for every $F^\star$ and is independent of all observations.
Put $\mathcal A_0=\sigma(\mathsf R)$ and
$\mathcal A_n=\sigma(\mathsf R,X_1,\ldots,X_n)$.
A band is one collection of common measurable maps reporting
\[
 I_n(x)=[L_n(x),U_n(x)]\subseteq[0,1],\qquad L_n(x)\le U_n(x).
\]
For each $x$, both endpoints are $\mathcal A_n$-measurable.
All simultaneous events, parameterized families and suprema below
are assumed measurable. Write $B\in\mathcal H_\alpha$ when
\begin{equation*}
 \inf_{F^\star\in\mathcal F_c}\Pbb_{F^\star}
 \{F^\star(x)\in I_n(x)\text{ for every }n\ge1,
                           \ x\in\Rbb\}\ge1-\alpha.
\end{equation*}
The class permits arbitrary centers and random widths.
Here $L_n,U_n$ denote interval endpoints. Every loss uses these
displayed intervals before projection onto the class of CDFs. Set
\[
 \ell(n)=\log(e+\log n),\qquad
 D_n(x)=U_n(x)-L_n(x),
\]
\[
 V_n(x)=\sqrt{F_n(x)(1-F_n(x))\ell(n)/n}.
\]
For $0<\nu<1$, define
\[
 \mathcal X_n^\nu=
 \{x:n^{-\nu}/2\le F_n(x)\le1-n^{-\nu}/2\},\qquad
 \mathcal R_n^\nu(B)=
 \sup_{x\in\mathcal X_n^\nu}\frac{D_n(x)}{2V_n(x)},
\]
\[
 \mathcal M_n^\nu(B)=\sup_{x\in\mathcal X_n^\nu}
 \frac{\min\{F_n(x)-L_n(x),\ U_n(x)-F_n(x)\}}{V_n(x)}.
\]
Empty suprema equal zero. The statistic $\mathcal M_n^\nu$ can be
negative; $\mathcal R_n^\nu$ is nonnegative. The procedure is always
fixed before $\limsup_n\sup_{F^\star}$. All deadlines used below
are deterministic integers.

\subsection{A binary-erasure joint-containment budget}

\begin{lemma}[Binary erasure and joint containment]
\label{mm:erasure}
Fix $B\in\mathcal H_\alpha$.
Let $\Theta=(\Theta_j)_{j\ge j_0}$ have independent fair bits,
with product law $\pi$ on
$\mathcal T=\{0,1\}^{\{j:j\ge j_0\}}$.
Let $F_\theta\in\mathcal F_c$ be a jointly measurable family.
For each $j$, let $F_\theta^{(j)}\in\mathcal F_c$
be jointly measurable and independent of the coordinate $\theta_j$.

Under one fixed joint law $P$, draw $\Theta\sim\pi$ and then,
conditionally on $\Theta$, draw iid data from $F_\Theta$.
Under $Q_j$, retain the same prior and draw iid data from
$F_\Theta^{(j)}$.
Under both laws $\mathsf R$ is independent of the other variables
and has its prescribed law.
Use the proof-only filtration
\[
 \mathcal G_0=\sigma(\Theta,\mathsf R),\qquad
 \mathcal G_n=\sigma(\Theta,\mathsf R,X_1,\ldots,X_n),\quad n\ge1.
\]
Let $x_j$ be deterministic,
$\mathcal X_0=\{x_j:j\ge j_0\}$, and let
\[
 0=N_{j_0-1}<N_{j_0}<N_{j_0+1}<\cdots
\]
be deterministic integers tending to infinity.
For $b\in\{0,1\}$, define
\[
 v_{j,b}(\theta_{-j})=F_{(\theta_{-j},b)}(x_j),
\]
\[
 J_j=
 \{v_{j,0}(\Theta_{-j}),v_{j,1}(\Theta_{-j})
                                      \in I_{N_j}(x_j)\}.
\]
Here $(\theta_{-j},b)$ denotes the sequence with its
$j$th coordinate replaced by $b$.

Suppose
\[
 Q_j|_{\mathcal G_{N_j}}\ll P|_{\mathcal G_{N_j}},
 \qquad
 Z_j=\log\frac{d(Q_j|_{\mathcal G_{N_j}})}
                 {d(P|_{\mathcal G_{N_j}})}.
\]
Put
\[
 \tau=\inf\{n\ge1:\exists x\in\mathcal X_0,\,
                         F_\Theta(x)\notin I_n(x)\},
\]
\[
 C_j=\{F_\Theta^{(j)}(x)\in I_n(x):
                         n\ge1,\ x\in\mathcal X_0\},
 \qquad
 e_j=Q_j(C_j\cap\{\tau\le N_{j-1}\}).
\]
For arbitrary real $b_j$, set
\[
 r_j=Q_j(Z_j>b_j),\qquad \beta_j=Q_j(J_j).
\]
Then
\begin{equation}
 \sum_{j=j_0}^{\infty}e^{-b_j}
 \left[\frac{1-\alpha-\beta_j}{2}-e_j-r_j\right]_+
 \le\alpha.
 \label{mm:budget}
\end{equation}
If, in addition,
\[
 \operatorname{TV}\left(
 Q_j|_{\mathcal G_{N_{j-1}}},
 P|_{\mathcal G_{N_{j-1}}}\right)\to0,
\]
and
\[
 F_\theta^{(j)}(x)\to F_\theta(x)
 \qquad(\theta\in\mathcal T,\ x\in\mathcal X_0),
\]
then $e_j\to0$. Consequently,
\[
 r_j\to0,\qquad \sum_{j=j_0}^{\infty} e^{-b_j}=\infty
 \quad\Longrightarrow\quad
 \limsup_jQ_j(J_j)\ge1-\alpha.
\]
On $J_j$, the diameter is at least
$|v_{j,1}(\Theta_{-j})-v_{j,0}(\Theta_{-j})|$.
\end{lemma}

\begin{proof}
All countable-coordinate events in the statement are measurable.
The time $\tau$ is a stopping time for $\mathcal G_n$.
Conditional honesty and integration over $\pi$ give
\[
 P(\tau<\infty)\le\alpha,\qquad Q_j(C_j)\ge1-\alpha.
\]
These inequalities follow by applying honesty to each conditional iid
experiment and integrating over the prior.

Under $Q_j$, $\Theta_j$ is fair and independent of
\[
 \mathcal K_j=\sigma(\Theta_{-j},\mathsf R,X_i:i\ge1).
\]
Both $C_j$ and $J_j$ are $\mathcal K_j$-measurable.
On $J_j^c$, at least one of the two values $v_{j,0},v_{j,1}$
is excluded at $(N_j,x_j)$.
Averaging the two equally likely values of $\Theta_j$,
conditional on $\mathcal K_j$, therefore gives
\[
 Q_j(C_j\cap J_j^c\cap\{\tau\le N_j\})
 \ge\frac12Q_j(C_j\cap J_j^c)
 \ge\frac12(1-\alpha-\beta_j).
\]
The events
\[
 A_j=\{N_{j-1}<\tau\le N_j\}
\]
are pairwise disjoint, and
\[
 Q_j(A_j)\ge\frac12(1-\alpha-\beta_j)-e_j.
\]
Apply one-sided change of measure to $A_j\in\mathcal G_{N_j}$:
\[
 P(A_j)\ge\Ebb_{Q_j}[e^{-Z_j}\one_{A_j}]
 \ge e^{-b_j}\{Q_j(A_j)-r_j\}.
\]
Together with $P(A_j)\ge0$ and
\[
 \sum_{j=j_0}^{\infty}P(A_j)\le P(\tau<\infty)\le\alpha,
\]
this proves \eqref{mm:budget}.

To control $e_j$, fix an integer $T$ and take $N_{j-1}\ge T$.
Define
\[
 C_{j,T}=\{F_\Theta^{(j)}(x)\in I_n(x):
                         1\le n\le T,\ x\in\mathcal X_0\}.
\]
This is a finite-time-prefix event, even though $\mathcal X_0$
can be infinite.
If the early-prefix total variation is $v_j$, the inclusion
\[
 C_j\cap\{\tau\le N_{j-1}\}
 \subseteq
 \{T<\tau\le N_{j-1}\}
 \cup(\{\tau\le T\}\cap C_{j,T})
\]
and a single comparison of this union yield
\[
 e_j\le P(T<\tau<\infty)+P(\tau\le T,C_{j,T})+v_j.
\]
On a fixed augmented sample path with $\tau\le T$, some fixed
$n\le T$ and $x\in\mathcal X_0$ satisfy
$F_\Theta(x)\notin I_n(x)$.
Closedness and nonemptiness imply
\[
 \operatorname{dist}(F_\Theta(x),I_n(x))>0.
\]
The assumed convergence at this fixed witness implies
$F_\Theta^{(j)}(x)\notin I_n(x)$ eventually. Thus
\[
 \one_{\{\tau\le T\}\cap C_{j,T}}\to0
\]
pointwise.
Dominated convergence under the one fixed law $P$, followed by
$v_j\to0$ and then $T\to\infty$, proves $e_j\to0$.

If $\limsup_j\beta_j<1-\alpha$, the bracket in \eqref{mm:budget}
is eventually bounded below by a positive constant.
This contradicts $\sum_{j=j_0}^{\infty} e^{-b_j}=\infty$.
The last diameter assertion follows from containment of the two
values in one interval.
\end{proof}

\subsection{A full-data continuous family and its scales}

\begin{lemma}[Rare cells and a reservoir]
\label{mm:cells}
Let
\[
 E_0=(1,2],\qquad
 E_j=(2^{-j-1},2^{-j}],\quad j\ge j_0,\qquad x_j=2^{-j}.
\]
Let $w_j(\theta_j)\ge0$ and deterministic $q_j\ge0$ satisfy
\[
 \sum_{j=j_0}^{\infty}\max\{w_j(0),w_j(1),q_j\}\le\frac12.
\]
Set
\[
 w_0(\theta)=1-\sum_{j=j_0}^{\infty}w_j(\theta_j)
\]
and define the density
\[
 f_\theta(x)
 =w_0(\theta)\one_{E_0}(x)
 +\sum_{j=j_0}^{\infty}\frac{w_j(\theta_j)}{|E_j|}\one_{E_j}(x).
\]
Define $f_\theta^{(j)}$ by replacing $w_j$ by $q_j$
and the reservoir weight by
\[
 q_0=w_0+w_j-q_j;
\]
all other cell weights remain unchanged.

Both CDFs are continuous, $w_0,q_0\ge1/2$, and
$f_\theta^{(j)}$ does not depend on $\theta_j$. Moreover,
\[
 F_\theta(x_j)=w_j(\theta_j)+\sum_{l=j+1}^{\infty}w_l(\theta_l),
 \qquad
 F_\theta^{(j)}(x_j)=q_j+\sum_{l=j+1}^{\infty}w_l(\theta_l),
\]
\[
 \|F_\theta^{(j)}-F_\theta\|_\infty
 \le|q_j-w_j(\theta_j)|.
\]
Assume $q_j>0$ only when both possible $w_j$ are positive.
For the joint laws of Lemma~\ref{mm:erasure}, the full-prefix
log likelihood under $Q_j$ is
\begin{equation}
 Z_{j,n}=T_j\log(q_j/w_j)+T_0\log(q_0/w_0),
 \label{mm:full-likelihood}
\end{equation}
where $T_j,T_0$ count observations in $E_j,E_0$.
A zero-mass term is set to zero when its count is zero, which
holds $Q_j$-almost surely.
In the moment formulas, $q\log^a(q/w)$ is defined as zero when
$q=0$, for $a=1,2$, including when $w=0$.

Conditionally on $\Theta=\theta$,
\begin{align*}
 \Ebb_{Q_j}[Z_{j,n}\mid\Theta=\theta]&=n m_j(\theta),\\
 m_j(\theta)&=q_j\log(q_j/w_j)+q_0\log(q_0/w_0),\\
 \Var_{Q_j}(Z_{j,n}\mid\Theta=\theta)
 &\le n\{q_j\log^2(q_j/w_j)+q_0\log^2(q_0/w_0)\}.
\end{align*}
The augmented-prefix relative entropy is
\[
 \operatorname{KL}(Q_j|_{\mathcal G_n}\Vert P|_{\mathcal G_n})
 =n\int m_j(\theta)\,d\pi(\theta).
\]
\end{lemma}

\begin{proof}
The weights sum to one.
Summability makes the density integrable, including at the
accumulation point zero, so its integral is a continuous CDF.
The erased reservoir weight is
\[
 1-\sum_{\substack{l=j_0\\l\ne j}}^{\infty}w_l(\theta_l)-q_j,
\]
which is independent of $\theta_j$.
At $x_j$, exactly cells with indices $l\ge j$ have been accumulated.
The signed difference of the two probability measures moves mass
$|q_j-w_j|$ between $E_j$ and $E_0$, proving the CDF bound.
All infinite sums converge uniformly in $\theta$ and are measurable.

The likelihood ratios on cells $E_j,E_0$ are respectively
$q_j/w_j$ and $q_0/w_0$, and they are one on other cells carrying
positive mass.
The stated support condition gives $Q_j\ll P$ on each augmented
finite prefix.
Multiplication over all observations proves
\eqref{mm:full-likelihood}; the common prior and seed have ratio one.
Conditional independence gives the expectation formula and the
variance bound by the uncentered second moment of one log likelihood.
Integration over the same prior gives the relative entropy identity.
These formulas therefore apply to the full continuous-data experiment.
\end{proof}

\begin{lemma}[Elementary scale and total-variation bounds]
\label{mm:scales}
Put $s_j=j^{-j}$ for $j\ge1$. For $j\ge2$,
\[
 \frac{s_j}{s_{j-1}}\le\frac1j,\qquad
 \sum_{l=j+1}^{\infty}s_l=O(s_j/j).
\]
For fixed $a,\lambda>0$ and
\[
 N_j=\lfloor\lambda(\log j)^a/s_j\rfloor,
\]
after discarding finitely many indices the deadlines are strictly
increasing and
\[
 N_js_j=\lambda(\log j)^a+O(s_j),\qquad
 \ell(N_j)\sim\log j,\qquad
 \frac{N_{j-1}}{N_j}=O(j^{-1}).
\]
For probability laws $Q\ll P$ of finite relative entropy,
\[
 \operatorname{TV}(Q,P)\le\sqrt{\operatorname{KL}(Q\Vert P)}.
\]
\end{lemma}

\begin{proof}
The first ratio is $j^{-1}(1-1/j)^{j-1}\le j^{-1}$.
For every $l\ge j$, $s_{l+1}/s_l\le1/(j+1)$, so a geometric sum
bounds the tail by $s_j/j$.
The floor errors are negligible relative to $(\log j)^a/s_j$, and
\[
 \log N_j=j\log j+a\log\log j+\log\lambda+o(1).
\]
This proves the assertion for $\ell(N_j)$; the ratio bound and
eventual strict increase follow from the first ratio inequality.

For the last claim, take densities $p,q$ with respect to a common
dominating measure and put $A=\int\sqrt{pq}$.
Jensen's inequality under $Q$ gives
\[
 A\ge\exp\{-\operatorname{KL}(Q\Vert P)/2\}.
\]
Consequently,
\[
 \int(\sqrt p-\sqrt q)^2=2(1-A)\le\operatorname{KL}(Q\Vert P).
\]
Cauchy--Schwarz applied to
\[
 |p-q|=|\sqrt p-\sqrt q|(\sqrt p+\sqrt q),
\]
together with $\int(\sqrt p+\sqrt q)^2\le4$, proves the
stated total-variation bound.
\end{proof}

\subsection{The full Poisson span}

For $c^\star>0$, define
\[
 J(c^\star,a)=a-c^\star+c^\star\log(c^\star/a),\qquad
 J(c^\star,a_-(c^\star))=J(c^\star,a_+(c^\star))=1,
\]
where $0<a_-(c^\star)<c^\star<a_+(c^\star)$. Put
\[
 a_-(0)=0,\qquad a_+(0)=1,\qquad
 S(c^\star)=a_+(c^\star)-a_-(c^\star).
\]
For $c^\star\ge0$ and $\epsilon>0$, define
\[
 \mathcal W_n(c^\star,\epsilon)
 =\sup_{\{|nF_n(x)/\ell(n)-c^\star|<\epsilon\}}D_n(x),
 \qquad
 \mathcal W_n^0=\sup_{\{nF_n(x)=0\}}D_n(x),
\]
with an empty supremum equal to zero.

\begin{theorem}[Unrestricted-center full-span necessity]
\label{mm:poisson}
For every fixed $B\in\mathcal H_\alpha$, $c^\star\ge0$, $\epsilon>0$,
and $0<c<S(c^\star)$,
\begin{equation}
 \limsup_{n\to\infty}\sup_{F^\star\in\mathcal F_c}
 \Pbb_{F^\star}\left\{
 \frac{n\mathcal W_n(c^\star,\epsilon)}{\ell(n)}>c
 \right\}\ge1-\alpha.
 \label{mm:poisson-risk}
\end{equation}
At $c^\star=0$ the stronger zero-count statement holds:
for every $0<c<1$,
\begin{equation}
 \limsup_{n\to\infty}\sup_{F^\star\in\mathcal F_c}
 \Pbb_{F^\star}\left\{
 \frac{n\mathcal W_n^0}{\ell(n)}>c
 \right\}\ge1-\alpha.
 \label{mm:zero-risk}
\end{equation}
The band is fixed before either limit or supremum is taken.
\end{theorem}

\begin{proof}
First take $c^\star>0$.
The derivative $\partial_aJ=1-c^\star/a$ shows that $J$ decreases from
infinity to zero on $(0,c^\star)$ and increases from zero to infinity
on $(c^\star,\infty)$. Thus the two roots exist uniquely.

Choose
\[
 a_-(c^\star)<a_0<c^\star<a_1<a_+(c^\star),\qquad a_1-a_0>c,
\]
so that
\[
 h=\max_{b=0,1}J(c^\star,a_b)<1.
\]
Use Lemma~\ref{mm:cells} with
\[
 w_j(\theta_j)=a_{\theta_j}s_j,\qquad q_j=c^\star s_j,\qquad
 N_j=\lfloor\log j/s_j\rfloor.
\]
Take $j_0$ large enough to satisfy the mass bound and strict
deadline increase.
The two targets at $x_j$ have the same remainder
\[
 R_j(\theta_{-j})=\sum_{l=j+1}^{\infty}a_{\theta_l}s_l=O(s_j/j)
\]
uniformly, and are $R_j+a_0s_j$ and $R_j+a_1s_j$.
Their separation is
\[
 \Delta_j=(a_1-a_0)s_j.
\]

Write $r=w_0(\theta)\ge1/2$ and
$\delta=w_j-q_j=(a_{\theta_j}-c^\star)s_j$.
For $|z|\le1/2$, Taylor's formula with a bounded third derivative gives
\[
 (1+z)\log(1+z)=z+z^2/2+O(|z|^3).
\]
Therefore, uniformly in $\theta$,
\[
 (r+\delta)\log(1+\delta/r)=\delta+O(s_j^2),
 \qquad
 m_j(\theta)=s_jJ(c^\star,a_{\theta_j})+O(s_j^2).
\]
The reservoir log ratio is $O(s_j)$. The cell log ratio
$\log(c^\star/a_{\theta_j})$ is uniformly bounded. Thus
\[
 \Ebb_{Q_j}[Z_j\mid\Theta=\theta]
 =J(c^\star,a_{\theta_j})\log j+o(1),
 \qquad
 \Var_{Q_j}(Z_j\mid\Theta=\theta)=O(\log j).
\]
Choose $h<\gamma<1$ and $b_j=\gamma\log j$.
Conditional Chebyshev bounds, integrated over the prior, give
\[
 Q_j(Z_j>b_j)=O(1/\log j)\to0,\qquad
 \sum_{j=j_0}^{\infty} e^{-b_j}=\infty.
\]

The early augmented-prefix relative entropy is
\[
 O(N_{j-1}s_j)=O(\log j/j)\to0.
\]
Lemma~\ref{mm:scales} therefore gives early total-variation convergence.
Also
\[
 \|F_\theta^{(j)}-F_\theta\|_\infty=O(s_j)\to0
\]
uniformly.
All conditions of Lemma~\ref{mm:erasure} hold, so
\[
 \limsup_jQ_j(J_j)\ge1-\alpha.
\]

Under $Q_j$, conditionally on $\Theta$,
\[
 N_j F_{N_j}(x_j)\sim\operatorname{Bin}(N_j,c^\star s_j+R_j),
\]
with mean $c^\star\log j+O(\log j/j)+o(1)$ and variance $O(\log j)$,
uniformly. Hence
\[
 N_j F_{N_j}(x_j)/\ell(N_j)\to c^\star
 \quad\text{in probability}.
\]
On $J_j$ the diameter is at least $\Delta_j$, and
\[
 \frac{N_j\Delta_j}{\ell(N_j)}\to a_1-a_0>c.
\]
Subtracting the vanishing probability of leaving the prescribed
rank window thus gives a lower limit superior of at least
$1-\alpha$ for the observable event in \eqref{mm:poisson-risk}
at time $N_j$ under $Q_j$.

For any event $E$ depending only on the seed and observations,
\[
 Q_j(E)=\int\Pbb_{F_\theta^{(j)}}(E)\,d\pi(\theta)
 \le\sup_{F^\star\in\mathcal F_c}\Pbb_{F^\star}(E).
\]
Apply this to that observable diameter-and-rank event and pass from
the subsequence $N_j$ to the full limit superior.
This proves \eqref{mm:poisson-risk} for $c^\star>0$.

For the endpoint, choose $c<h<1$ and use the same construction with
\[
 w_j(0)=0,\qquad w_j(1)=hs_j,\qquad q_j=0.
\]
The erased law assigns zero mass to $E_j$, so the cell term in
\eqref{mm:full-likelihood} is zero $Q_j$-almost surely.
If $\theta_j=0$, the conditional log likelihood is identically zero.
If $\theta_j=1$, its conditional mean at $N_j$ is
$h\log j+o(1)$ and its conditional variance is $O(N_js_j^2)$,
which is in particular $O(\log j)$.
Taking $h<\gamma<1$ again verifies the likelihood-tail condition.

The early relative entropy is $O(\log j/j)$ and the CDF difference
is at most $hs_j$, so the erasure lemma applies.
The target separation is $hs_j$, while the erased true probability
at $x_j$ is only $R_j=O(s_j/j)$. Consequently,
\[
 Q_j\{N_j F_{N_j}(x_j)>0\}
 \le N_j\sup_\theta R_j
 =O(\log j/j)\to0.
\]
On $J_j$ and the zero-count event the normalized diameter eventually
exceeds $c$.
The same averaging argument proves \eqref{mm:zero-risk}.
Since $\mathcal W_n(0,\epsilon)\ge\mathcal W_n^0$, it also proves
\eqref{mm:poisson-risk} for $c^\star=0$.
\end{proof}

\begin{corollary}[Fixed positive critical windows]
\label{mm:window}
Put
\[
 S_\epsilon(c^\star)=\sup\{S(u):u\ge0,\ |u-c^\star|<\epsilon\}.
\]
For fixed $B,c^\star,\epsilon$, \eqref{mm:poisson-risk} holds for every
$0<c<S_\epsilon(c^\star)$.
Also $S$ is continuous on $[0,\infty)$ and
\[
 S_\epsilon(c^\star)\to S(c^\star)\quad\text{as }\epsilon\downarrow0.
\]
In particular, for $0<c<S(c^\star)$,
\[
 \lim_{\epsilon\downarrow0}\limsup_n\sup_{F^\star}
 \Pbb_{F^\star}
 \{n\mathcal W_n(c^\star,\epsilon)/\ell(n)>c\}\ge1-\alpha.
\]
\end{corollary}

\begin{proof}
Given $c<S_\epsilon(c^\star)$, choose $u$ inside the window with $S(u)>c$
and choose $\delta>0$ so that
$\delta+|u-c^\star|<\epsilon$.
Then
\[
 \mathcal W_n(c^\star,\epsilon)\ge\mathcal W_n(u,\delta),
\]
and Theorem~\ref{mm:poisson} applies.

For positive $c^\star$, root continuity follows because the $a$-derivative
at either root is nonzero.
As $c^\star\downarrow0$, $0<a_-(c^\star)<c^\star$ gives $a_-(c^\star)\to0$.
For $0<c^\star\le1$, the upper root lies in $[1,4]$: one has
\[
 J(c^\star,1)\le1,\qquad J(c^\star,4)\ge J(1,4)>1.
\]
On that compact interval $c^\star\log(c^\star/a)\to0$ uniformly, so its root
equation gives $a_+(c^\star)\to1$.
Continuity proves the window limit.
The displayed probability limit exists by monotonicity in
$\epsilon$, and every positive window has the same lower bound.
\end{proof}

\subsection{The moderate-rank diameter and radius}

For $r>1$ and $\epsilon>0$, put
\[
 \mathcal W_n^{(r)}(\epsilon)
 =\sup_{\{|nF_n(x)/\ell(n)^r-1|<\epsilon\}}D_n(x),
 \qquad
 V_n(x)=\sqrt{F_n(x)(1-F_n(x))\ell(n)/n}.
\]

\begin{theorem}[Moderate-rank diameter and enclosing-radius lower bounds]
\label{mm:moderate}
For every fixed $B\in\mathcal H_\alpha$, $r>1$, $\epsilon>0$,
and $0<c<2\sqrt{2(1+\epsilon)}$,
\[
 \limsup_n\sup_{F^\star\in\mathcal F_c}
 \Pbb_{F^\star}\left\{
 \frac{n\mathcal W_n^{(r)}(\epsilon)}
      {\ell(n)^{(r+1)/2}}>c
 \right\}\ge1-\alpha.
\]
For $0<\epsilon<1$ and $0<c<\sqrt2$, the midpoint radius obeys
\[
 \limsup_n\sup_{F^\star}\Pbb_{F^\star}\left\{
 \sup_{\substack{|nF_n(x)/\ell(n)^r-1|<\epsilon\\V_n(x)>0}}
 \frac{D_n(x)}{2V_n(x)}>c
 \right\}\ge1-\alpha.
\]
The second bound also applies to any radius enclosing $I_n(x)$
about an arbitrary reported center.
\end{theorem}

\begin{proof}
Fix $1<\lambda<1+\epsilon$ and $0<\rho<\sqrt2$.
Put $\mu_j=\lambda(\log j)^r$ and define
\[
 u_j=\rho\sqrt{\log j/\mu_j},\qquad
 N_j=\lfloor \mu_j/s_j\rfloor,
\]
\[
 w_j(\theta_j)=s_j\{1+(2\theta_j-1)u_j\},\qquad q_j=s_j.
\]
Choose $j_0$ so that $u_j\le1/2$, the mass bound holds, and the
deadlines increase.
Write $\sigma=2\theta_j-1$ and $w_0\ge1/2$.

The cell-and-reservoir entropy is, uniformly,
\begin{align*}
 m_j(\theta)
 &=s_j[-\log(1+\sigma u_j)+\sigma u_j]+O(s_j^2u_j^2)\\
 &=\tfrac12s_ju_j^2
   +O(s_j|u_j|^3+s_j^2u_j^2).
\end{align*}
Here the reservoir expansion is applied to $w_0+\sigma s_ju_j$, and
\[
 -\log(1+z)+z=z^2/2+O(|z|^3)\qquad(|z|\le1/2).
\]
The cell log ratio is $O(u_j)$ and the reservoir log ratio is
$O(s_ju_j)$. Since $N_js_ju_j^2=\rho^2\log j+o(1)$ and $u_j\to0$,
we obtain, uniformly in $\theta$,
\[
 \Ebb_{Q_j}[Z_j\mid\Theta=\theta]
 =\tfrac12\rho^2\log j+o(\log j),
 \qquad
 \Var_{Q_j}(Z_j\mid\Theta=\theta)=O(\log j).
\]
Choose $\rho^2/2<\gamma<1$.
Conditional Chebyshev bounds give
\[
 Q_j(Z_j>\gamma\log j)\to0,\qquad \sum_{j=j_0}^{\infty}j^{-\gamma}=\infty.
\]
By Lemma~\ref{mm:scales}, the early augmented-prefix entropy is
$N_{j-1}\Ebb[m_j(\Theta)]=O(\log j/j)$. Also
\[
 \|F_\theta^{(j)}-F_\theta\|_\infty\le s_ju_j\to0.
\]
Lemmas~\ref{mm:scales} and~\ref{mm:erasure} consequently yield
\[
 \limsup_jQ_j(J_j)\ge1-\alpha.
\]

The two target CDF values have separation
$\Delta_j=2s_ju_j$ and a common remainder
\[
 R_j=\sum_{l=j+1}^{\infty}w_l(\Theta_l)=O(s_j/j)
\]
uniformly.
Under the erased law, $N_j F_{N_j}(x_j)$ is conditionally binomial with
mean $\mu_j+O(\mu_j/j)+o(1)$ and variance $O(\mu_j)$.
Chebyshev's inequality gives
\[
 \frac{N_j F_{N_j}(x_j)}{\mu_j}\to1
 \quad\text{in probability},\qquad
 \frac{\mu_j}{\ell(N_j)^r}\to\lambda.
\]
Moreover,
\[
 \frac{N_j\Delta_j}{\ell(N_j)^{(r+1)/2}}\to2\rho\sqrt\lambda,\qquad
 F_{N_j}(x_j)\to0
 \quad\text{in probability}.
\]
It follows that $x_j$ lies in the prescribed rank window with
probability tending to one, and
\[
 \frac{N_jV_{N_j}(x_j)}{\sqrt{\mu_j\ell(N_j)}}\to1,\qquad
 \frac{\Delta_j}{2V_{N_j}(x_j)}\to\rho
 \quad\text{in }Q_j\text{-probability}.
\]

On $J_j$, $D_{N_j}(x_j)\ge\Delta_j$. Hence for $c<2\rho\sqrt\lambda$
in the first assertion and $c<\rho$ in the second, the corresponding
width event has $Q_j$-probability at least $Q_j(J_j)-o(1)$.
Each event depends only on the observations and the procedure's
randomization, so averaging over the erased iid laws bounds its
probability above by the supremum over $\mathcal F_c$.
Taking the limsup and then choosing $\lambda$ and $\rho$ arbitrarily
close to $1+\epsilon$ and $\sqrt2$ from below proves both assertions.

Finally, if a radius $a_n(x)$ about $M_n(x)$ contains the interval,
then
\[
 D_n(x)
 \le|U_n(x)-M_n(x)|+|M_n(x)-L_n(x)|
 \le2a_n(x).
\]
This proves the last assertion.
\end{proof}

\subsection{Polynomial-interior lower bounds}

\begin{theorem}[Mixed-erasure polynomial-interior lower bound]
\label{mm:interior-lower}
For every fixed $B\in\mathcal H_\alpha$, every $0<\nu<1$,
and every $0<c<2$,
\begin{equation}
 \limsup_{n\to\infty}\sup_{F^\star\in\mathcal F_c}
 \Pbb_{F^\star}\{\mathcal M_n^\nu(B)>c\}\ge1-\alpha.
 \label{mm:in-01}
\end{equation}
Consequently,
\begin{equation}
 \limsup_{n\to\infty}\sup_{F^\star\in\mathcal F_c}
 \Pbb_{F^\star}\{\mathcal R_n^\nu(B)>c\}\ge1-\alpha.
 \label{mm:in-02}
\end{equation}
The band is fixed before both the time limit and the distribution
supremum. Any reported radius enclosing $I_n(x)$ about any reported
center obeys the corresponding radius lower bound.
\end{theorem}

\begin{proof}
Fix $B,\nu,c$, and choose $c<\rho<2$.
Choose an integer $b\ge4$ and $0<\varepsilon<1/4$ sufficiently
large and sufficiently small, respectively, that, with
\[
 d=\frac1{b-1},\qquad B_0=1+d+2\varepsilon,\qquad
 c_{\rm mix}=\frac{\rho^2}{2}
 \left(\frac1{1-\varepsilon}+\frac1{b-\varepsilon}\right),
\]
we have
\begin{equation}
 \rho/\sqrt{B_0}>c,\qquad c_{\rm mix}<2.
 \label{mm:in-03}
\end{equation}
Such choices exist because the two limiting quantities are
$\rho$ and $\rho^2/2<2$. Fix $0<\nu_0<\nu$.

\paragraph{1. One fixed family with reused spatial cells.}
For $j\ge2$ and $l\ge1$, set
\[
 N_j=j^j,\quad \ell_j=\ell(N_j),\quad p_l=b^{-2l},
 \quad
 M_j=\left\lfloor\frac{\nu_0\log N_j}{2\log b}\right\rfloor,
\]
\[
 a_{jl}=\rho\sqrt{p_l\ell_j/N_j}\qquad(l\le M_j).
\]
For active indices,
\[
 p_l\ge N_j^{-\nu_0},\qquad
 \frac{a_{jl}}{p_l}\le u_j:=
 \rho\sqrt{\ell_j}\,N_j^{-(1-\nu_0)/2}.
\]
The series $\sum_{j=2}^{\infty}u_j$ converges.
Choose $j_*$ sufficiently large that $M_j\ge1$ for $j\ge j_*$
and $\sum_{j=j_*}^{\infty}u_j\le\varepsilon$.
Let $\Theta_{jl}$, for $j\ge j_*$ and $1\le l\le M_j$,
be independent fair signs, and denote their single fixed product
law by $\pi$.
Define
\[
 t_l(\theta)=\sum_{\substack{j=j_*\\M_j\ge l}}^{\infty}\theta_{jl}a_{jl}.
\]
These series converge absolutely, and
\begin{equation}
 |t_l(\theta)|\le\varepsilon p_l,\qquad
 |t_l(\theta)-\theta_{jl}a_{jl}|\le\varepsilon p_l.
 \label{mm:in-04}
\end{equation}

Put $x_l=3\cdot2^{-l-2}$ and use the disjoint interval pairs
\[
 H_l^-=(2^{-l-1},x_l],\qquad H_l^+=(x_l,2^{-l}],
\]
and the extra interval $H_0=(1,2]$.
Give $H_l^-$ mass $p_l+t_l(\theta)$ and $H_l^+$ mass
$bp_l-t_l(\theta)$, with a uniform density on each interval.
Give $H_0$ mass
\[
 p_0=1-(b+1)\sum_{l=1}^{\infty}p_l=1-\frac1{b-1}>0.
\]
All masses are positive by \eqref{mm:in-04}; their sum is one.
This defines a Lebesgue density $f_\theta$ and a continuous CDF
$F_\theta$. The accumulation of intervals at zero introduces no atom.
Absolute convergence and countable summation show joint measurability
in $(\theta,x)$.
The total mass of each pair is fixed, and therefore
\begin{equation*}
 F_\theta(x_l)=(1+d)p_l+t_l(\theta),
 \quad\text{since}\quad
 (b+1)\sum_{h=l+1}^{\infty}p_h=dp_l.
\end{equation*}

For an active $(j,l)$, let $f_\theta^{jl}$ be obtained by deleting
only the summand $\theta_{jl}a_{jl}$ from $t_l$ in both masses
of pair $l$.
Denote its CDF by $F_\theta^{jl}$.
It is another continuous CDF and is independent of $\theta_{jl}$
conditional on the other signs. Moreover,
\begin{equation}
 \|F_\theta^{jl}-F_\theta\|_\infty\le a_{jl},\qquad
 \sup_{\theta,l\le M_j}\|F_\theta^{jl}-F_\theta\|_\infty
 \le\rho\sqrt{p_1\ell_j/N_j}\longrightarrow0.
 \label{mm:in-06}
\end{equation}

\paragraph{2. Joint experiments and full-data likelihoods.}
On the space of signs, seed, and infinite observations, let $P$
have sign law $\pi$, the prescribed independent seed law, and
conditional iid density $f_\Theta$.
Let $Q_{jl}$ have the same sign and seed laws and conditional iid
density $f_\Theta^{jl}$. Set
\[
 Q_j=M_j^{-1}\sum_{l=1}^{M_j}Q_{jl},\qquad
 \mathcal G_0=\sigma(\Theta,\mathsf R),\qquad
 \mathcal G_n=\sigma(\Theta,\mathsf R,X_1,\ldots,X_n),\quad n\ge1.
\]
The law $P$ is fixed for every stage.
Apply honesty to the conditional iid components of $Q_j$ and average.
The selector is marginalized in the filtration $\mathcal G_n$.

For fixed $(j,l,\theta)$, abbreviate
\[
 \sigma=\theta_{jl},\quad a=a_{jl},\quad p=p_l,\quad
 q=p+t_l(\theta)-\sigma a,\quad
 r=bp-t_l(\theta)+\sigma a.
\]
The erased masses are $q,r$; the original masses are
$q+\sigma a,r-\sigma a$.
In particular, $q\ge(1-\varepsilon)p$ and $r\ge(b-\varepsilon)p$.
The complete one-observation density ratio is
\[
 g_{jl,\theta}(x)=\frac{f_\theta^{jl}(x)}{f_\theta(x)}
 =
 \begin{cases}
 q/(q+\sigma a),&x\in H_l^-,\\
 r/(r-\sigma a),&x\in H_l^+,\\
 1,&\text{elsewhere on the support}.
 \end{cases}
\]
Thus, writing $T_-,T_+$ for the two counts up to time $n$,
\[
 L_{jl,n}:=
 \frac{dQ_{jl}|_{\mathcal G_n}}{dP|_{\mathcal G_n}}
 =\prod_{i=1}^n g_{jl,\Theta}(X_i),
\]
\begin{equation}
 Z_{jl,n}:=\log L_{jl,n}
 =T_-\log\frac q{q+\sigma a}
  +T_+\log\frac r{r-\sigma a}.
 \label{mm:in-07}
\end{equation}
The density ratio is constant within each cell, so these are the full
continuous-data likelihoods.
All finite-prefix laws here are mutually absolutely continuous.

\paragraph{3. Conditional moments and exact cross moments.}
Under $Q_{jl}$, conditional on $\Theta=\theta$, the mean per
observation in \eqref{mm:in-07} is
\begin{equation}
 \begin{split}
 m_{jl}(\theta)
 &=-q\log(1+\sigma a/q)-r\log(1-\sigma a/r)\\
 &=\frac{a^2}{2}\left(\frac1q+\frac1r\right)
   +O\left(a^3(q^{-2}+r^{-2})\right).
 \end{split}
 \label{mm:in-08}
\end{equation}
The two linear terms cancel.
The expansion is uniform because $a/p\le u_j\to0$.
Since $N_ja^2=\rho^2p\ell_j$, it gives
\begin{equation}
 \sup_\theta\Ebb_{Q_{jl}}[Z_{jl,N_j}\mid\Theta=\theta]
 \le(c_{\rm mix}+o(1))\ell_j,
 \label{mm:in-09}
\end{equation}
uniformly in $l\le M_j$.
The conditional variance is at most
\begin{equation}
 N_j\left\{
 q\log^2\frac q{q+\sigma a}
 +r\log^2\frac r{r-\sigma a}
 \right\}\le C\ell_j.
 \label{mm:in-10}
\end{equation}

For $h\ne l$, the functions $g_{jl,\theta}-1$ and
$g_{jh,\theta}-1$ have disjoint supports and each has integral
zero against $f_\theta$. Consequently,
\begin{equation}
 \int g_{jl,\theta}g_{jh,\theta}f_\theta=1,\qquad
 \Ebb_P[L_{jl,N_j}L_{jh,N_j}\mid\Theta=\theta]=1,\qquad
 \Ebb_{Q_{jl}}L_{jh,N_j}=1.
 \label{mm:in-11}
\end{equation}
The middle equality follows by conditional iid sampling.

Also, by the joint likelihood formula and \eqref{mm:in-08},
\begin{equation*}
 \operatorname{KL}(Q_{jl}|_{\mathcal G_{N_{j-1}}}\Vert
                  P|_{\mathcal G_{N_{j-1}}})
 =N_{j-1}\int m_{jl}(\theta)\,\pi(d\theta)
 \le C\ell_j/j\longrightarrow0,
\end{equation*}
since $N_{j-1}/N_j\le1/j$. Hence
\begin{equation*}
 v_j:=\max_{l\le M_j}
 \operatorname{TV}(Q_{jl}|_{\mathcal G_{N_{j-1}}},
                    P|_{\mathcal G_{N_{j-1}}})
 \longrightarrow0.
\end{equation*}
For completeness, the bound
$\operatorname{TV}(Q,P)\le\sqrt{\operatorname{KL}(Q\Vert P)}$
used here follows by writing the affinity as
$s=\int\sqrt{dP\,dQ}$.
Jensen gives
$\operatorname{KL}(Q\Vert P)\ge-2\log s\ge2(1-s)$,
and Cauchy--Schwarz gives
$\operatorname{TV}(Q,P)\le\sqrt{2(1-s)}$.

\paragraph{4. The spatial mixture saves one logarithmic unit.}
The likelihood for the mixture, on the same augmented prefix, is
\begin{equation}
 \Lambda_j=
 \frac{dQ_j|_{\mathcal G_{N_j}}}{dP|_{\mathcal G_{N_j}}}
 =\frac1{M_j}\sum_{l=1}^{M_j}L_{jl,N_j}.
 \label{mm:in-14}
\end{equation}
Choose $\max\{0,c_{\rm mix}-1\}<\gamma<1$ and put
$\lambda_j=\gamma\ell_j$. We have
\[
 \frac{\log M_j}{\ell_j}\to1,\qquad
 \ell_j=\log(e+j\log j).
\]
Under component $Q_{jl}$, \eqref{mm:in-11} and Markov's inequality imply
\begin{equation}
 Q_{jl}\{\Lambda_j>e^{\lambda_j}\}
 \le Q_{jl}\{Z_{jl,N_j}>\lambda_j+\log M_j-\log2\}
       +2e^{-\lambda_j}.
 \label{mm:in-15}
\end{equation}
Indeed, the average of the other likelihoods has expectation
$(M_j-1)/M_j\le1$.
The threshold of the first term in \eqref{mm:in-15}, divided by
$\ell_j$, tends to $\gamma+1>c_{\rm mix}$.
Conditional Chebyshev using \eqref{mm:in-09}--\eqref{mm:in-10},
followed by integration, bounds that term by $O(1/\ell_j)$,
uniformly in $l$. It follows that
\begin{equation}
 r_j:=Q_j\{\log\Lambda_j>\lambda_j\}\longrightarrow0,\qquad
 \sum_{j=j_*}^{\infty}e^{-\lambda_j}
 =\sum_{j=j_*}^{\infty}(e+j\log j)^{-\gamma}=\infty.
 \label{mm:in-16}
\end{equation}
Marginalizing the selector in \eqref{mm:in-14} supplies the $1/M_j$ gain.

\paragraph{5. A measurable common rejection time and joint obligation.}
Use the countable deterministic witness set $\{x_h:h\ge1\}$ and set
\[
 \tau=\inf\{n\ge1:\exists h\ge1,\,
                         F_\Theta(x_h)\notin I_n(x_h)\}.
\]
This is a $\mathcal G_n$-stopping time, and full all-space honesty
implies $P(\tau<\infty)\le\alpha$.
The all-space coverage requirement applies to this witness set. Let
\[
 E_j=\{N_{j-1}<\tau\le N_j\}.
\]
These finite-prefix events are disjoint under the single law $P$.

For each component define
\[
 C_{jl}=\{F_\Theta^{jl}(x_h)\in I_n(x_h)
                          \text{ for all }n\ge1,h\ge1\},
\]
\[
 J_{jl}=\{F_\Theta^{jl}(x_l)-a_{jl},\,
          F_\Theta^{jl}(x_l)+a_{jl}\in I_{N_j}(x_l)\}.
\]
Both events are measurable with respect to the other signs, seed,
and complete observations.
Under $Q_{jl}$ the erased sign $\Theta_{jl}$ is fair and independent
of this entire information, including future observations.
Componentwise honesty gives $Q_{jl}(C_{jl})\ge1-\alpha$.
On $J_{jl}^c$, at least one of the two sign targets is excluded by
the same interval at the same point and time.
Conditional on the other information, its sign is chosen with
probability at least $1/2$. Therefore
\[
 Q_{jl}(C_{jl}\cap J_{jl}^c\cap\{\tau\le N_j\})
 \ge\tfrac12Q_{jl}(C_{jl}\cap J_{jl}^c).
\]
With
\[
 \beta_j=\frac1{M_j}\sum_{l=1}^{M_j}Q_{jl}(J_{jl}),\qquad
 e_j=\frac1{M_j}\sum_{l=1}^{M_j}
       Q_{jl}(C_{jl}\cap\{\tau\le N_{j-1}\}),
\]
we obtain
\begin{equation}
 Q_j(E_j)\ge\frac{1-\alpha-\beta_j}{2}-e_j.
 \label{mm:in-17}
\end{equation}

\paragraph{6. Vanishing early-prefix error.}
Fix an integer $T$.
Let $C_{jl,T}$ be $C_{jl}$ restricted to $n\le T$.
For all large $j$, the event
\[
 \{T<\tau\le N_{j-1}\}
 \cup(\{\tau\le T\}\cap C_{jl,T})
\]
is $\mathcal G_{N_{j-1}}$-measurable and contains
$C_{jl}\cap\{\tau\le N_{j-1}\}$.
One prefix-TV comparison, then averaging, yields
\begin{equation}
 e_j\le P(T<\tau<\infty)
 +P\left(\{\tau\le T\}\cap\bigcup_{l\le M_j}C_{jl,T}\right)
 +v_j.
 \label{mm:in-18}
\end{equation}
On any fixed augmented path with $\tau\le T$, choose an excluded
witness $(n,x_h)$ with $n\le T$.
The distance of $F_\Theta(x_h)$ from the closed interval $I_n(x_h)$
is positive.
By \eqref{mm:in-06}, eventually every one of the erased targets
$F_\Theta^{jl}(x_h)$ is also excluded at that witness.
Thus the indicator of the middle event in \eqref{mm:in-18}
tends to zero, pathwise.
Dominated convergence under the fixed law $P$, then $T\to\infty$,
gives $e_j\to0$.

Change measure on the finite-prefix event $E_j$:
\[
 P(E_j)=\Ebb_{Q_j}[\Lambda_j^{-1}\one_{E_j}]
 \ge e^{-\lambda_j}\{Q_j(E_j)-r_j\}.
\]
Disjointness, \eqref{mm:in-17}, and nonnegativity give
\begin{equation*}
 \sum_{j=j_*}^{\infty}e^{-\lambda_j}
 \left[\frac{1-\alpha-\beta_j}{2}-e_j-r_j\right]_+
 \le\alpha.
\end{equation*}
If $\limsup_j\beta_j<1-\alpha$, its bracket is eventually bounded
below by a positive constant, contradicting \eqref{mm:in-16}. Hence
\begin{equation}
 \limsup_j\beta_j\ge1-\alpha.
 \label{mm:in-20}
\end{equation}

\paragraph{7. Observable polynomial-rank membership and the final risk.}
Under every $Q_{jl}$, conditional on the signs, the CDF value at any
$x_h$, $h\le M_j$, belongs to
$[(1+d-\varepsilon)p_h,(1+d+\varepsilon)p_h]$.
Define the common observable event
\[
 \Gamma_j=\bigcap_{h\le M_j}
 \{(1+d-2\varepsilon)p_h\le F_{N_j}(x_h)\le B_0p_h\}.
\]
Binomial variance bounds and a union bound give
\begin{equation}
 \max_{l\le M_j}Q_{jl}(\Gamma_j^c)
 \le\frac{C M_j}{N_jp_{M_j}}
 \le C M_jN_j^{-(1-\nu_0)}\longrightarrow0.
 \label{mm:in-21}
\end{equation}
On $\Gamma_j$, every selected coordinate is in $\mathcal X_{N_j}^\nu$:
\[
 F_{N_j}(x_l)\ge\tfrac12p_l
 \ge\tfrac12N_j^{-\nu_0}\ge\tfrac12N_j^{-\nu},
\]
whereas $F_{N_j}(x_l)\le B_0p_1<1/2$. Also
\begin{equation}
 V_{N_j}(x_l)\le\sqrt{B_0p_l\ell_j/N_j}.
 \label{mm:in-22}
\end{equation}
On $J_{jl}$ the same interval has diameter at least $2a_{jl}$;
\eqref{mm:in-03} and \eqref{mm:in-22} already imply
$\mathcal R_{N_j}^\nu(B)>c$ on $J_{jl}\cap\Gamma_j$.

For the stronger assertion choose $\zeta>0$ so that
$(\rho-\zeta)/\sqrt{B_0}>c$.
With $p^0_{jl}=F_\Theta^{jl}(x_l)$, conditional binomial variance gives
\begin{equation}
 \max_{l\le M_j}Q_{jl}\left\{
 |F_{N_j}(x_l)-p^0_{jl}|>
              \zeta\sqrt{p_l\ell_j/N_j}
 \right\}
 \le\frac{C}{\zeta^2\ell_j}\longrightarrow0.
 \label{mm:in-23}
\end{equation}
This bound is uniform in the selected component $(j,l)$.
On $J_{jl}$ and the complements of the exceptions in
\eqref{mm:in-21}--\eqref{mm:in-23}, both actual displacements from
$F_{N_j}(x_l)$ are at least
$(\rho-\zeta)\sqrt{p_l\ell_j/N_j}$. Consequently,
\begin{equation}
 \beta_j\le Q_j\{\mathcal M_{N_j}^\nu(B)>c\}+o(1).
 \label{mm:in-24}
\end{equation}
The event in \eqref{mm:in-24} is observable. Thus
\[
 \begin{split}
 Q_j\{\mathcal M_{N_j}^\nu(B)>c\}
 &=\frac1{M_j}\sum_{l=1}^{M_j}\int
 \Pbb_{F_\theta^{jl}}
 \{\mathcal M_{N_j}^\nu(B)>c\}\,\pi(d\theta)\\
 &\le\sup_{F^\star\in\mathcal F_c}
 \Pbb_{F^\star}\{\mathcal M_{N_j}^\nu(B)>c\}.
 \end{split}
\]
Combining this with \eqref{mm:in-20} proves \eqref{mm:in-01}.
Since
\[
 \frac{D_n}{2V_n}\ge
 \frac{\min\{F_n-L_n,U_n-F_n\}}{V_n}
\]
at each coordinate, \eqref{mm:in-02} follows.
Finally any enclosing radius $a_n(x)$ satisfies
$D_n(x)\le2a_n(x)$, by the triangle inequality.
This proves the radius assertion.
\end{proof}

\subsection{Sharp endpoints with simultaneous global shrinkage}

\begin{definition}[The globally shrinking shape subclass]
\label{mm:shape}
Let $\mathcal S_\alpha\subseteq\mathcal H_\alpha$
consist of bands having the following additional properties:

a deterministic sequence $r_n\to0$ bounds
$\sup_xD_n(x)\le r_n$ on every sample path;

both endpoints are nondecreasing in $x$;

under each $F^\star\in\mathcal F_c$ the rectangle contains a continuous
CDF at every time almost surely; and
\[
 \sup_x\{|L_n(x)-F^\star(x)|+|U_n(x)-F^\star(x)|\}\to0
 \quad\Pbb_{F^\star}\text{-almost surely}.
\]
Continuous-CDF compatibility is imposed on the functions contained in
the rectangle; the endpoint maps satisfy the shape conditions above.
\end{definition}

\begin{theorem}[A shrinking sharp-endpoint witness]
\label{mm:shrinking}
For every $0<\delta<1$, there is a deterministic-rank band
$B_\delta\in\mathcal S_\delta$ and deterministic sequences $b_n,e_n$
such that
\[
 \sup_xD_n(x)\le2e_n\to0,\qquad
 \mathcal W_n^0=\min\{b_n,e_n\},\qquad
 \frac{n\mathcal W_n^0}{\ell(n)}\to1
\]
on every finite-real-data path.
The same statements hold for the empirical-one region.
One can take $e_n=O(\sqrt{\log n/n})$.
\end{theorem}

\begin{proof}
Put
\[
 \delta_1=\delta/3,\qquad v_n=1/[n(n+1)],
\]
\[
 t_n=\sqrt{\frac{\log\{2(n+1)/(\delta_1 v_n)\}}{2n}},
 \qquad e_n=\min\{1,1/n+t_n\}.
\]
We first prove that
\[
 I_n^G(x)=
 [\max\{0,F_n(x)-e_n\},\min\{1,F_n(x)+e_n\}]
\]
has simultaneous error at most $\delta_1$.

For a Bernoulli variable $Y$ with mean $p$, the log moment generating
function of $Y-p$ has value and derivative zero at zero.
Its second derivative is a tilted Bernoulli variance, at most $1/4$.
Integration twice gives
\[
 \log\Ebb e^{t(Y-p)}\le t^2/8
\]
for real $t$.
For $n$ independent copies, Markov's inequality with $t=4u$ and
$t=-4u$ gives
\[
 \Pbb\left\{
 \left|n^{-1}\sum_{i=1}^{n}Y_i-p\right|>u
 \right\}\le2e^{-2nu^2}.
\]

Let $G_n$ be the empirical CDF of iid uniforms.
Applying this inequality at the $n+1$ grid points $l/n$, followed
by a union bound, gives
\[
 \Pbb\left\{
 \max_{0\le l\le n}|G_n(l/n)-l/n|>t_n
 \right\}\le\delta_1 v_n.
\]
For $l/n\le p\le(l+1)/n$, monotonicity gives
\[
 G_n(p)-p
 \le G_n((l+1)/n)-(l+1)/n+1/n,
\]
\[
 p-G_n(p)\le l/n-G_n(l/n)+1/n.
\]
Thus the absolute error is bounded by the larger grid error plus $1/n$.
If $e_n=1$, an error greater than $e_n$ is impossible.
Hence, in every case,
\[
 \Pbb\left\{\sup_{p\in[0,1]}|G_n(p)-p|>e_n\right\}
 \le\delta_1 v_n.
\]
Since $\sum_{n=1}^{\infty}v_n=1$, the all-time error is at most $\delta_1$.

For continuous $F^\star$, use $X_i=(F^\star)^{-1}(U_i)$ with
iid uniforms in $(0,1)$.
For $u\in(0,1)$, the set $\{x:F^\star(x)\ge u\}$ is nonempty,
closed, and bounded below.
Its infimum $(F^\star)^{-1}(u)$ belongs to the set.
Monotonicity therefore gives
\[
 (F^\star)^{-1}(u)\le x
 \quad\Longleftrightarrow\quad u\le F^\star(x),
\]
simultaneously for all $x,u$.
In particular, the generated $X_i$ have CDF $F^\star$ and
\[
 \one\{(F^\star)^{-1}(u)\le x\}=\one\{u\le F^\star(x)\}.
\]
Consequently,
\[
 F_n(x)=G_n(F^\star(x))
\]
simultaneously in $x,n$, including for CDFs with flat portions.
This transfers the preceding bound to $I_n^G$.

The same summable bound also shows uniform almost-sure convergence
$F_n\to F^\star$: the probability of any violation after time $N$
is at most
\[
 \delta_1\sum_{n=N}^{\infty}v_n\to0,
\]
and $e_n\to0$.

Next choose $J$ sufficiently large that
\[
 M_j=\left\lceil\exp\{j/(\log j)^2\}\right\rceil,\qquad j\ge J,
\]
are strictly increasing and $M_J\ge2$.
Define
\[
 \widetilde\omega_j=\frac{C}{j(\log j)^2},\qquad
 C^{-1}=\sum_{j=J}^{\infty}\frac1{j(\log j)^2}.
\]
The series is finite by integration of $1/[x(\log x)^2]$.
For $M_j\le n<M_{j+1}$ put
\[
 b_n=1-(\delta_1\widetilde\omega_j)^{1/M_j},
\]
and put $b_n=1$ for $n<M_J$.

Define a lower-tail cap $[0,b_n]$ when $F_n(x)=0$ and $[0,1]$
otherwise.
Define an upper-tail cap $[1-b_n,1]$ when $F_n(x)=1$ and $[0,1]$
otherwise.
Suppose the lower-tail cap fails at some coordinate and some time
in the $j$th epoch.
Then $F^\star(x)>b_n$, while all the first $n$ observations exceed $x$.
In the uniform realization, all of the first $M_j$ uniforms therefore
exceed $b_n$. This has probability
\[
 (1-b_n)^{M_j}=\delta_1\widetilde\omega_j.
\]
An upper-tail failure analogously forces all first $M_j$ uniforms
to be below $1-b_n$, again with probability $\delta_1\widetilde\omega_j$.
These bounds hold simultaneously over all coordinates and times in the epoch.
Summing over epochs gives error at most $\delta_1$ for each cap.

Intersect $I_n^G$ with both caps.
Every component contains $F_n(x)$, so the intersection is always a
nonempty closed interval.
At threshold $x$, the intersection is
\[
 I_n(x)=
 \begin{cases}
 [0,\min\{e_n,b_n\}],&F_n(x)=0,\\
 [\max\{0,F_n(x)-e_n\},\min\{1,F_n(x)+e_n\}],&0<F_n(x)<1,\\
 [\max\{1-e_n,1-b_n\},1],&F_n(x)=1.
 \end{cases}
\]
The three coverage errors sum to at most $3\delta_1=\delta$.
The endpoints are nondecreasing as functions of $F_n(x)$, hence of $x$;
the jumps between the three cases preserve this order.
All diameters are at most $2e_n$.
The empirical-zero and empirical-one regions are nonempty for any
finite real sample, and both have diameter exactly $\min\{e_n,b_n\}$.

Put $h_j=-\log(\delta_1\widetilde\omega_j)$.
The derivative of $f(x)=x/(\log x)^2$ gives
\[
 f(j+1)-f(j)\to0,\qquad
 e^{f(j)}(f(j+1)-f(j))\to\infty.
\]
This verifies both $M_{j+1}/M_j\to1$ and eventual strict increase
in the presence of rounding.
Direct calculation gives
\[
 \ell(M_j)=\log j-2\log\log j+o(1),
 \qquad
 h_j=\log j+2\log\log j+O(1).
\]
Since $h_j/M_j\to0$,
\[
 b_n=1-e^{-h_j/M_j}\sim h_j/M_j.
\]
Uniformly over the epoch,
\[
 n/M_j\to1,\qquad \ell(n)/\ell(M_j)\to1.
\]
Hence $nb_n/\ell(n)\to1$.
Since $t_n^2=(3\log n+O(1))/(2n)$, also
$ne_n/\ell(n)\to\infty$.
Thus $b_n<e_n$ eventually and the claimed endpoint limit follows.

For CDF compatibility and strong consistency, continuous sampling
has distinct observations at all times almost surely.
For $n\ge2$ on this event, define a continuous CDF $\widetilde F_n$
which is zero on $(-\infty,X_{(1)}]$, one on $[X_{(n)},\infty)$,
and linear between consecutive order statistics, with
\[
 \widetilde F_n(X_{(i)})=\frac{i-1}{n-1},\qquad1\le i\le n.
\]
On $[X_{(i)},X_{(i+1)})$, $F_n=i/n$ and $\widetilde F_n$ lies
between $(i-1)/(n-1)$ and $i/(n-1)$.
Both endpoint differences from $i/n$ have magnitude at most $1/n$.
It follows that
\[
 \|\widetilde F_n-F_n\|_\infty\le1/n\le e_n.
\]
This CDF equals zero and one on the two capped regions, so it belongs
to the entire rectangle.
At $n=1$, the reported rectangle is $[0,1]$ at every coordinate and
contains a continuous CDF as well.

Finally, $|L_n-F_n|,|U_n-F_n|\le e_n$ uniformly.
Uniform almost-sure convergence of $F_n$ proves the required strong
consistency of both endpoints.
All the stated properties of $\mathcal S_\delta$ follow.
\end{proof}

\begin{corollary}[Shrinking endpoint minimax values]
\label{mm:shrinking-minimax}
For $0\le\beta<1-\alpha$,
\[
 \inf\left\{c>0:
 \begin{array}{l}
 \exists B\in\mathcal S_\alpha,\ \exists N<\infty:\\
 \displaystyle\sup_{F^\star\in\mathcal F_c}
 \Pbb_{F^\star}
 \{\exists n\ge N:n\mathcal W_n^0/\ell(n)>c\}\le\beta
 \end{array}\right\}=1.
\]
Allowing parameter-independent randomization,
\[
 \inf_{B\in\mathcal S_\alpha}
 \limsup_n\sup_{F^\star\in\mathcal F_c}
 \frac{n\Ebb_{F^\star}\mathcal W_n^0}{\ell(n)}
 =1-\alpha.
\]
The envelope value one is an infimum over admissible thresholds.
\end{corollary}

\begin{proof}
The endpoint lower bound \eqref{mm:zero-risk} applies to every
member of this subclass.
If $c<1$ and the tail-event inequality held, then for every $n\ge N$
its single-time probability would be at most $\beta$, contradicting
the limit-superior lower bound $1-\alpha$.
For each $c>1$, Theorem~\ref{mm:shrinking} with $\delta=\alpha$
gives the tail-event inequality with probability zero after a
deterministic time.
This proves the envelope infimum.

For every fixed band and $0<c<1$,
\[
 \frac{n\Ebb_{F^\star}\mathcal W_n^0}{\ell(n)}
 \ge c\,\Pbb_{F^\star}\{n\mathcal W_n^0/\ell(n)>c\}.
\]
Taking the prescribed supremum and limit superior, then $c\uparrow1$,
gives the expectation lower bound $1-\alpha$.

For its upper bound fix $0<\varepsilon<\alpha$ and set
\[
 \gamma=\frac{\alpha-\varepsilon}{1-\varepsilon}.
\]
Use one independent time-zero coin.
With probability $1-\gamma$, report $B_\varepsilon$ from
Theorem~\ref{mm:shrinking}; with probability $\gamma$, report the
singleton CDF band
\[
 [\widetilde F_n(x),\widetilde F_n(x)]
\]
at every time.

Here $\widetilde F_n$ is the preceding interpolated empirical CDF
for distinct samples with $n\ge2$; at $n=1$ or on tied samples use
the fixed continuous CDF $(1+e^{-x})^{-1}$.
These prescriptions are common measurable maps.
The singleton branch is uniformly strongly consistent under every
continuous $F^\star$, since ties have probability zero and
$\|\widetilde F_n-F_n\|_\infty\le1/n$ eventually.
Both branches satisfy all the shape and shrinkage conditions.
The coverage probability is at least
\[
 (1-\gamma)(1-\varepsilon)=1-\alpha.
\]
The singleton branch has zero diameter, while the other branch
has deterministic zero-region diameter $\min\{b_n,e_n\}$.
Therefore
\[
 \limsup_n\sup_{F^\star}
 \frac{n\Ebb_{F^\star}\mathcal W_n^0}{\ell(n)}
 =1-\gamma=\frac{1-\alpha}{1-\varepsilon}.
\]
Taking the infimum over these fixed procedures and then
$\varepsilon\downarrow0$ proves the upper bound.
\end{proof}

\subsection{A matching polynomial-interior existence witness}

\begin{theorem}[An exact honest matching existence witness]
\label{mm:interior-upper}
For every $0<\delta<1$ and $0<\nu<1$, there is one deterministic
rank-based band $B_{\delta,\nu}\in\mathcal S_\delta$ and a
deterministic sequence $e_n\to0$ such that, on every sample path,
\begin{equation}
 \mathcal R_n^\nu(B_{\delta,\nu})\le2+e_n
 \quad\text{for all sufficiently large }n.
 \label{mm:in-25}
\end{equation}
On every path with pairwise distinct observations,
$\mathcal R_n^\nu(B_{\delta,\nu})\to2$.
The existence construction uses a fixed distribution-free deterministic schedule.
\end{theorem}

\begin{proof}
The construction uses one deterministic schedule selected from the
uniform law. Let $U_1,U_2,\ldots$ be iid $\Unif(0,1)$ variables and
let $G_n$ be their empirical CDF.

\paragraph{Classical input for the upper construction.}
Put $\nu'=(1+\nu)/2$ and $a_n=n^{-\nu'}/4$.
This sequence is decreasing, and
\[
 \frac{na_n}{\log\log n}\longrightarrow\infty,\qquad
 \frac{\log\log(a_n^{-1})}{\log\log n}\longrightarrow1.
\]
Theorem~3.1 of \citet{Csaki1977}, with its parameter $c=1$,
therefore gives
\[
 \limsup_{n\to\infty}
 \sqrt{\frac n{\log\log n}}\,
 \sup_{a_n<p<1-a_n}
 \frac{|G_n(p)-p|}{\sqrt{p(1-p)}}=2
 \quad\text{almost surely}.
\]
Here the process in his definition (1.2) does not include a factor
$\sqrt n$.

Almost surely, no observation equals any of the countably many
deterministic truncation endpoints.
For each fixed $n$, the empirical CDF is then locally constant at
these endpoints, so one-sided approximation permits closed
truncation intervals.
Since $\ell(n)/\log\log n\to1$, we obtain
\begin{equation}
 \limsup_{n\to\infty}
 \sup_{a_n\le p\le1-a_n}
 \frac{|G_n(p)-p|}{\sqrt{p(1-p)\ell(n)/n}}
 \le2\quad\text{almost surely}.
 \label{mm:in-26}
\end{equation}
This decreasing-polynomial specialization supplies the matching upper bound.

Let $H_n$ denote the supremum in \eqref{mm:in-26}.
These are measurable random variables; the supremum can be evaluated
on a countable dense set together with the two endpoints.
Choose $n_0\ge2$ such that, for every $n\ge n_0$,
\begin{equation}
 3\sqrt{a_n\ell(n)/n}\le a_n.
 \label{mm:in-27}
\end{equation}
Such an $n_0$ exists because $na_n/\ell(n)\to\infty$.

\paragraph{A single fixed, distribution-free schedule.}
Put $m_0=n_0-1$.
For $h\ge1$, define $m_h$ to be the least integer $m>m_{h-1}$,
$m\ge n_0$, for which
\begin{equation}
 \Pbb_{\rm Unif}\{\exists n\ge m:H_n>2+1/h\}
 \le\delta2^{-h}.
 \label{mm:in-28}
\end{equation}
Each $m_h$ is finite: \eqref{mm:in-26} implies that the probability
on the left tends to zero as $m\to\infty$.
The entire deterministic schedule is selected once from the known uniform law.
For $n\ge m_1$, define
\[
 h(n)=\max\{h:m_h\le n\},\qquad c_n=2+1/h(n).
\]
Then $2<c_n\le3$ and $c_n\to2$.
By \eqref{mm:in-28}, the event
\[
 \Omega=\bigcap_{h\ge1}
 \{H_n\le2+1/h\text{ for all }n\ge m_h\}
\]
has probability at least $1-\delta$.
On $\Omega$, $H_n\le c_n$ for all $n\ge m_1$.

\paragraph{Observable all-space intervals and exact coverage.}
For $n\ge m_1$ and $p\in[0,1]$, define
\[
 w_n(p)=
 \begin{cases}
 2a_n,&0\le p\le a_n\text{ or }1-a_n\le p\le1,\\
 c_n\sqrt{p(1-p)\ell(n)/n},&a_n<p<1-a_n.
 \end{cases}
\]
For $y\in[0,1]$, put
\[
 \mathcal Q_n(y)=\{p\in[0,1]:|y-p|\le w_n(p)\},\qquad
 l_n^0(y)=\min\mathcal Q_n(y),\quad
 u_n^0(y)=\max\mathcal Q_n(y).
\]
By \eqref{mm:in-27}, $w_n$ is upper semicontinuous.
At $a_n$ and $1-a_n$, the tail allowance $2a_n$ dominates the
interior allowance, since $c_n\le3$ and
$3\sqrt{a_n\ell(n)/n}\le a_n$.
Thus $[l_n^0(y),u_n^0(y)]$ is precisely the restricted hybrid hull
of the Wilson interval and $[y-2a_n,y+2a_n]$, with cutoff $a_n$.
The subsequent $1/n$ enlargement in \eqref{mm:in-29} only ensures
continuous-CDF compatibility.
Thus the acceptance set is compact; it is nonempty because it
contains $y$.
Its graph is closed, so compact projection shows that $l_n^0$
and $u_n^0$ are Borel maps.
Report $[0,1]$ at every $n<m_1$, and otherwise report
\begin{equation}
 I_n(x)=
 \left[
 \max\{0,l_n^0(F_n(x))-1/n\},
 \min\{1,u_n^0(F_n(x))+1/n\}
 \right].
 \label{mm:in-29}
\end{equation}
This is a common observable band and contains $F_n(x)$ on every
sample path.

On $\Omega$, the true uniform probability $p$ passes the score
for every central $p$.
At the left boundary, \eqref{mm:in-27} gives $G_n(a_n)\le2a_n$.
Consequently for all $p\le a_n$,
$0\le G_n(p)\le2a_n$ and $0\le p\le a_n$, which imply
$|G_n(p)-p|\le2a_n$.
The same argument at $1-a_n$ gives the right-tail assertion.
Thus $p\in\mathcal Q_n(G_n(p))$ for all $p\in[0,1]$ and all
$n\ge m_1$ on $\Omega$.

For every continuous $F^\star$, let $X_i=(F^\star)^{-1}(U_i)$ with
$(F^\star)^{-1}(u)=\inf\{x:F^\star(x)\ge u\}$.
Continuity and monotonicity give, simultaneously for
$u\in(0,1)$ and $x\in\Rbb$,
\[
 (F^\star)^{-1}(u)\le x
 \quad\Longleftrightarrow\quad u\le F^\star(x).
\]
Indeed, the closed nonempty set defining the inverse is bounded
below and contains its infimum; both implications then follow
from monotonicity.
Hence $F_n(x)=G_n(F^\star(x))$ for all $n,x$ on this construction.
The preceding uniform event therefore covers every $F^\star(x)$
at every time; \eqref{mm:in-29} only enlarges the intervals.
This proves exact membership in $\mathcal H_\delta$,
including all early times.

\paragraph{Shape, compatibility, and global shrinkage.}
Both $l_n^0$ and $u_n^0$ are nondecreasing.
To see this for the upper endpoint, let $y_1<y_2$ and
$p\in\mathcal Q_n(y_1)$.
If $p\le y_2$, then $p\le u_n^0(y_2)$ because $y_2$ is accepted.
If $p>y_2$, then $|p-y_2|<|p-y_1|$, so $p$ is accepted at $y_2$.
The lower-endpoint argument is the same with the roles reversed.
Inflation and clipping in \eqref{mm:in-29} preserve monotonicity.
Moreover, on every path,
\begin{equation}
 \sup_xD_n(x)
 \le2\sup_p w_n(p)+2/n
 \le4a_n+c_n\sqrt{\ell(n)/n}+2/n\longrightarrow0.
 \label{mm:in-30}
\end{equation}
The finitely many earlier times have diameter one.

For distinct observations and $n\ge2$, define a continuous CDF
$\widetilde F_n$ to be zero below $X_{(1)}$, one above $X_{(n)}$,
and piecewise linear with
\[
 \widetilde F_n(X_{(i)})=(i-1)/(n-1).
\]
On $[X_{(i)},X_{(i+1)})$, the two endpoint differences from
$F_n=i/n$ are $(i-n)/(n(n-1))$ and $i/(n(n-1))$.
Their absolute values are at most $1/n$.
Hence $\|\widetilde F_n-F_n\|_\infty\le1/n$, and
\eqref{mm:in-29} contains this CDF.
Before $m_1$, the interval $[0,1]$ contains any continuous CDF.
Under every continuous sampling distribution all observations
are pairwise distinct almost surely.
Finally, uniform empirical CDF consistency and \eqref{mm:in-30}
imply the required uniform endpoint consistency.
The former follows from the strong law on a countable uniform
grid and monotonicity, followed by the same probability-integral
transfer. Thus the band is in $\mathcal S_\delta$.

\paragraph{The actual diameter on the specified empirical region.}
Put $s_n=n^{-\nu}/2$.
Since $a_n=o(s_n)$, for all large $n$ and $y\in[s_n,1-s_n]$
no $p\le a_n$ or $p\ge1-a_n$ can be accepted:
its distance from $y$ exceeds $2a_n$.
Write $q_n=c_n\sqrt{\ell(n)}$.
The central score has the Wilson roots
\begin{equation*}
 p_\pm(y)=
 \frac{2ny+q_n^2\ \pm\ q_n\sqrt{q_n^2+4ny(1-y)}}
      {2(n+q_n^2)}.
\end{equation*}
Uniformly on the specified $y$ region,
\begin{equation}
 \begin{gathered}
 \frac{q_n^2}{ny(1-y)}
 =O(\ell(n)n^{\nu-1})\to0,\\
 |p_\pm(y)-y|
 \le q_n\sqrt{y(1-y)/n}+q_n^2/n
 =o(\min\{y,1-y\}).
 \end{gathered}
 \label{mm:in-32}
\end{equation}
Thus both roots lie inside $(a_n,1-a_n)$, and
$[l_n^0(y),u_n^0(y)]=[p_-(y),p_+(y)]$.
The exact diameter formula yields
\begin{equation}
 \frac{u_n^0(y)-l_n^0(y)}
      {2\sqrt{y(1-y)\ell(n)/n}}
 =
 c_n\frac{\sqrt{1+q_n^2/(4ny(1-y))}}{1+q_n^2/n}
 \longrightarrow2
 \label{mm:in-33}
\end{equation}
uniformly in $y$.
Inflation contributes at most
\[
 \frac1{n\sqrt{y(1-y)\ell(n)/n}}
 \le\frac{C}{\sqrt{ns_n\ell(n)}}\longrightarrow0.
\]
Clipping is inactive uniformly on this region eventually, by
\eqref{mm:in-32} and $ns_n\to\infty$.
This proves \eqref{mm:in-25}.
For distinct observations every rank $j=0,\ldots,n$ occurs on some
nonempty spatial set.
In particular a central rank occurs, and \eqref{mm:in-33} also supplies
the lower limit two for the displayed width statistic.
This completes the proof.
\end{proof}

\begin{corollary}[Sharp minimax values and the effect of shape restrictions]
\label{mm:minimax-values}
Fix $0<\alpha,\nu<1$, and let $\mathcal C$ denote either
$\mathcal H_\alpha$ or $\mathcal S_\alpha$.
For $0\le\beta<1-\alpha$, define
\[
 \mathfrak K_\nu(\mathcal C,\beta)
 =\inf\left\{a>0:
 \begin{array}{l}
 \exists B\in\mathcal C,\ \exists N<\infty:\\[-2pt]
 \displaystyle\sup_{F^\star\in\mathcal F_c}
 \Pbb_{F^\star}\{\exists n\ge N:\mathcal R_n^\nu(B)>a\}\le\beta
 \end{array}\right\}.
\]
Then
\begin{equation}
 \mathfrak K_\nu(\mathcal C,\beta)=2,\qquad
 \inf_{B\in\mathcal C}\limsup_n\sup_{F^\star\in\mathcal F_c}
 \Ebb_{F^\star}\mathcal R_n^\nu(B)=2(1-\alpha).
 \label{mm:in-34}
\end{equation}
Furthermore, for every $0<c<2$,
\begin{equation}
 \inf_{B\in\mathcal C}\limsup_n\sup_{F^\star\in\mathcal F_c}
 \Pbb_{F^\star}\{\mathcal R_n^\nu(B)>c\}=1-\alpha.
 \label{mm:in-35}
\end{equation}
The expectation is unconditional.
Both values are infima over the stated classes and thresholds.
\end{corollary}

\begin{proof}
An eventual tail bound with $a<2$ and $\beta<1-\alpha$ would bound
every sufficiently late marginal risk by $\beta$, contrary to
Theorem~\ref{mm:interior-lower}. This proves $\mathfrak K_\nu\ge2$.
The band of Theorem~\ref{mm:interior-upper}, with $\delta=\alpha$,
has a deterministic eventual bound below every fixed $a>2$.
Thus $\mathfrak K_\nu\le2$, for both classes.

For every fixed $B$ and $0<c<2$, nonnegativity implies
\[
 \limsup_n\sup_{F^\star}\Ebb_{F^\star}\mathcal R_n^\nu(B)
 \ge
 c\limsup_n\sup_{F^\star}
 \Pbb_{F^\star}\{\mathcal R_n^\nu(B)>c\}
 \ge c(1-\alpha).
\]
Let $c\uparrow2$.
The probability lower bound in \eqref{mm:in-35} is also
Theorem~\ref{mm:interior-lower}.

For the reverse bounds fix $0<\epsilon<\alpha$.
Use the band $B_{\epsilon,\nu}$ from
Theorem~\ref{mm:interior-upper}.
At time zero, independently of the data, select this band with
probability
\[
 w=\frac{1-\alpha}{1-\epsilon};
\]
otherwise report the singleton continuous empirical interpolation
from that theorem at every $n\ge2$.
At $n=1$, or on a sample with ties, use a singleton fixed continuous
CDF in this second branch.
The selected branch is retained at every time.

Both branches have nondecreasing endpoints and deterministic global
shrinkage, with continuous-CDF compatibility almost surely under continuous
sampling, and strong uniform consistency.
The mixture therefore has all the shape properties.
Its all-time, all-space coverage is at least
$w(1-\epsilon)=1-\alpha$.
The singleton branch has $\mathcal R_n^\nu=0$, while the other branch
has $\mathcal R_n^\nu\le2+e_n$ deterministically for all large $n$.
Consequently its limiting worst-distribution expected loss is at most
$2w$, and its exceedance probability at any positive threshold is
at most $w$.
Letting $\epsilon\downarrow0$ proves the remaining upper bounds in
\eqref{mm:in-34}--\eqref{mm:in-35}.
For each $\epsilon$ the entire procedure was fixed before its time
limit; only the outer infimum varies the procedure.
\end{proof}

\subsection{Fixed rows and width comparisons for the full-domain SCR}

\begin{lemma}[Distribution-free fixed rows and two-stage transfer]
\label{mm:row}
For every pair of integers $n\ge m\ge1$, let
$l_{m,n},u_{m,n}:[0,1]\to[0,1]$ be deterministic Borel maps with
\[
 0\le l_{m,n}(y)\le u_{m,n}(y)\le1,\qquad
 l_{m,n}(0)=0,\quad u_{m,n}(1)=1.
\]
Assume the simultaneous events below are measurable, and report
\[
 I_{m,n}(x)=
 [l_{m,n}(F_n(x)),u_{m,n}(F_n(x))],\qquad n\ge m.
\]
Let $G_n$ be the empirical CDF of one infinite iid uniform sample,
and put
\[
 p_m^{\rm cov}=\Pbb_{\rm Unif}
 \{p\in[l_{m,n}(G_n(p)),u_{m,n}(G_n(p))]
                   \text{ for all }n\ge m,\ p\in[0,1]\}.
\]
For every continuous CDF $F^\star$, including those with flat portions,
\[
 \Pbb_{F^\star}
 \{F^\star(x)\in I_{m,n}(x)
       \text{ for all }n\ge m,\ x\in\Rbb\}=p_m^{\rm cov}.
\]
If $\liminf_{m\to\infty}p_m^{\rm cov}\ge1-\alpha$, then for every
$0<\varepsilon<1-\alpha$ there is a deterministic $m_\varepsilon$
such that, for every fixed $m\ge m_\varepsilon$, the row extended
by $[0,1]$ at every $n<m$ belongs to $\mathcal H_{\alpha+\varepsilon}$.
Theorems~\ref{mm:poisson}, \ref{mm:moderate}, \ref{mm:interior-lower}
and Corollary~\ref{mm:window} then apply to each such fixed row with
probability coefficient $1-\alpha-\varepsilon$.
\end{lemma}

\begin{proof}
For $u\in(0,1)$ define
\[
 (F^\star)^{-1}(u)=\inf\{x\in\Rbb:F^\star(x)\ge u\}.
\]
The defining set is nonempty, closed and bounded below; its infimum
belongs to it.
Monotonicity gives, simultaneously for every $u,x$,
\[
 (F^\star)^{-1}(u)\le x
 \quad\Longleftrightarrow\quad u\le F^\star(x).
\]
Thus on $X_i=(F^\star)^{-1}(U_i)$ one has
$F_n(x)=G_n(F^\star(x))$ simultaneously for all $n,x$.
Every continuous CDF attains every value in $(0,1)$.
The all-space coverage event is therefore exactly the uniform-sample
event over $p\in(0,1)$.
At probabilities zero and one, coverage follows from $G_n(0)=0$,
$G_n(1)=1$ almost surely and the assumed endpoint conditions
$l_{m,n}(0)=0$ and $u_{m,n}(1)=1$.
This proves equality with $p_m^{\rm cov}$ for every continuous CDF.

The definition of limit inferior gives
$p_m^{\rm cov}\ge1-\alpha-\varepsilon$ for every $m\ge m_\varepsilon$.
The intervals before $m$ cannot fail.
The extended row is a common measurable procedure, so it lies in
$\mathcal H_{\alpha+\varepsilon}$.
Applying the cited lower bounds to that fixed procedure proves the
last assertion. The choice of $m$ precedes the time limit.
\end{proof}

\begin{remark}[Order of limits in fixed-row transfer]
\label{mm:reference-scope}
Lemma~\ref{mm:row} first fixes $\varepsilon>0$, then chooses
$m\ge m_\varepsilon$, and finally takes the time limit for that row.
The resulting common observable procedure belongs to
$\mathcal H_{\alpha+\varepsilon}$. The exact finite-prefix construction
below gives a second transfer through equality of late intervals.
\end{remark}

\begin{prop}[Common exact finite-prefix modifications of fixed rows]
\label{hy:row-transfer}
For each fixed integer $m\ge1$, the full-domain SCR in \eqref{eq:full-monotone} covers every
probability at all sufficiently late times almost surely under the uniform
experiment. For every $0<\delta<1$, a common deterministic finite-prefix
modification gives a band in $\mathcal H_\delta$ that agrees with the reported SCR
at every sufficiently late time. Taking $\delta=\alpha$ transfers the
exact-honesty lower bounds for asymptotic current-time diameter losses
to each fixed row of the full-domain SCR.
\end{prop}

\begin{proof}[Proof of Proposition~\ref{hy:row-transfer}]
Fix $m$ and keep $\eta>1$ fixed. In this subsection
$Q^\dagger_{m,k}$ is evaluated at $\delta^I_{m,k}$. On the local
coupling extension, deterministic
envelopes
\[
 e^I_{m,k}=C N_{m,k}^{-(1-\xi)/2}\log^2N_{m,k},\qquad
 e^B_{m,k}=C\log\ell(N_{m,k})/\ell(N_{m,k})
\]
bound the relevant residuals at every sufficiently late time
almost surely.
At fixed $m$, both critical values have order $\sqrt{\ell(N_{m,k})}$.
Consequently
\[
 e^I_{m,k}(Q^\dagger_{m,k}+1)\to0,\qquad
 e^B_{m,k}(q^B_{m,k}+1)\to0.
\]
The relative-shift inequalities bound the probabilities of the
shifted interior and four shifted bridge failures eventually by
a fixed multiple of $\delta^I_{m,k}+4d_{m,k}$.
Their sum is finite.
The first Borel--Cantelli lemma, together with the overlap argument
of Theorem~\ref{THM:full}, implies eventual validity of the
uninflated bridge score throughout the probability domain.

For every nonempty fine epoch $i$, the exact rank proof bounds
the failure probability of its four arrays, after summing over
ranks, by $b_R\omega_i$.
These probabilities are summable as well.
Thus the uninflated rank band is valid throughout every sufficiently
late fine epoch almost surely.
It follows that $C=G\cap T$ is eventually valid.
By Lemma~\ref{lem:rank-geometry}, the reported intervals eventually
equal these intersections at every rank and inherit their eventual validity.
This final coverage event depends only on the uniform observations,
so it has probability one under their marginal law.

Apply Lemma~\ref{hy:exactify} to the fixed row at the prescribed
level $\delta$.
Extend its trivial initial portion to every integer $1\le n<M$.
The resulting band $B^\star$ is one common observable member of
$\mathcal H_\delta$, and
\[
 I^\star_n(x)=I_{m,n}(x)
 \qquad\text{for every sample, every }x,\text{ and every }n\ge M.
\]
Let $\Phi_n$ be any measurable current-time loss formed from the
observations and the displayed coordinate intervals.
Then, for every $n\ge M$,
\[
 \Phi_n(B^\star)=\Phi_n(B_m)
\]
on every sample.
In particular, for every continuous $F$ and every real threshold $t$,
\[
 \Pr_F\{\Phi_n(B^\star)>t\}
 =\Pr_F\{\Phi_n(B_m)>t\}.
\]
For nonnegative losses, and more generally whenever the expectations
are defined,
\[
 \Ebb_F\Phi_n(B^\star)=\Ebb_F\Phi_n(B_m).
\]
Thus the corresponding $\limsup_n\sup_F$ exceedance risks and
unconditional expected risks agree exactly.
Eventual-envelope risks agree after their starting time is increased
to at least $M$.

Taking $\delta=\alpha$ permits the exact-honesty lower bounds to be
applied to $B^\star$ and hence to the asymptotic current-time losses
of the fixed reported row.
The row and its deterministic modification are fixed before taking
the time limit.
\end{proof}

\begin{prop}[Width comparisons for the full-domain SCR]
\label{mm:full-comparison}
Fix an integer $m\ge1$ and use the construction and ideal quantiles
of Theorem~\ref{THM:full}. Write
\[
 D^P_{m,n}(j)=h_-(j)+h_+(j),\qquad
 V_n(j)=\sqrt{(j/n)(1-j/n)\ell(n)/n}.
\]
The superscript $P$ on a window loss means that its diameter is
computed from this reported row. The spatial window limits below hold on
every path with pairwise distinct observations.
For every fixed $c^\star\ge0$ and $\epsilon>0$, the critical-window limits are
\[
 \frac{n\mathcal W^P_{m,n}(c^\star,\epsilon)}{\ell(n)}
       \longrightarrow S_\epsilon(c^\star),\qquad
 \frac{n\mathcal W^{P,0}_{m,n}}{\ell(n)}\longrightarrow1.
\]
For $1<r<5$ and $0<\epsilon<1$, its moderate-window limits are
\[
 \frac{n\mathcal W^{P,(r)}_{m,n}(\epsilon)}
      {\ell(n)^{(r+1)/2}}
 \longrightarrow2\sqrt{2(1+\epsilon)},\qquad
 \max_{|j/\ell(n)^r-1|<\epsilon}
 \frac{D^P_{m,n}(j)}{2V_n(j)}\longrightarrow\sqrt2.
\]
For every $0<\nu<1$, over the rank set
$\mathcal K_n^\nu=\{j:n^{-\nu}/2\le j/n\le1-n^{-\nu}/2\}$,
\begin{equation}
 \max_{j\in\mathcal K_n^\nu}\frac{h_\pm(j)}{V_n(j)}
 \ \longrightarrow\ \sqrt{2(s+1)},\qquad
 \max_{j\in\mathcal K_n^\nu}\frac{D^P_{m,n}(j)}{2V_n(j)}
 \ \longrightarrow\ \sqrt{2(s+1)} .
 \label{mm:pb-actual-diameter}
\end{equation}
The lower-bound comparison uses Proposition~\ref{hy:row-transfer}.
The exact rank band $T$, with a fixed total budget, also supplies an
exact-honest witness for the stated tail profiles.
\end{prop}

\begin{proof}
Under continuous sampling all observations are distinct almost surely.
For each such path, each empirical rank $0,\ldots,n$ occurs at a
nonempty spatial set.
Thus the spatial losses of a deterministic-rank band equal the
corresponding maxima over its rank array.

The compact-uniform critical limits in
the proof of Theorem~\ref{THM:full-widths} give
\[
 \frac{nD^P_{m,n}(j)}{\ell(n)}
 =S(j/\ell(n))+o(1)
\]
uniformly over the bounded critical window.
The grid spacing $1/\ell(n)$ tends to zero.
Continuity of $S$ implies that the maximum over grid points in
$\{u\ge0:|u-c^\star|<\epsilon\}$ tends to its supremum $S_\epsilon(c^\star)$.
Specifically, the upper bound follows by the definition of the
supremum, and any point strictly inside the window is approached
by grid points that remain inside it, giving the reverse bound.
At $j=0$ the same profile gives $a_+(0)-a_-(0)=1$.

For $0<\epsilon<1$, the smallest and largest ranks in the moderate
window are $(1-\epsilon)\ell(n)^r+O(1)$ and
$(1+\epsilon)\ell(n)^r+O(1)$, respectively. Thus for $1<r<5$,
$j_{\min,n}/\ell(n)\to\infty$ and $j_{\max,n}=o\{\ell(n)^5\}$.
The uniform moderate-rank bound in the proof of
Theorem~\ref{THM:full-widths} therefore gives
\[
 D^P_{m,n}(j)=\frac{2\sqrt{2j\ell(n)}}n\{1+o(1)\}.
\]
Here $j/n\to0$ uniformly.
Dividing by $2V_n(j)$ gives the local limit $\sqrt2$.
For the absolute width, the largest eligible $j/\ell(n)^r$ tends
to $1+\epsilon$, giving the other limit.
The point-profile constant $2\sqrt2$ follows on subsequently letting
$\epsilon\downarrow0$.

On $\mathcal K_n^\nu$, $a_{m,k}=o((j/n)(1-j/n))$ uniformly because
$0<\nu<1$. Thus the variance floor is inactive at $j/n$ and
$q_{m,k}(j/n)\le Q^\dagger_{m,k}$ eventually by Lemma~\ref{lem:q} and $s>1$.
By Lemma~\ref{lem:rank-geometry}, the reported intervals eventually lie inside the Gaussian bridge at every rank.
Using \eqref{eq:pb-28} and \eqref{eq:pb-30} to bound the two Gaussian
side widths gives
\[
 h_\pm(j)\le(1+o(1))Q^\dagger_{m,k}\sqrt{(j/n)(1-j/n)/n}
 \qquad(j\in\mathcal K_n^\nu).
\]
Hence the limsup of either normalized maximum is at most
$C_s=\sqrt{2(s+1)}$. For the lower bound take $h_n=\lfloor n/2\rfloor$.
At this rank, Lemma~\ref{lem:rank-geometry} gives eventual equality
with the Wilson interval, and Lemma~\ref{lem:q} gives
$Q^\dagger_{m,k}/\sqrt{\ell(n)}\to C_s$ for $n\in E_{m,k}$.
Since $h_n/n\to1/2$ and $(Q^\dagger_{m,k})^2/n\to0$, the displacement
of the Wilson midpoint from $h_n/n$ is $O((Q^\dagger_{m,k})^2/n)=o(V_n(h_n))$.
By the Wilson formula in Lemma~\ref{hy:branches}, the leading term
on either side is $Q^\dagger_{m,k}\sqrt{(h_n/n)(1-h_n/n)/n}$. Hence
\[
 \frac{h_-(h_n)}{V_n(h_n)}\to C_s,\qquad
 \frac{h_+(h_n)}{V_n(h_n)}\to C_s.
\]
Consequently $D^P_{m,n}(h_n)/(2V_n(h_n))\to C_s$.
The uniform upper bound just proved and the two limits at the same
rank give both assertions in \eqref{mm:pb-actual-diameter}.

Proposition~\ref{hy:row-transfer} supplies a common finite-prefix
modification in $\mathcal H_\alpha$ with exactly the same late intervals.
Its asymptotic current-time exceedance and unconditional expected risks
therefore agree with those of the reported row.

Finally, choose total rank budget $\beta=\alpha$ in
Lemma~\ref{lem:rg-rank-exact}.
Its uniform-law coverage and the same inverse-CDF identity give a
single band in $\mathcal H_\alpha$.
Lemma~\ref{lem:rg-rank-profiles} supplies its critical and stated
moderate limits, and the rank-grid arguments above apply to it.
\end{proof}

Theorems~\ref{mm:main-tails} and~\ref{mm:main-interior} now follow
from Theorems~\ref{mm:poisson}, \ref{mm:moderate},
\ref{mm:interior-lower}, \ref{mm:interior-upper}, and
Corollaries~\ref{mm:window}, \ref{mm:minimax-values}.
The two existence constructions establish the sharp endpoint and
interior benchmarks separately.

\end{document}